\documentclass[a4paper,11pt]{article}
\pdfoutput=1
\usepackage{jheppub}
\usepackage[T1]{fontenc}
\usepackage{tensor}
\usepackage[mathscr]{euscript}
\usepackage{float}
\usepackage{tikz}
\usepackage{mathtools}
\usepackage{soul}
\usepackage{amsthm}
\usepackage[english]{babel}
\usepackage{graphicx}
\usetikzlibrary{positioning,calc}
\usetikzlibrary{arrows.meta, decorations.markings}

\newcommand{\C}{\mathbb{C}}
\newcommand{\R}{\mathbb{R}}
\renewcommand{\P}{\mathbb{P}}

\newcommand{\N}{\mathbb{N}}

\newcommand{\p}{\partial}
\newcommand{\rd}{\mathrm{d}}
\newcommand{\pbar}{\bar{\p}}
\newcommand{\zbar}{\bar{z}}
\newcommand{\sx}{\mathscr{X}}

\theoremstyle{definition}

\theoremstyle{proposition}

\newif\ifdetails
\detailstrue

\title{Unflowing spectral flow in AdS$_\mathbf{3}$}

\author[a]{N. M. McStay,}
\author[b]{S. Seet}

\affiliation[a]{International Centre for Theoretical Sciences-TIFR,\\
Shivakote, Hesaraghatta Hobli, Bengaluru North 560089, India.}
\affiliation[b]{School of Mathematics and Maxwell Institute for Mathematical Sciences, University of Edinburgh}

\emailAdd{nathan.mcstay@icts.res.in}
\emailAdd{sseet@ed.ac.uk}

\abstract{
The $SL(2,\mathbb{R})$ WZW model is used to define the worldsheet CFT of string theory on AdS$_3$ in pure NS-NS backgrounds. In this work, we provide exact formulae for tree-level $n$-point correlation functions of the $SL(2,\mathbb{R})$ WZW model at level $k$. This theory contains a spectral flow automorphism which has been a barrier towards explicitly computing correlation functions. We argue that correlation functions of spectrally-flowed vertex operators in the $y$-basis can be written in terms of correlation functions for the unflowed sector and we provide explicit formulae. Our method is to calculate the contribution from a network of line operators that generate the spectral flow automorphism. The unflowed sector is described by the $H^+_3$ model and the tree-level correlation functions of this theory were bootstrapped some years ago. Therefore, by unflowing the spectral flow of the $SL(2,\mathbb{R})$ WZW model, we have now solved all of its tree-level correlation functions.
}

\begin{document} 
\maketitle
\flushbottom

\pagenumbering{arabic}

\section{Introduction}

String theory compactified on AdS$_3$ that is supported by pure NS–NS flux offers a particularly tractable setting for exploring holography beyond the supergravity approximation. The $SL(2,\mathbb R)$ Wess–Zumino–Witten (WZW) model provides an exact description of the worldsheet CFT \cite{Giveon:1998ns,deBoer:1998gyt,Kutasov:1999xu,Maldacena:2000hw,Maldacena:2000kv,Maldacena:2001km}, without requiring a perturbative expansion in $\alpha'$. The worldsheet theory is strongly constrained by the presence of an $\mathfrak{sl}(2,\R)_k$ affine Kac-Moody algebra as a symmetry. These symmetry constraints and the conformal bootstrap were sufficient to determine the sphere correlation functions in the Euclidean cousin of the $SL(2,\R)$ WZW model, known as the $H^+_3$ model, a long time ago \cite{Teschner:1997ft,Teschner:1997fv,Teschner:1999ug,Teschner:2001gi}. However, until now, exact formulae for generic (tree-level) worldsheet correlators in the $SL(2,\R)$ WZW model had not been determined.

Specifically, we will study the analytic continuation of the $\widehat{SL}(2,\R)$ WZW model to Euclidean signature, where the hat refers to the universal cover of $SL(2,\R)$. We will, nevertheless, drop the hat and keep the reference to the "universal cover" implicit. The analytic continuation of the $SL(2,\R)$ WZW model is distinct from the $H^+_3$ model, since the spectrum of the theory is defined via normalisability in Lorentzian signature. The $H^+_3$ model only contains continuous representations of $SL(2,\R)$, while the $SL(2,\R)$ WZW model additionally contains discrete representations and so-called spectrally-flowed representations which are neither highest nor lowest weight with respect to $\mathfrak{sl}(2,\R)_k$. Building upon \cite{McStay:2026hlr}, it is the goal of this work to show that all sphere correlation functions of spectrally-flowed vertex operators (from herein referred to as "spectrally-flowed correlators") can be written in terms of sphere correlation functions of unflowed vertex operators ("unflowed correlators"). Since the form of the latter was determined in \cite{Teschner:1997ft,Teschner:1997fv,Teschner:1999ug,Teschner:2001gi}, this fixes all sphere correlation functions in the theory.\footnote{Even though the normalisable spectrum of the $H_3^+$ model does not contain discrete representations, correlators containing short strings that transform in these representations are encoded as resonances of the $H^+_3$ worldsheet CFT and can therefore be extracted through appropriate limits of the $SL(2,\R)$ spins \cite{Aharony:2004xn,Dei:2022pkr}.}\\

Spectral flow is an outer automorphism of $\mathfrak{sl}(2,\R)_k$ that maps between different representations of the theory. This means that the representations are labelled by an integer $w\in \mathbb{Z}$ which determines the amount of spectral flow. States that transform in (spectrally-flowed) continuous representations describe long strings that can expand out to the boundary of AdS$_3$ at finite energy \cite{Seiberg:1999xz,Maldacena:2001km}. In this context, $w$ determines how many times the long string wraps around the boundary. That spectral flow must be included in the spectrum of AdS$_3$ string theory follows from modular invariance of the one-loop partition function \cite{Maldacena:2000hw,Maldacena:2000kv,Henningson:1991jc}.

Since the spectrally-flowed representations are not affine highest (nor lowest) weight, the Ward identities associated to the currents generating $\mathfrak{sl}(2,\R)_k$ are rather complicated \cite{Eberhardt:2019ywk}. This has hindered progress on determining spectrally-flowed correlators using traditional bootstrap methods that have been so powerful for other exactly solvable 2D CFTs such as Liouville theory \cite{Dorn:1994xn,Zamolodchikov:1995aa,Teschner:2001rv} and indeed the $H^+_3$ model. Nevertheless, these techniques were successfully applied in \cite{Dei:2021xgh,Bufalini:2022toj} to determine the form of spectrally-flowed three-point functions and a conjecture for the form of four-point functions appeared in \cite{Dei:2021yom}.\footnote{See \cite{Iguri:2022eat,Iguri:2022pbp,Iguri:2023khc,Iguri:2024yhb,Barone:2025vww} for related work.}

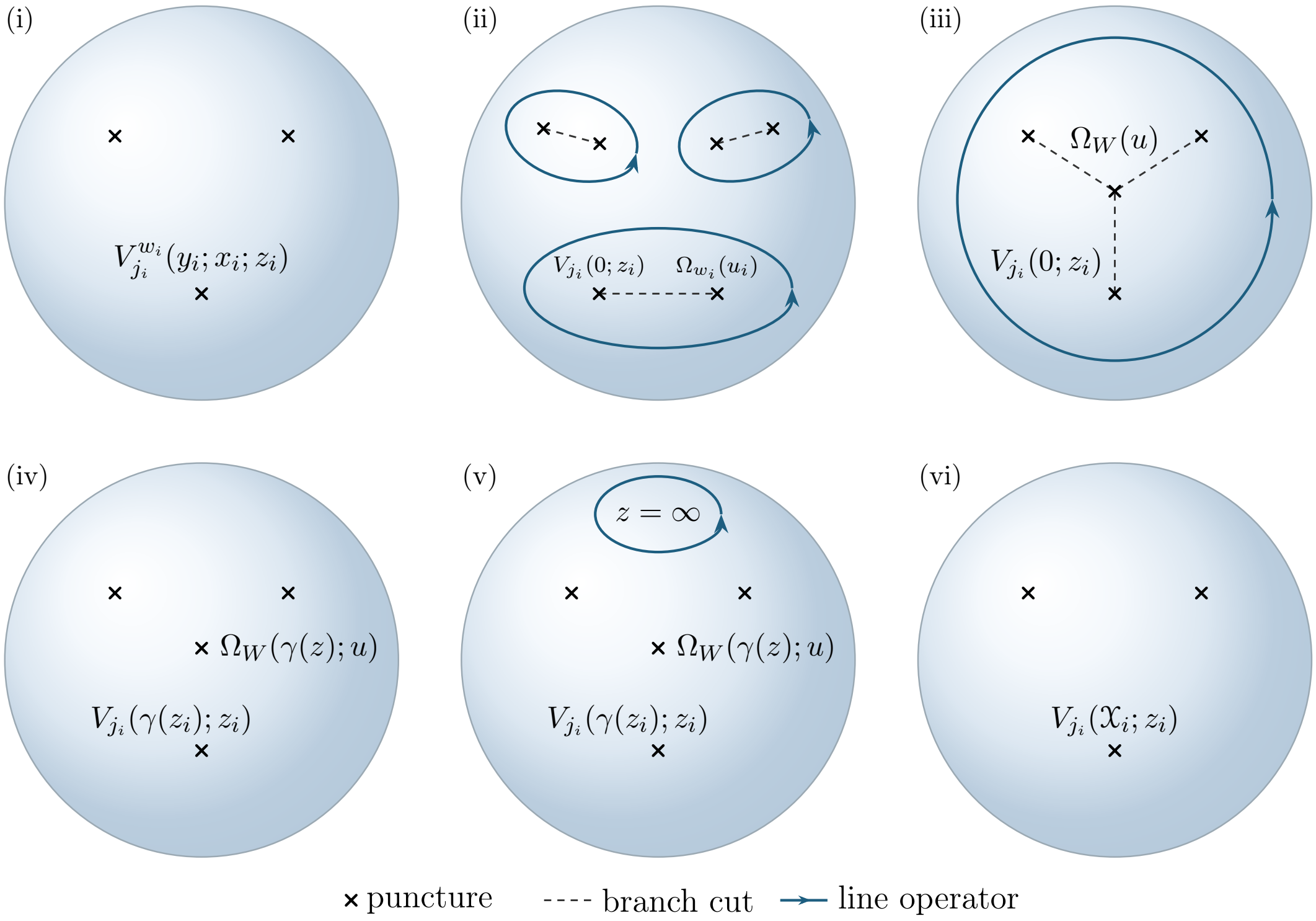
\begin{figure}[!htbp]
\centering
\resizebox{0.95\linewidth}{!}{%
\begingroup
\begin{tikzpicture}[x=1cm,y=1cm]


\definecolor{sffcontourblue}{HTML}{1D5E80}
\definecolor{sffsphereedge}{HTML}{9BA9B3}
\definecolor{sffspherehighlight}{HTML}{F4F8FC}
\definecolor{sffspherebody}{HTML}{DCE7F1}
\definecolor{sffsphereshadow}{HTML}{BACDDE}
\definecolor{sffsphererim}{HTML}{A7BFD1}

\pgfdeclareradialshading{sffworldsphereshade}
    {\pgfpoint{-10bp}{10bp}}{%
    color(0bp)=(white);
    color(9bp)=(sffspherehighlight);
    color(18bp)=(sffspherebody);
    color(25bp)=(sffsphereshadow);
    color(50bp)=(sffsphererim)
}

\tikzset{
    sfflineop/.style={
        draw=sffcontourblue,
        line width=0.95pt
    },
    sffcut/.style={
        draw=black!80,
        line width=0.65pt,
        dash pattern=on 2.6pt off 2.2pt
    },
    sfflabel/.style={
    font=\fontsize{8}{12}\selectfont,
    inner sep=1.3pt
},
    sffcaption/.style={
    font=\fontsize{10}{12}\selectfont,
    anchor=north west,
    inner sep=0pt,
    text=black
    }
}


\newcommand{\sffsphere}{%
    \shade[shading=sffworldsphereshade]
        (0,0) circle (2.5);
    \draw[sffsphereedge,line width=0.55pt]
        (0,0) circle (2.5);
}

\newcommand{\sffpuncture}[2]{%
    \begin{scope}[shift={(#1,#2)}]
        \draw[black,line width=0.95pt,line cap=round]
            (-0.065,-0.065)--(0.065,0.065)
            (-0.065,0.065)--(0.065,-0.065);
    \end{scope}
}

\newcommand{\sffthreepunctures}{%
    \sffpuncture{-1.10}{0.85}
    \sffpuncture{1.10}{0.85}
    \sffpuncture{0}{-1.15}
}

\newcommand{\sfffourpunctures}{%
    \sffthreepunctures
    \sffpuncture{0}{0.15}
}

\newcommand{\sffvertexlabel}[1]{%
    \node[sfflabel,anchor=south east]
        at (-0.10,-1.02) {$#1$};
}

\newcommand{\sffloop}[4]{%
    \draw[
        sfflineop,
        -{Stealth[length=2.4mm,width=1.8mm]}
    ]
        ({#1+#3},#2)
        arc[
            start angle=0,
            end angle=360,
            x radius=#3cm,
            y radius=#4cm
        ];
}

\useasboundingbox
    (-2.75,-9.15) rectangle (14.35,2.75);


\begin{scope}
\tikzset{
    sfflabel/.append style={
        font=\fontsize{11}{13}\selectfont
    }
}
    \sffsphere
    \sffthreepunctures

    \node[sfflabel,anchor=south] at (0,-1.02)
        {$V^{w_i}_{j_i}(y_i;x_i;z_i)$};

    \node[sffcaption] at (-2.5,2.5) {(i)};
\end{scope}


\begin{scope}[shift={(5.8,0)}]
    \sffsphere

    \draw[sffcut]
        (-0.75,-1.15)--(0.75,-1.15);

    \sffloop{0}{-1.08}{1.70}{0.76}

    \sffpuncture{-0.75}{-1.15}
    \sffpuncture{0.75}{-1.15}

    \node[sfflabel,anchor=south] at (-0.75,-1.01)
        {$V_{j_i}(0;z_i)$};

    \node[sfflabel,anchor=south] at (0.75,-1.01)
        {$\Omega_{w_i}(u_i)$};

    \foreach \sffcx/\sfftilt in {-1.10/-15,1.10/15}{
        \begin{scope}[shift={(\sffcx,0.85)}]
            \begin{scope}[rotate=\sfftilt]
                \draw[sffcut] (-0.37,0)--(0.37,0);
                \sffloop{0}{0}{0.85}{0.55}
            \end{scope}

            \pgfmathsetmacro{\sffdx}
                {0.37*cos(\sfftilt)}
            \pgfmathsetmacro{\sffdy}
                {0.37*sin(\sfftilt)}

            \sffpuncture{-\sffdx}{-\sffdy}
            \sffpuncture{\sffdx}{\sffdy}
        \end{scope}
    }

    \node[sffcaption] at (-2.5,2.5) {(ii)};
\end{scope}


\begin{scope}[shift={(11.6,0)}]
\tikzset{
    sfflabel/.append style={
        font=\fontsize{11}{13}\selectfont
    }
}
    \sffsphere

    \draw[sffcut] (-1.10,0.85)--(0,0.15);
    \draw[sffcut] (1.10,0.85)--(0,0.15);
    \draw[sffcut] (0,-1.15)--(0,0.15);

    \sffloop{0}{0.05}{2.00}{2.05}

    \sfffourpunctures
    \sffvertexlabel{V_{j_i}(0;z_i)}

    \node[sfflabel,anchor=south] at (0,0.55)
        {$\Omega_W(u)$};

    \node[sffcaption] at (-2.5,2.5) {(iii)};
\end{scope}


\begin{scope}[shift={(0,-5.8)}]
\tikzset{
    sfflabel/.append style={
        font=\fontsize{11}{13}\selectfont
    }
}
    \sffsphere
    \sfffourpunctures

    \node[sfflabel,anchor=south east,xshift=8mm]
    at (-0.10,-1.02)
    {$V_{j_i}(\gamma(z_i);z_i)$};

    \node[sfflabel,anchor=west] at (0.18,0.15)
        {$\Omega_W(\gamma(z);u)$};

    \node[sffcaption] at (-2.5,2.5) {(iv)};
\end{scope}


\begin{scope}[shift={(5.8,-5.8)}]
\tikzset{
    sfflabel/.append style={
        font=\fontsize{11}{13}\selectfont
    }
}
    \sffsphere
    \sfffourpunctures

    \node[sfflabel,anchor=south east,xshift=8mm]
    at (-0.10,-1.02)
    {$V_{j_i}(\gamma(z_i);z_i)$};

    \node[sfflabel,anchor=west] at (0.18,0.15)
        {$\Omega_W(\gamma(z);u)$};

    \sffloop{0}{1.85}{0.80}{0.48}

    \node[sfflabel,inner sep=0pt] at (0,1.85)
        {$z=\infty$};

    \node[sffcaption] at (-2.5,2.5) {(v)};
\end{scope}


\begin{scope}[shift={(11.6,-5.8)}]
\tikzset{
    sfflabel/.append style={
        font=\fontsize{11}{13}\selectfont
    }
}
    \sffsphere
    \sffthreepunctures

    \node[sfflabel,anchor=south] at (0,-1.02)
        {$V_{j_i}(\sx_i;z_i)$};

    \node[sffcaption] at (-2.5,2.5) {(vi)};
\end{scope}


\begin{scope}[shift={(1.9,-8.85)}]
\tikzset{
        sfflabel/.append style={
            font=\fontsize{12}{14}\selectfont
        }
    }
    \sffpuncture{0}{0}

    \node[sfflabel,anchor=west] at (0.14,0)
        {puncture};

    \draw[sffcut] (2.45,0)--(3.05,0);

    \node[sfflabel,anchor=west] at (3.13,0)
        {branch cut};

    \draw[
    sfflineop,
    postaction={decorate},
    decoration={
        markings,
        mark=at position 0.65 with {
            \arrow{Stealth[length=1.6mm,width=1.2mm]}
        }
    }
] (5.45,0)--(6.05,0);

    \node[sfflabel,anchor=west] at (6.13,0)
        {line operator};
\end{scope}

\end{tikzpicture}%
\endgroup%
}
\caption{A schematic depiction of our method for unflowing spectral flow inside correlation functions for the case where $W=\sum_{i=1}^n w_i$ is even and $W \geq 2\max_i w_i$. (i) A sphere $n$-point function of spectrally-flowed vertex operators in the $y$-basis. (ii) Each spectrally-flowed vertex operator is replaced by one unflowed operator and one generalised spectral flow operator, dressed by a line operator. This line operator is defined using a logarithm which contains a branch cut. The point $u_i$ is auxiliary. (iii) We combine all of the line operators and then fuse all $u_i\to u$. (iv) Shrinking the line operator around $z=\infty$ leads to an $(n+1)$-point function of $n$ unflowed operators and one generalised spectral flow operator. The spacetime data is repackaged into a meromorphic function $\gamma(z)$. (v) We perform a singular gauge transformation that trivialises $\Omega_W(\gamma(z);u)$ by introducing a new line operator that acts trivially at $z=\infty$ and shrinking this around the rest of $\Sigma$. (vi) The insertion at $z=u$ is transformed into the identity, leaving an unflowed $n$-point function with spacetime data $\{\sx_i\}_{i=1}^n$ that encodes $\{y_i,x_i,w_i\}_{i=1}^n$.}
\label{fig:spectral-flow-contours}
\end{figure}

The approach we shall take in this work is to instead provide a systematic method for reducing any spectrally-flowed correlator to an unflowed correlator and thereby sidestep the problem of solving the bootstrap equations in flowed sectors. To do this, we will leverage the idea that spectrally-flowed correlators in a WZW model correspond in the path integral to configurations where the embedding field $g:\Sigma \to G$ lives in a non-trivial $G$-bundle over $\Sigma$ \cite{Felder:1988sd,Moore:1989yh,Nakatsu:1993np,Hori:1994uf,Hori:1994nc,Teschner:2010je,McStay:2026hlr}. Said more plainly, the insertion of a spectrally-flowed vertex operator on the worldsheet, $\Sigma$, can be regarded as an unflowed vertex operator dressed by a line operator that imposes a transition function for $g(z,\zbar)$. This presents a natural strategy for computing spectrally-flowed correlators, which is depicted in Figure \ref{fig:spectral-flow-contours}. Note that we will not assume prior knowledge of this $G$-bundle description in this work and we will introduce all of the necessary concepts.

Our method applies to spectrally-flowed correlators in the so-called $y$-basis of \cite{Dei:2021xgh}. The vertex operators $V_{j}^{w}(y;x;z)$ are labelled by the spectral flow, $w$, the AdS$_3$ spin, $j$, the worldsheet insertion point, $z$, a boundary insertion point, $x$, and an auxiliary parameter $y$. These vertex operators do not have definite conformal weight on either the worldsheet or the boundary. Rather, they are generating functions for the physically relevant $x$-basis operators, $V^w_{j,h}(x;z)$, that have definite conformal weight on the worldsheet and boundary (parameterised by $h$) and $y$ is a parameter of the generating function. The $x$-basis vertex operators describe coherent states of the worldsheet CFT and are recovered through an integral transform of $y$, given in \eqref{eq:Mellin_transform_y_basis}.

Steps (ii)-(iv) in Figure \ref{fig:spectral-flow-contours} represent the progress made in \cite{McStay:2026hlr}, whereby any spectrally-flowed correlator in the $y$-basis can be recast as an $(n+1)$-point function containing $n$ unflowed operators and one auxiliary insertion $\Omega_W(\gamma(z);u)$ for $W=\sum_{i=1}^n w_i$ that carries the topological data of the $G$-bundle. These steps are reviewed in \S\ref{sec:spec_flow_from_line_defects} and \S\ref{sec:instanton_background}, with the resultant formula given in \eqref{eq:n_point_x_basis_formula}, which we refer to as the "canonical form of a spectrally-flowed correlator". Additionally, we sometimes refer to this $(n+1)$-point function as an unflowed $n$-point function in an instanton background.

In this work, we will further relate this $(n+1)$-point function to an unflowed correlator. The details of the argument depend slightly on the spectral flow data $\{w_i\}$. For generic data $\{x_i,z_i\}$, it is known that correlation functions in the $SL(2,\R)$ WZW model are only non-vanishing provided $W\geq 2\max_i w_i +2 - n$, which is known as the spectral flow violation bound \cite{Maldacena:2001km}.
For even $W \geq 2\max_i w_i$, our method is to perform a singular gauge transformation. By this, we refer to the fact that WZW models carry a local $G_L \times G_R$ symmetry by acting on $g(z,\zbar)$ in a patch of $\Sigma$ to the left or right by holomorphic (respectively, anti-holomorphic) fields. However, we will act in this way with a symmetry generator that is singular at the point $z=u$ where $\Omega_W(\gamma(z);u)$ is inserted. The singular behaviour of the gauge transformation is chosen in such a way as to trivialise the insertion at $z=u$, which means that $\Omega_W(\gamma(z);u)$ is replaced by a multiple of the identity, leaving an unflowed correlator --- see \eqref{eq:even_W_final_result}. In the language of \cite{Hori:1994uf}, this is a realisation of the fact that a correlator for a $G$-bundle $P$ with insertions $V^{w_i}_{j_i}(y_i;x_i;z_i)$ can be related to the correlator for a different $G$-bundle $P'$ with insertions $V_{j_i}(\sx_i;z_i)$, where $\sx_i$ encodes the $y_i$, $x_i$ and $w_i$.

An analogous method can be applied to cases where $W\geq 2\max_i w_i -1$ is odd since, by the series identifications \eqref{eq:series_identification} and \eqref{eq:identity_series_identification}, correlators with odd total spectral flow can be related to those with even total spectral flow. The final result in this case is \eqref{eq:odd_W_final_answer}. We refer to $2\max_i w_i + 2 - n \leq W < 2\max_i w_i -1$ as edge cases as is typical in the literature, and we must make further modifications to our method in these edge cases. It turns out that the edge case spectrally-flowed correlators are not quite proportional to an unflowed correlator, but instead only to a limit thereof, that constrains the possible values of the spacetime cross-ratios. Therefore, after putting the spectrally-flowed correlator in the canonical form \eqref{eq:n_point_x_basis_formula}, our strategy in \S\ref{sec:even_W_edge_cases} and \S\ref{sec:odd_W_edge_cases} is to modify the function $\gamma(z)$ (equivalently $X(z)$ as defined in \eqref{eq:X(z)_defn}) that carries the topological data of the spectral flow into an $\epsilon$-regularised function that corresponds to a non-edge case. We can write this $\epsilon$-regularised correlation function in terms of an unflowed correlator exactly as we did for $W\geq 2\max_i w_i - 1$ and at the end take a limit of $\epsilon\to 0$. The final results for these edge cases with even and odd $W$ are, respectively, \eqref{eq:even_W_edge_final_result} and \eqref{eq:odd_W_edge_final_result}.\\

The structure of the paper is as follows. In \S\ref{sec:unflowing_spec_flow}, we give a detailed summary of our method for reducing spectrally-flowed correlators to unflowed correlators. After this section, the reader who is not interested in the detailed calculations is welcome to jump to our final results \eqref{eq:even_W_final_result}, \eqref{eq:even_W_edge_final_result}, \eqref{eq:odd_W_final_answer} and \eqref{eq:odd_W_edge_final_result}. The broader calculations for the even and odd $W$ cases are found, respectively, in \S\ref{sec:even_W_section} and \S\ref{sec:odd_W_section}. We conclude with a discussion of our work in \S\ref{sec:discussion} and several technical calculations can be found in the Appendices.\\

\textbf{Note:} While this work was in preparation, we learnt of independent, related work in \cite{Iguri:2026aer,Iguri:2026xxx} where the authors similarly study spectrally-flowed correlators of the $SL(2,\R)$ WZW model in the $y$-basis at tree-level. They employ bootstrap methods that are complementary to ours. We briefly comment on the connection between our results and theirs in Appendix \ref{appendix:u_indep_of_Pade_parts}. We are very grateful to the authors of \cite{Iguri:2026aer,Iguri:2026xxx} for cordial discussions and for coordinating the release of \cite{Iguri:2026xxx} with us.

\section{Unflowing spectral flow}\label{sec:unflowing_spec_flow}

In this section we will explain how one can rewrite any spectrally-flowed correlation function of the $SL(2,\R)$ WZW model in terms of an unflowed correlation function. This will be a continuation of the progress made in \cite{McStay:2026hlr}. To keep this work relatively self-contained, we will nevertheless begin with a brief summary of the salient features of the $SL(2,\R)$ WZW model; a recent literature review can be found in \cite{Kovensky:2026usc} and we will follow the conventions set out in \cite{McStay:2026hlr}. We will then review how a spectrally-flowed vertex operator can be viewed as an unflowed operator dressed by a line defect, followed by an explanation of the technique introduced in \cite{McStay:2026hlr} to rewrite any spectrally-flowed $n$-point function as an unflowed $n$-point function in an instanton background. Finally, we will explain how to trivialise this instanton background at the level of the path integral to recover unflowed correlators. This section therefore describes the full methodology of the paper.

\subsection[The $SL(2,\R)$ WZW model]{\boldmath The $SL(2,\R)$ WZW model}\label{sec:SL2_WZW_model}

Primary states in the $SL(2,\R)$ WZW model at level $k$ are labelled by three parameters $j$, $m$ and $\bar{m}$ which are, respectively, associated to eigenvalues of the quadratic Casimir, $J^3_0$ and $\bar{J}^3_0$. In the unflowed sector, we denote such a state by $|j,m,\bar{m}\rangle$ or simply $|j,m\rangle$ when focusing on the holomorphic sector.\footnote{Generally in this paper, we will only write the holomorphic contributions explicitly. We will, however, include anti-holomorphic contributions explicitly when it would otherwise be ambiguous to omit them.} These states fall into discrete and continuous representations \cite{Maldacena:2000hw}. The discrete representations can be either lowest weight, $\mathcal{D}^+_j$, or highest weight, $\mathcal{D}^-_j$, and unitarity requires $j\in\R^{>0}$. The continuous representations, $\mathcal{C}^{\alpha}_j$, carry a label $0\leq \alpha < 1$ parameterising the fractional part of the $J^3_0$ eigenvalue and unitarity requires $j=\frac{1}{2} + is$ for $s\in\R$. Reflection symmetry between the continuous representations labelled by $j$ and $1-j$ means that $s\geq 0$ without loss of generality.

We denote spectrally-flowed representations by $\mathcal{D}^{\pm,w}_j$ and $\mathcal{C}^{\alpha,w}_j$ for $w\in \mathbb{Z}$, with associated spectrally-flowed primary states $[|j,m\rangle]^w$. There additionally exists a series identification
\begin{equation}\label{eq:series_identification}
\mathcal{D}^{\pm,w}_j \cong \mathcal{D}^{\mp,w\pm 1}_{\frac{k}{2} - j}\,.
\end{equation}
The $J^3_0$ eigenvalue of $[|j,m\rangle]^w$ is $h = m+\frac{kw}{2}$.

In the $x$-basis, the vertex operator $V^w_{j,h}(x;z)$ corresponds to the insertion of $[|j,m\rangle]^w$ at the boundary point $x$. We can set $w\geq 0$ without loss of generality since the transformation $x\mapsto \frac{1}{x}$ maps $w\mapsto -w$. The $y$-basis \cite{Dei:2021xgh} parameterises the same set of states through vertex operators of non-definite conformal weight on both the worldsheet and the boundary. We denote a $y$-basis vertex operator by $V^w_j(y;x;z)$. One can recover the $x$-basis from the $y$-basis via a Mellin-like transform
\begin{equation}\label{eq:Mellin_transform_y_basis}
V^w_{j,h,\bar{h}}(x,\bar{x};z,\zbar) = \int \mathrm{d}^2y\, y^{\frac{kw}{2} + j-h-1} \bar{y}^{\frac{kw}{2} + j-\bar{h}-1} V^w_j(y,\bar{y};x,\bar{x};z,\zbar)\,.
\end{equation}
In the continuous representations, this integral is taken over the whole of $\C$ while for $\mathcal{D}^+_j$ we take a contour integral in $y$ and $\bar{y}$ around $0$ or a contour integral around $\infty$ for $\mathcal{D}^-_j$. Holomorphically, translations in $x$ and $y$ are given by
\begin{equation}
    V^w_{j}(y;x;z) = e^{yJ^+_w+xJ^+_0}V^w_{j}(0;0;z)e^{-yJ^+_w-xJ^+_0}\,,
\end{equation}
where the mode expansions are taken around the point $z$.

In \cite{McStay:2026hlr}, it was found that it was sometimes helpful to more generally define vertex operators in the so-called $x(z)$-basis, where the vertex operator is labelled by a meromorphic function $x(z)$. Specifically, an $x(z)$-basis vertex operator inserted at $z_i\in\Sigma$ with $w$ units of spectral flow is labelled by the first $(w+1)$ coefficients of $x(z) = \sum_{r=0}^{w}\alpha_r(z-z_i)^r + \dots$ in a Taylor expansion around $z=z_i$. We denote such vertex operators by
\begin{equation}
    V^w_{j}(x(z);z_i) := e^{\sum_{r=0}^w\alpha_rJ^+_r}V^w_{j}(0;0;z_i)e^{-\sum_{r=0}^w\alpha_rJ^+_r}\,,
\end{equation}
where $V^w_{j}(0;0;z_i)$ is the $y$-basis operator at $x_i=y_i=0$. Since the vertex operator depends only on the first $(w+1)$ coefficients in the Taylor expansion around $z=z_i$, there is a large equivalence class of functions that can label the same vertex operator.\footnote{Formally, two functions $x(z)$ and $x'(z)$ that are holomorphic in a neighbourhood of $z=z_i$ are equivalent for a $w$-spectrally-flowed vertex operator inserted at $z=z_i$ if they agree on their $w$-jet at $z=z_i$.} If $x(z) = x_i + y_i(z-z_i)^{w_i} + \dots$, then $V^w_{j}(x(z);z_i) = V^w_{j}(y_i;x_i;z_i)$.
\\

An important fact in this work is that the definitions of vertex operators in the $x$-, $y$- and $x(z)$-bases can be formulated directly at the level of the path integral by imposing certain boundary conditions on the embedding field at an insertion point $z_i\in \Sigma$. This will allow us to study the WZW model directly at the level of the path integral and determine the action of symmetry generators in correlation functions.

The path integral of the WZW model is described by an embedding field $g:\Sigma \to G$ which is, formally, a section of a locally single-valued flat $G$-bundle \cite{Felder:1988sd,Moore:1989yh,Nakatsu:1993np,Hori:1994uf,Hori:1994nc,Teschner:2010je,McStay:2026hlr}. The significance of this statement for this paper is that we should work in a patchwise decomposition of the worldsheet, and carefully specify the transition functions of $g$ between patches. This is an important step in how spectrally-flowed vertex operators are encoded as boundary conditions in the path integral.

The Polyakov-Wiegmann identity \cite{Polyakov:1984et} additionally describes what happens to the path integral when it is evaluated on products of embedding fields $g_1(z,\zbar)$ and $g_2(z,\zbar)$. The WZW action, which gives a weight to the path integral, behaves as:
\begin{equation}\label{eq:polyakov_wiegmann}
\begin{aligned}
S[g_1g_2] &= S[g_1] + S[g_2] + B(g_1,g_2)\,,\\
B(g_1,g_2) &= \frac{k}{\pi}\int_{\Sigma} \mathrm{d}^2z\, \mathrm{tr}(g_1^{-1}\pbar g_1 (\p g_2)g_2^{-1}) \,.
\end{aligned}
\end{equation}
It is clear that, if $g_1$ is globally holomorphic or $g_2$ globally anti-holomorphic, then $B(g_1,g_2) = 0$.\footnote{We have been slightly cavalier here in our treatment of the $G$-bundle by using the phrase "globally holomorphic". Strictly, we should be considering locally holomorphic sections of the $G$-bundle. One must then account for how the sewing relations between patches are encoded in the Polyakov-Wiegmann identity. See \cite{Hori:1994uf} for a more precise definition.} Moreover, the action for globally holomorphic or anti-holomorphic functions vanishes and this is closely related to why the WZW model has a local $G_L \times G_R$ symmetry: under $g(z,\zbar) \mapsto h(z)g(z,\zbar)\bar{h}(\zbar)$, $S[hg\bar{h}] = S[g]$.

\subsection{Spectral flow from line defects}\label{sec:spec_flow_from_line_defects}

The insertion of spectrally-flowed vertex operators in a correlation function is synonymous with the statement that the embedding field $g:\Sigma \to G$ is a section of a non-trivial $G$-bundle \cite{Felder:1988sd,Moore:1989yh,Nakatsu:1993np,Hori:1994uf,Hori:1994nc,Teschner:2010je,McStay:2026hlr}. Specifically, one can describe any spectrally-flowed vertex operator as an unflowed operator that is dressed by a line defect which imposes a non-trivial transition function on $g$ as it approaches the vertex operator. In \cite{McStay:2026hlr} we referred to this process as nucleation.

There are many possible ways to explicitly realise this nucleation which are all equivalent to choosing a patchwise decomposition of the $G$-bundle over $\Sigma$. There are two descriptions that will be particularly useful in this work which we describe below.\\

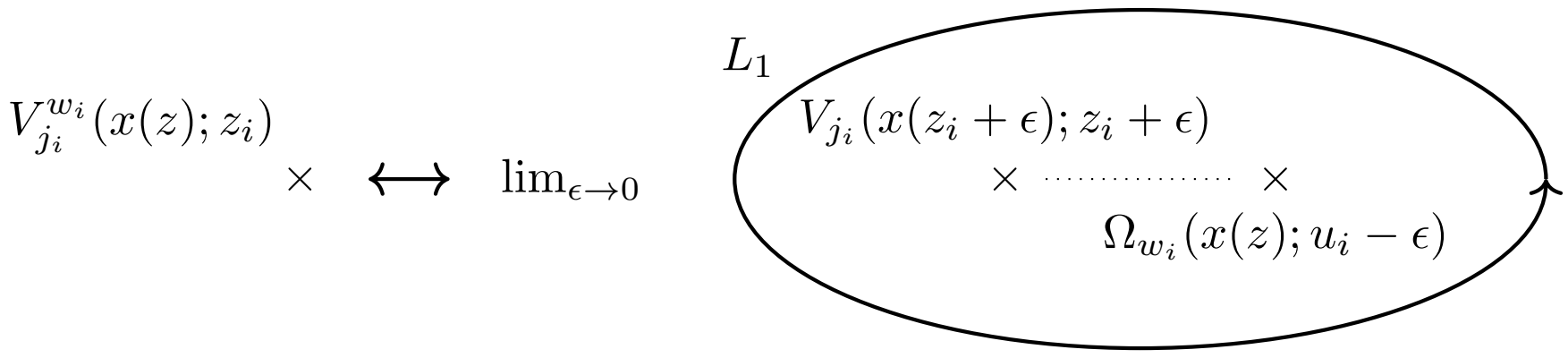
\begin{figure}
\centering
\begin{tikzpicture}[
  panel/.style={minimum width=4cm, minimum height=3cm},
  every node/.style={font=\small}
]

\node[panel] (left) {};
\node at (left.center) {$\times$};
\node[above left=2pt of left.center] {$V^{w_i}_{j_i}(x(z);z_i)$};

\draw[<->, thick] ($(left.east)-(1.5,0)$) -- ++(0.6cm,0);
\node at ($(left.east)+(0,0)$) (arrowlabel){$\lim_{\epsilon\rightarrow 0}$};

\node[
  panel,
  minimum width=6.4cm,
  minimum height=3.2cm,
  right=1cm of left
] (right) {};

\node at ($(right.center)+(-1,0)$)
  (vprime) {$\times$};
\node[above=-4pt of vprime]
  {$V_{j_i}(x(z_i+\epsilon);z_i+\epsilon)$};

\node at ($(right.center)+(1,0)$)
  (vdoubleprime) {$\times$};
\node[below=-4pt of vdoubleprime]
  {$\Omega_{w_i}(x(z);u_i-\epsilon)$};

\draw[->, thick]
  ($(right.center)+(3.0,0)$)
  arc[
    start angle=0,
    end angle=360,
    x radius=3.0cm,
    y radius=1.25cm
  ];

\draw[dotted]
  ($(vprime)+(0.3,0)$)
  --
  ($(vdoubleprime)+(-0.3,0)$);

\node at ($(right.center)+(-2.9,0.9)$) {$L_1$};
\end{tikzpicture}
\caption{A spectrally-flowed $x(z)$-basis vertex operator $V^{w_i}_{j_i}(x(z);z_i)$ can be expressed in nucleation as the $\epsilon \rightarrow 0$ limit of the right panel rescaled by $(z_i-u_i)^{j_iw_i}$. $L_1$ is defined in \eqref{eq:L_1_defn}, and the branch cut of the logarithm is indicated with a dashed line running from $z_i$ to $u_i$.}
\label{fig:dumbell_contour}
\end{figure}

The first version of nucleation we would like to consider was used in \cite{McStay:2026hlr} to relate spectrally-flowed $n$-point functions to unflowed $n$-point functions in an instanton background. In this prescription, a generalised spectral flow operator \cite{Fateev,Maldacena:2001km,Iguri:2022eat} is inserted
\begin{equation}
    \Omega_{w_i}(x(z);u_i) := e^{\sum_{r=0}^{w_i-1}\alpha_r J^+_r} V^{w_i-1}_{\frac{k}{2},\frac{kw_i}{2}}(0;u_i) e^{-\sum_{r=0}^{w_i-1}\alpha_r J^+_r}\,,
\end{equation}
where $V^{w_i-1}_{\frac{k}{2},\frac{kw_i}{2}}(0;u_i)$ is equivalent to acting on the identity operator with $w_i$ units of spectral flow.\footnote{By the series identification \eqref{eq:series_identification}, $1=V^{-1}_{\frac{k}{2},0}(0;u_i)$ up to normalisation \cite{Iguri:2022eat}.} One finds that
\begin{multline}\label{eq: x(z) basis nucleation}
    V^{w_i}_{j_i}(x(z);z_i)=\exp\left(\frac{w_i}{2\pi i}\oint_{\partial U_i} \rd z\, (J^3(z)-x(z)J^+(z))\ln\left(\frac{z-z_i}{z-u_i}\right)\right) 
    \\\times(z_i-u_i)^{j_i w_i}  \lim_{\epsilon \rightarrow 0} V_{j_i}(x(z_i+\epsilon);z_i+\epsilon)\Omega_{w_i}(x(z);u_i-\epsilon)\,,
\end{multline}
where $u_i$ is an arbitrary point in $\Sigma$ (away from other insertion points) and the contour integral is taken around the boundary of $U_i$, a small neighbourhood that contains both $z_i$ and $u_i$, as well as the branch cut of the logarithm --- see Figure \ref{fig:dumbell_contour}.

In this first version of nucleation, the patchwise decomposition and transition function for the $G$-bundle are as follows. If $U_0$ is a patch of $\Sigma$ that excludes $z_i$, $u_i$ and the branch cut of the logarithm, then the transition function $T_1$ on $U_0\cap U_i$ is
\begin{equation}
g|_{ U_i} = T_1g|_{U_0}\bar{T}_1\,, \quad T_1 = 
    \begin{pmatrix}
        1 & x(z) \\ 0 & 1 
    \end{pmatrix} \begin{pmatrix}
        \left(\frac{z-z_i}{z-u_i}\right)^{w_i/2} & 0 \\ 0 & \left(\frac{z-u_i}{z-z_i}\right)^{w_i/2}
    \end{pmatrix} \begin{pmatrix}
        1 & -x(z) \\ 0 & 1 
    \end{pmatrix}\,.
\end{equation}
The line operator
\begin{equation}\label{eq:L_1_defn}
    L_1 = \exp\left(\frac{w_i}{2\pi i}\oint_{\partial U_i} \rd z\, (J^3(z)-x(z)J^+(z))\ln\left(\frac{z-z_i}{z-u_i}\right)\right)
\end{equation}
generates this transition function.\\

However, it is useful to also have a version of nucleation that does not require the insertion of a generalised spectral flow operator. This leads us to a second method, which has the following patchwise decomposition and transition function $T_2$. If $U_i$ is a neighbourhood of $z=z_i$, $U_0$ a patch of $\Sigma$ excluding $z=z_i$ and $V^{w_i}_{j_i}(x(z);z_i)$ is the $x(z)$-basis vertex operator inserted at $z_i$, then the transition function on $U_0\cap U_i$ is
\begin{equation}\label{eq:transition_function}
g|_{ U_i} = T_2g|_{U_0}\bar{T}_2\,, \quad T_2 = 
    \begin{pmatrix}
        1 & x(z) \\ 0 & 1 
    \end{pmatrix} \begin{pmatrix}
        (z-z_i)^{w_i/2} & 0 \\ 0 & (z-z_i)^{-w_i/2}
    \end{pmatrix} \begin{pmatrix}
        1 & -x(z) \\ 0 & 1 
    \end{pmatrix}\,.
\end{equation}
Only the first $(w_i+1)$ modes in the Taylor expansion $x(z) =
\sum_{r=0}^{w_i}\alpha_r (z-z_i)^r +\dots $ contribute non-trivially to this transition function. We then represent $V^{w_i}_{j_i}(x(z);z_i)$ as the unflowed vertex operator $V_{j_i}(x(z_i);z_i)$ acted on by a line operator, $L_2$, imposing the transition function $T_2$. It is well-known that the middle matrix of $T_2$ generates the spectral flow automorphism when there is no $x(z)$-dependence \cite{Maldacena:2000hw}.

We do not know of an explicit local expression for $L_2$ similar to $L_1$ in \eqref{eq:L_1_defn}. Nevertheless, let us formally sketch how $L_2$ can be represented. In the rest of the paper, this formal expression will not play a role and we will simply define $L_2$ to be the line operator generating $T_2$.

First set $x(z)=0$. Then $L_2$ may be represented by $U_w= e^{w\sqrt{\frac{k}{2}}\phi_0}$, where $\phi_0$ is the zero mode of $\phi(z)$ and $J^3(z) = -\sqrt{\frac{k}{2}}\p\phi(z)$. By convention, we set $[J^3_0,\phi_0] = \sqrt{\frac{k}{2}}$. Hence, $U_w$ is a line operator surrounding $V_{j_i}(0;z_i)$ that acts through (left-)multiplication by $e^{w\sqrt{\frac{k}{2}}\phi_0}$ and it is easy to check using the parafermionic decomposition that this generates the spectral flow automorphism on $J^a(z)$ through conjugation by $e^{w\sqrt{\frac{k}{2}}\phi_0}$. For generic $x(z)$, $L_2$ is therefore represented by:
\begin{equation}\label{eq:nucleation_without_omega}
    \begin{aligned}
        V^{w_i}_{j_i}(x(z);z_i) &= L_2V_{j_i}(x(z_i);z_i)  = e^{\sum_{r=0}^{w_i} \alpha_r J^+_r}U_{w_i} V_{j_i}(0;z_i) e^{-\sum_{r=0}^{w_i} \alpha_r J^+_r}\\
        &= e^{\sum_{r=0}^{w_i} \alpha_r J^+_r}U_{w_i} e^{-\sum_{r=0}^{w_i} \alpha_r J^+_r} V_{j_i}(x(z_i);z_i) \,.
    \end{aligned}
\end{equation}
However, since $\phi(z)$ is not a well-defined local operator on the whole of $\Sigma$, this formula is somewhat formal and we do not know how to write it in an analogous form to \eqref{eq: x(z) basis nucleation}.

Let us elaborate a little more on the meaning of \eqref{eq:nucleation_without_omega}. We can define a spectrally-flowed vertex operator $V^{w_i}_{j_i}(x(z);z_i)$ in the path integral via excising a disc around $z=z_i$, inserting $V_{j_i}(x(z_i);z_i)$ on the disc and then gluing it to the rest of $\Sigma$ with the transition function \eqref{eq:transition_function}. The state inserted on the excised disc is $V_{j_i}(x(z_i);z_i)|0\rangle$. Then we are to interpret $U_{w_i}V_{j_i}(0;z_i)$ as describing the state $e^{w_i\sqrt{\frac{k}{2}}\phi_0}V_{j_i}(0;z_i)|0\rangle$ and similarly, $V^{w_i}_{j_i}(x(z);z_i)$ corresponds to the state
\begin{equation}
    e^{\sum_{r=0}^{w_i} \alpha_r J^+_r}U_{w_i} V_{j_i}(0;z_i) e^{-\sum_{r=0}^{w_i} \alpha_r J^+_r}|0\rangle = e^{\sum_{r=0}^{w_i} \alpha_r J^+_r}e^{w_i\sqrt{\frac{k}{2}}\phi_0} V_{j_i}(0;z_i)|0\rangle\,.
\end{equation}
We emphasise that this formal expression will not be required in what follows and that we need only interpret $L_2$ as imposing appropriate boundary conditions within the path integral \cite{Hori:1994uf,Gawedzki:1999bq} (namely, those of the transition function $T_2$).

\subsection{Unflowed correlators in an instanton background}\label{sec:instanton_background}
One of the key results of \cite{McStay:2026hlr} was to explain how any spectrally-flowed $n$-point function in the $y$-basis can be written in terms of an $(n+1)$-point function consisting of $n$ unflowed operators and one generalised spectral flow operator in the $x(z)$-basis. This was interpreted as an unflowed correlator in an instanton background.

The argument proceeded as follows. Define $x(z)$ to be any meromorphic function such that
\begin{equation}\label{eq:x(z)_y_basis}
    x(z) \equiv x_i + y_i(z-z_i)^{w_i} \quad \text{mod }  (z- z_i)^{w_i+1}
\end{equation}
for all $i=1,\dots, n$. Then, using \eqref{eq: x(z) basis nucleation} one can show that
\begin{equation}\label{eq:prod_V_contour}
    \begin{aligned}
        \prod_{i=1}^n V^{w_i}_{j_i}(y_i;x_i;z_i) &=\exp\left(\frac{1}{2\pi i}\oint_{\p \mathcal{U}^+} \rd z \,x(z) J^+(z)\right) \exp\left(\frac{1}{2\pi i}\oint_{\partial \mathcal{U}} \rd z\, J^3(z)\ln R(z)\right)\\
        &\quad \times \prod_{i, j}(z_i-u_j)^{j_iw_j}\prod_{i<j}(z_i-z_j)^{-j_iw_j-j_jw_i-\frac{kw_iw_j}{2}} (u_i-u_j)^{\frac{kw_iw_j}{2}} \\
        &\quad \times \prod_{i=1}^n \lim_{\epsilon \rightarrow 0} V_{j_i}(0;z_i+\epsilon) \Omega_{w_i}(u_i-\epsilon)\,,
    \end{aligned}
\end{equation}
up to an overall phase that will cancel with the anti-holomorphic sector. Here, we have defined $\mathcal{U}$ to be a simply-connected patch of $\Sigma$ that encloses all $z_i$, $u_i$ and branch cuts of the logarithm but no poles of $x(z)$. Then $\p \mathcal{U}^+$ is defined to be a contour that lies just outside of $\p \mathcal{U}$ and
\begin{equation}
    R(z) = \prod_{i=1}^n\left(\frac{z-z_i}{z-u_i}\right)^{w_i}\,.
\end{equation}
Inserting this expression inside a correlation function defined on the sphere,
\begin{equation}
    \mathcal{H} = \left\langle \prod_{i=1}^n V^{w_i}_{j_i}(y_i;x_i;z_i)  \right\rangle\,,
\end{equation}
we can shrink the contour of $e^{\frac{1}{2\pi i}\left(\oint_{\p \mathcal{U}^+} \rd z \, x(z) J^+(z)\right)}$ around $\Sigma \setminus \mathcal{U}$. In the process, one collects contributions from the poles of $x(z)$. Without loss of generality, $x(z)$ takes the form
\begin{equation}
    x(z) = x_{\infty} + \sum_{a=1}^m\frac{c_a}{z-\lambda_a}\,,
\end{equation}
for some $m$ and constants $x_{\infty}$, $c_a$ and $\lambda_a$. Hence, shrinking the contour of $e^{\frac{1}{2\pi i}\left(\oint_{\p \mathcal{U}^+} \rd z \, x(z) J^+(z)\right)}$ around $\Sigma \setminus \mathcal{U}$ inserts
\begin{equation}
     \exp\left(-\sum_{a=1}^m c_a J^+(\lambda_a)\right)
\end{equation}
inside the correlator. Commuting this operator past $e^{\frac{1}{2\pi i}\left(\oint_{\partial \mathcal{U}} \rd z\, J^3(z)\ln R(z)\right)}$ and acting on the vertex operators in \eqref{eq:prod_V_contour}, one deduces that
\begin{equation}\label{eq:n_point_x_basis_formula}
    \boxed{\begin{aligned}
        &\left\langle \prod_{i=1}^n V^{w_i}_{j_i}(y_i;x_i;z_i) \right\rangle =\\
        &\prod_{i=1}^n|z_i-u|^{2j_iW}\prod_{i<j}|z_i-z_j|^{-2j_iw_j-2j_jw_i-kw_iw_j} \left\langle \Omega_{W}({\gamma}(z);u)\prod_{i=1}^n  V_{j_i}({\gamma}(z_i);z_i)  \right\rangle
    \end{aligned}}
\end{equation}
where $W = \sum_{i=1}^n w_i$, $\gamma(z) := x_{\infty} + \sum_{a=1}^m \frac{c_a/R(\lambda_a)}{z-\lambda_a}$ and we have taken the limit $u_i\to u$ since all $u_i$ are auxiliary variables. In \cite{McStay:2026hlr} this was referred to as the canonical form of a spectrally-flowed correlator.

A few comments are in order. Firstly, note that, by construction, this expression is entirely independent of the choice of $u$. Secondly, even though there is a lot of freedom in how $x(z)$ was chosen (we only require \eqref{eq:x(z)_y_basis} to hold and do not fix the degree of $x(z)$), the final expression is independent of this choice. In particular, one can show that
\begin{equation}\label{eq:gamma_at_zi}
    \begin{split}
        {\gamma}(z_i)
        &= x_i + \sum_{j\neq i}(x_i-x_j)p_j(z_i) + y_i\frac{(z_i-u)^W}{\prod_{j\neq i} (z_i-z_j)^{w_j} }\,,
    \end{split}
\end{equation}
fixes the argument of $V_{j_i}(\gamma(z_i);z_i)$. Similarly, \begin{equation}\label{eq:x_ip_i_sum}
    {\gamma}(z) \equiv -\sum_{i=1}^n x_i p_i(z) \quad \text{mod } (z-u)^{W}\,,
\end{equation}
as $z\to u$, where
\begin{equation}\label{eq:p_i_defn}
    p_i(z) = \text{PP}_{z=z_i} \left(\frac{(z-u)^W}{\prod_{j=1}^n(z-z_j)^{w_j}}\right) := \oint_{z'=z_i}\frac{\rd z'}{2 \pi i} \frac{(z'-u)^{W}}{\prod_{j=1}^n(z'-z_j)^{w_j}} \frac{1}{z-z'}
\end{equation}
and PP indicates the principal part. We explicitly denote the Taylor expansion of $\gamma(z)$ (equivalently $-\sum_{i=1}^n x_ip_i(z)$) up to order $W-1$ by
\begin{equation}\label{eq:X(z)_defn}
    X(z) = \sum_{r=0}^{W-1} \alpha_r(z-u)^r\,.
\end{equation}
We therefore often write $\Omega_{W}(\gamma(z);u)$ as $\Omega_W(X(z);u)$.

\subsection{Trivialising the instanton background}\label{sec:trivialising_the_background}

We would now like to go one step further and argue how the instanton background may be trivialised. We will explain that, by acting with a singular gauge transformation, the correlation function on the right hand side of \eqref{eq:n_point_x_basis_formula} can be written in terms of an unflowed $n$-point function. Specifically, the gauge transformation will be holomorphic everywhere on $\Sigma$ except at $z=u$ where it will trivialise the insertion of $\Omega_W(X(z);u)$, by which we mean it is replaced by a multiple of the identity. We will only explain the method here, while the calculations will be delayed until \S\ref{sec:even_W_section} and \S\ref{sec:odd_W_section}.

The general idea is the following. At the level of the path integral, the insertion of $\Omega_W(X(z);u)$ is equivalent to declaring that $\Sigma$ is built from a vacuum disc in a neighbourhood of $z=u$ that has been glued to the rest of $\Sigma$ using the transition function\footnote{Note that we could include the third matrix appearing in \eqref{eq:transition_function}, but this acts trivially on the vacuum disc and so it can be freely omitted.}
\begin{equation}
 T_X= 
    \begin{pmatrix}
        1 & X(z) \\ 0 & 1 
    \end{pmatrix} \begin{pmatrix}
        (z-u)^{W/2} & 0 \\ 0 & (z-u)^{-W/2}
    \end{pmatrix}\,.
\end{equation}
Therefore, we will act on the path integral using a symmetry generator that satisfies two properties:
\begin{itemize}
    \item When contracted around $z=u$, the symmetry generator cancels with $T_X$ to leave a vacuum disc in a neighbourhood of $z=u$ with trivial gluing conditions.
    \item When contracted around $z=\infty$, the symmetry generator acts trivially on the vacuum.
\end{itemize}
Under these assumptions, we can introduce the symmetry generator as a line operator wrapping $z=\infty$. Then we contract this line operator around the rest of $\Sigma$, acting on each vertex, including $\Omega_W(X(z);u)$. The result of acting on $\Omega_W(X(z);u)$ will return a multiple of the identity. The main technical difficulty of the calculation is determining this multiple of the identity. For a detailed exposition of this subject, including of the idea that vertex operators in a correlation function can be viewed as boundary conditions for the $G$-bundle on $\Sigma$, see \cite{Hori:1994uf,Gawedzki:1999bq}.

\subsubsection{A simple example}\label{sec:simple_example}
Before discussing the main problem of interest, let's first discuss an example.  Consider
\begin{equation}
    \langle0| e^{xJ^+_m}e^{yJ^-_{-m}}|0\rangle = \langle0| e^{\frac{y}{1-xy}J^-_{-m}}(1-xy)^{(2J^3_0-km)}e^{\frac{x}{1-xy}J^+_m}|0\rangle = (1-xy)^{-km}\,,
\end{equation}
for $m>0$. This is simply computed using the commutator relation $[J^+_m,J^-_{-m}] = -2J^3_0 +km$ combined with the BCH formula. We would like to explain how this calculation manifests itself at the level of the path integral.

Firstly, the insertion of $e^{xJ^+_m}$ can be interpreted as the insertion of a line operator in the path integral that implements the transition function 
\begin{equation}
    T_+ = e^{xJ^+_m} = \begin{pmatrix}
    1 & xz^m \\ 0 &1
\end{pmatrix}
\end{equation}
around $z=\infty$. Likewise, the insertion of $e^{yJ^-_{-m}}$ can be interpreted as a line operator implementing the transition function
\begin{equation}
    T_- = e^{yJ^-_{-m}} = \begin{pmatrix}
    1 & 0 \\ -yz^{-m} & 1
\end{pmatrix}
\end{equation}
around $z=0$. In particular, $\Sigma$ can be constructed via gluing vacuum discs to a cylinder with these transition functions at each end of the cylinder. Classically,
\begin{equation}
\begin{aligned}
        T_+T_- &= \begin{pmatrix}
        1-xy & xz^m \\ -yz^{-m} & 1
    \end{pmatrix} = \begin{pmatrix}
        1 & 0\\ -\frac{y}{1-xy}z^{-m} & 1
    \end{pmatrix} \begin{pmatrix}
        (1-xy) & 0 \\ 0 & \frac{1}{1-xy}
    \end{pmatrix} \begin{pmatrix}
        1 & \frac{x}{1-xy}z^m \\ 0 & 1
    \end{pmatrix}\\
    &= e^{\frac{y}{1-xy}J^-_{-m}}(1-xy)^{2J^3_0}e^{\frac{x}{1-xy}J^+_m}\,.
\end{aligned}
\end{equation}
This suggests that one can commute the transition functions past one another, contract $e^{\frac{y}{1-xy}J^-_{-m}}$ at $z=\infty$ and $e^{\frac{x}{1-xy}J^+_m}$ at $z=0$. This classically leaves only the insertion of $(1-xy)^{2J^3_0}$ which returns unity in the vacuum. This clearly does not agree with the quantum result, because one collects quantum corrections when multiplying the line operators. This is precisely the source of central extensions in affine Lie algebras $\mathfrak{g}_k$ compared to their classical loop algebras. We can write this correction as
\begin{equation}
    \hat{T}_+\hat{T}_- = c(T_+,T_-)\,\hat{T}'_-\hat{T}'_+\,,
\end{equation}
where $\hat{T}'_-$ and $\hat{T}'_+$ can be trivially contracted around infinity and zero, respectively. We may then refer to $c(T_+,T_-)$ as a chiral sewing anomaly to emphasise that this is a holomorphic quantity associated to the quantum correction to commuting line operators in the path integral, and these line operators instruct us how to construct the $G$-bundle over $\Sigma$. For consistency, it is clear that $c(T_+,T_-) = (1-xy)^{-km}$ in this example.

\subsubsection{\boldmath Correlation functions with even
$W \geq 2\max_{i}w_i$}\label{sec:even_W}
We now return to the problem of interest: spectrally-flowed correlators in the $SL(2,\R)$ WZW model. We first consider the case of even $W$ with $W\geq 2\max_i w_i$, for which a candidate transformation for trivialising $\Omega_W(X(z);u)$ was constructed in \cite{McStay:2026hlr}. As mentioned, we will regard this vertex operator as a vacuum disc around $z=u$, surrounded by a line operator imposing the transition function
\begin{equation}\label{eq:T_X}
    T_X = \begin{pmatrix}
        (z-u)^{W/2} & X(z)(z-u)^{-W/2} \\ 0 & (z-u)^{-W/2}
    \end{pmatrix}\,.
\end{equation}
We shall trivialise this by introducing a line operator around infinity that imposes the transition function
\begin{equation}\label{eq:T_P}
    T_P = \frac{1}{(z-u)^{W/2}}\begin{pmatrix}
        C & -D \\ A & -B
    \end{pmatrix}\,,
\end{equation}
where $A$, $B$, $C$ and $D$ are the Pad\'{e} approximants for $X(z)$ near $z=u$ constructed in \cite{McStay:2026hlr}.

We define these to be polynomials satisfying
\begin{equation}\label{eq:Pade_approximant}
\begin{aligned}
 AX-B &=\mathcal{O}\left((z-u)^{W}\right)\,, &\deg A &=W/2\,, &\deg B &<W/2\,,\\
 CX-D &=\mathcal{O}\left((z-u)^{W}\right)\,, &\deg D &=W/2\,, &\deg C &<W/2\,,
\end{aligned}
\end{equation}
where $A(z)$ and $D(z)$ are monic and $AD(z) - BC(z) = (z-u)^W$. For even $W\geq 2\max_i w_i$ and generic data $\{z_i,x_i\}$, there is a unique solution to this problem. To construct it, define $\tau$ to be a matrix with entries $\tau_{rs} = \alpha_{W/2+r-s}$ for $0\leq r,s < W/2$, where the $\alpha_r$ were defined in \eqref{eq:X(z)_defn}. Then,
\begin{equation}\label{eq:Pade_expansions}
    \begin{aligned}
        A(z) &= (z-u)^{W/2} + \sum_{s=0}^{W/2-1} a_s(z-u)^s\,, & B(z) &= \sum_{s=0}^{W/2-1} b_s(z-u)^s\,,\\
        C(z) &= \sum_{s=0}^{W/2-1} c_s(z-u)^s\,, & D(z) &= (z-u)^{W/2} + \sum_{s=0}^{W/2-1} d_s(z-u)^s\,
    \end{aligned}
\end{equation}
where
\begin{equation}\label{eq:Pade_solution}
    \begin{aligned}
        a_s & = -\sum_{r=0}^{W/2-1} \tau^{-1}_{sr}\alpha_r\,, & b_s &= \sum_{r=0}^s a_r\alpha_{s-r}\,, &
        c_s &= \tau^{-1}_{s0}\,, & d_s &= \sum_{r=0}^s c_r\alpha_{s-r}\,.
    \end{aligned}
\end{equation}
We prove in Appendix \ref{appendix:existence} that for generic data $\{z_i,x_i\}$, $\tau$ is an invertible matrix for even $W \geq 2\max_i w_i$.

We can now explain why it is natural to introduce a line operator implementing the transition function $T_P$ as defined in \eqref{eq:T_P} around $z=\infty$. Firstly, note that
\begin{equation}\label{eq:T_P_infinity}
    T_P(\infty) = \begin{pmatrix}
    0 & -1\\ 1 & 0
\end{pmatrix}
\end{equation}
which acts trivially on the vacuum $\langle 0 |$. Next, classically
\begin{equation}\label{eq:T_PX}
    T_{PX}:=T_{P}T_{X} = \begin{pmatrix}
        C & \frac{CX - D}{(z-u)^W} \\ A & \frac{AX - B}{(z-u)^W}
    \end{pmatrix}\,.
\end{equation}
Therefore, if we fuse the transition functions $T_P$ and $T_X$, the result is a transition function $T_{PX}$ that wraps the point at $z=u$ and is holomorphic in a neighbourhood of it by the definition of the Pad\'{e} approximants. Hence, the line operator imposing $T_{PX}$ can be contracted around $z=u$ where it acts trivially on the vacuum. In this sense, we can apply $T_P$ to trivialise the instanton background. In Appendix \ref{appendix:singular_gauge_trans}, we give an alternative motivation for this choice of $T_P$ by studying the singularity structure of the worldsheet currents $J^a(z)$.

In the full path integral, we therefore introduce a line operator imposing $T_P$ around $z=\infty$. Contracting this line operator around the rest of the worldsheet it acts on each of the vertex operators. At $z=z_i$, it induces $V_{j_i}(\gamma(z_i);z_i) \mapsto |\mathcal{J}_i^{j_i}|^2 V_{j_i}(\sx_i;z_i)$ where
\begin{equation}
    \sx_i = \frac{C(z_i)\gamma(z_i)-D(z_i)}{A(z_i)\gamma(z_i)-B(z_i)}\,, \quad \mathcal{J}_i = \frac{\p \sx_i}{\p (\gamma(z_i))} = \frac{(z_i-u)^W}{(A\gamma-B)(z_i)^2}\,.
\end{equation}
We can understand this as follows. Starting with
\begin{equation}
    V_{j_i}(\gamma(z_i);z_i) = \left[(1,-\gamma(z_i))g(z_i,\zbar_i)(1,-\bar{\gamma}(\zbar_i))^T\right]^{-2j_i}\,,
\end{equation}
the transition function acts on $g$ by left-multiplication by $T_P$ and right-multiplication by $\bar{T}_P$. In the vertex operator, we collect the inverse transformation in a passive perspective:\footnote{Note that the modulus squared here informs us to multiply the left- and right-moving sectors. We do not necessarily take the complex conjugate of all quantum numbers. A good example is $j_i$, which is generically complex in the continuous representations. However, the same value of $j_i$ appears on the left and the right in the representation theory, meaning we have defined $|(z_i-u)^{Wj_i}|^2 = (z_i-u)^{Wj_i}(\zbar_i-\bar{u})^{Wj_i}$. The same holds for all other formulae in this work.}
\begin{equation}
    \begin{aligned}
        \left[(1,-\gamma(z_i))T_P(z_i)^{-1}g(z_i,\zbar_i)\bar{T}_P^{-1}(\zbar_i)(1,-\bar{\gamma}(\zbar_i))^T\right]^{-2j_i}\\ = \left|\frac{(z_i-u)^{Wj_i}}{(A\gamma-B)(z_i)^{2j_i}} \right|^2 \left[(1,-\sx_i)g(z_i,\zbar_i)(1,-\bar{\sx}_i)^T\right]^{-2j_i}\,.
    \end{aligned}
\end{equation}
Lastly, we contract the line operator imposing $T_P$ around $z=u$. When we do this, we collect only a chiral sewing anomaly from
\begin{equation}\label{eq:chiral_sewing_anomaly}
    \hat{T}_P\hat{T}_{X} = c(T_P,T_X)\,\hat{T}_{PX}\,,
\end{equation}
since $\hat{T}_{PX}$ can be trivially contracted around the vacuum at $z=u$. As will be shown in \S\ref{sec:computing_the_anomaly}, $c(T_P,T_X) = (\det\tau)^{-k}$. This chiral sewing anomaly is equivalent to an application of the Polyakov-Wiegmann identity \eqref{eq:polyakov_wiegmann}. The matrix $T_P(z)$ is holomorphic everywhere on $\Sigma$ except at $z=u$. The singularity at $z=u$ prevents left-multiplication by $T_P(z)$ from being a symmetry of the action.

The final formula for spectrally-flowed correlators with even $W\geq 2\max_i w_i$ is \eqref{eq:even_W_final_result}.

\subsubsection{\boldmath Correlation functions with odd $W\geq 2\max_i w_i - 1$}\label{sec:odd_W}

Correlation functions with odd $W = \sum_{i=1}^n w_i$ can be related to those with even total spectral flow using the series identification \eqref{eq:series_identification}. At the level of vertex operators, this identification can be written as \cite{Iguri:2022eat}
\begin{equation}\label{eq: shifting w to w+1}
    V_j^w(0;x;z) = \mathcal{N}(j) \lim_{y\to \infty} |y^{k-2j}|^2 V^{w+1}_{\frac{k}{2}-j}(y;x;z)\,,
\end{equation}
where
\begin{equation}\label{eq:N(j)}
    \mathcal{N}(j) = \frac{\nu^{\frac{k}{2}-2j} \Gamma\left(1- \frac{2j-1}{k-2} \right) }{\Gamma\left(\frac{2j-1}{k-2}\right)}
\end{equation}
for a constant $\nu$ that plays the role of a worldsheet cosmological constant and is related to the normalisation of the string path integral \cite{Eberhardt:2021vsx,Dei:2022pkr}.

By applying this series identification to the identity operator
\begin{equation}\label{eq:identity_series_identification}
    1 = \mathcal{N}(0)\lim_{y_0 \rightarrow \infty} |y_0|^{2k} V^{1}_{\frac{k}{2}}(y_0;x_0;z_0)\,,
\end{equation}
we find
\begin{equation}
    \left \langle \prod_{i=1}^n V^{w_i}_{j_i}(y_i;x_i;z_i)\right \rangle = \mathcal{N}(0)\lim_{y_0 \rightarrow \infty} |y_0|^{2k} \left \langle \prod_{i=0}^n V^{w_i}_{j_i}(y_i;x_i;z_i)\right \rangle
\end{equation}
where $j_0 = k/2$ and $ w_0 =1$. Note that, by construction, the expression on the right hand side is independent of the choices for $x_0$ and $z_0$. This correlator now has even total spectral flow $W+1 \geq 2\max_i w_i$, meaning that the method of \S\ref{sec:even_W} readily applies to construct an unflowed $(n+1)$-point function. As shall be explained in \S\ref{sec:odd_W_section}, after taking the limit of $y_0\to \infty$ and using the independence on $x_0$ and $z_0$ to take $x_0\to x_1$ and $z_0\to z_1$, one can construct an unflowed $n$-point function.

The final formula for spectrally-flowed correlators with odd $W\geq 2\max_i w_i - 1$ is \eqref{eq:odd_W_final_answer}.

\subsection{Edge cases}

Our method for trivialising the instanton background in \S\ref{sec:trivialising_the_background} relied upon the existence of the Pad\'{e} approximants \eqref{eq:Pade_approximant} or, equivalently, that $\det\tau\neq 0$. For $n\geq 4$, there are various edge cases where $2\max_i w_i +2 -n \leq W\leq 2\max_i w_i -2$ for which the correlation function can be non-vanishing and yet $\det\tau = 0$ (see Appendix \ref{appendix:existence}). These edge case correlators can be constructed as a certain limit of correlators with $W\geq 2\max_i w_i - 1$. Without loss of generality, we will set $w_n=\max_i w_i$.

Let us consider even $W$ first. The Pad\'{e} approximants for $X(z)$ do not exist because $\det\tau = 0$. However, as is shown in Appendix \ref{appendix:existence}, the Pad\'{e} approximants of $X_{\epsilon}(z) = X(z) + \epsilon (z-u)^{w_n-\frac{W}{2}}$ do exist. Therefore, as a first step let us rewrite \eqref{eq:n_point_x_basis_formula} as
\begin{equation}
    \begin{aligned}
        \left\langle \prod_{i=1}^n V^{w_i}_{j_i}(y_i;x_i;z_i) \right\rangle &= \prod_{i=1}^n|z_i-u|^{2j_iW}\prod_{i<j}|z_i-z_j|^{-2j_iw_j-2j_jw_i-kw_iw_j}\\
        &\times \lim_{\epsilon\to0} \left\langle \Omega_{W}({X_{\epsilon}}(z);u)\prod_{i=1}^n  V_{j_i}({\gamma}(z_i);z_i)  \right\rangle\,.
    \end{aligned}
\end{equation}
Applying the method of \S\ref{sec:even_W}, one deduces the final formula --- see \eqref{eq:even_W_edge_final_result}.

For odd $W$ edge cases, we proceed as in \S\ref{sec:odd_W}. Upon using the series identifications, we can relate a correlator with odd $W$ to one with even total spectral flow. Then, we modify the spacetime data as we did for $X(z)$ above to give a correlator where the Pad\'{e} approximants exist. Upon taking appropriate limits one arrives at the final formula --- see \eqref{eq:odd_W_edge_final_result}.

\section{\boldmath Correlation functions with even $W=\sum_{i=1}^n w_i$}\label{sec:even_W_section}

For correlators with even $W\geq 2\max_i w_i$, we outlined the general method for trivialising the instanton background in \S\ref{sec:even_W}. The key calculation that we did not perform was to compute the chiral sewing anomaly in \eqref{eq:chiral_sewing_anomaly}. In this section, we will calculate this anomaly to complete our calculation of the spectrally-flowed correlator. Through an appropriate limit, we also determine a formula for the edge cases.

\subsection{Computing the chiral sewing anomaly}\label{sec:computing_the_anomaly}

We would like to determine the fusion rule in the quantum theory for two line operators imposing the transition functions $T_X$ and $T_P$ as in \eqref{eq:T_X} and \eqref{eq:T_P}. It is clear from the example in \S\ref{sec:simple_example} that it is easiest to deduce these fusion rules by working with infinitesimal symmetry generators, valued in $\mathfrak{g}$, rather than finite group transformations. For this reason, our strategy for computing the anomaly will be to take an infinitesimal variation of \eqref{eq:chiral_sewing_anomaly}. This will give us a differential equation for the anomaly which we can solve.

\subsubsection{Preliminaries}

Let us begin by setting out some notation and deriving formulae we will use later. Suppose that $\Lambda(z)$ and $\Pi(z)$ are meromorphic functions valued in $\mathfrak{g}$. Equivalently, $\Lambda(z)$ and $\Pi(z)$ are elements of the loop
algebra of $\mathfrak{g}$. In the worldsheet CFT, they are associated to symmetry generators
\begin{equation}\label{eq:Q_Lambda}
    Q_{\Lambda} = -\oint \frac{\rd z}{2\pi i} \mathrm{tr}[\Lambda(z)J(z)] = \oint \frac{\rd z}{2\pi i}\, \Lambda^a(z)J_a(z)\,,
\end{equation}
and similarly for $Q_{\Pi}$, where the Killing form $\kappa(A,B)=-\mathrm{tr}(AB)$. These symmetry generators $Q_{\Lambda}$ and $Q_{\Pi}$ are the quantum analogues of $\Lambda$ and $\Pi$.\footnote{Note that, for a symmetry generator $\Lambda(z)$ valued in the Lie algebra, we will denote its quantum analogue by $Q_{\Lambda}$. By contrast, for a generator $h$ of a finite transformation (valued in $G$), we will denote its quantum analogue by $\hat{h}$. The main distinction is that we have an explicit formula for the infinitesimal generators via \eqref{eq:Q_Lambda}.} This means that they are elements of the affine Lie algebra, $\mathfrak{g}_k$, as opposed to the classical loop algebra of $\mathfrak{g}$. The commutator is given by
\begin{equation}\label{eq:commutators}
    \begin{aligned}
        [Q_{\Lambda},Q_{\Pi}] &= \oint_{w=0} \frac{\rd w}{2\pi i} \oint_{z=w} \frac{\rd z}{2\pi i}\, \Lambda^a(z)J_a(z)\, \Pi^b(w)J_b(w)\\
        &= \oint_{w=0} \frac{\rd w}{2\pi i} \, \left( k\p \Lambda^a(w) \Pi_a(w) + [\Lambda,\Pi]^a(w) J_a(w) \right) \\
        &= -k\,\mathrm{res}_{z=0} \, \mathrm{tr}(\p \Lambda(z) \Pi(z)) + Q_{[\Lambda,\Pi]}\,.
    \end{aligned}
\end{equation}
As a sanity check of this formula, one can verify that it correctly reproduces $[J^+_m,J^-_{-m}] = km - 2J^3_{0}$ by substituting in the classical loop algebra elements
\begin{equation}
    J^+_m \leftrightarrow \begin{pmatrix}
    0 & z^m\\ 0 & 0
\end{pmatrix}\,, \qquad J^-_{m} \leftrightarrow \begin{pmatrix}
    0 & 0 \\ -z^{m} & 0
\end{pmatrix}\,, \qquad J^3_m \leftrightarrow \begin{pmatrix}
    \frac{1}{2}z^m & 0 \\ 0 & -\frac{1}{2}z^{m}
\end{pmatrix} \,.
\end{equation}

In what follows, it will be helpful to understand how a symmetry generator $Q_{\Pi}$ transforms under conjugation by elements of $G$. Suppose that we have a path $h_t(z):t\in [0,1]\to G$ such that $h_0(z)=1$ and $h_1(z)=h(z)$ and a family of line operators $\hat{h}_t$ that impose the transition function $h_t$ inside a path integral. Define $\Lambda_t = \dot{h}_t h_t^{-1}$ and $\Pi_t = h_t \Pi h_t^{-1}$ where the dot denotes differentiation with respect to $t$. From \eqref{eq:commutators}, we know that
\begin{equation}
    [Q_{\Lambda_t},Q_{\Pi_t}] = -k\, \mathrm{res}_{z=0}\,\mathrm{tr}(\p \Lambda_t(z) \Pi_t(z)) + Q_{[\Lambda_t,\Pi_t]}\,.
\end{equation}
It is simple to verify that $\dot{\Pi}_t(z) = [\Lambda_t,\Pi_t]$ and $\p_t \mathrm{tr}(h_t^{-1}\p h_t \Pi) = \mathrm{tr}(\p \Lambda_t \Pi_t)$. In addition, one can show that $\p_t(\hat{h}_t Q_{\Pi}\hat{h}_t^{-1}) = [Q_{\Lambda_t},Q_{\Pi_t}]$, where $\hat{h}_t^{-1}$ refers to a line operator that imposes the transition function $h_t^{-1}$ inside a path integral. Integrating from $t=0$ to $t=1$, we deduce
\begin{equation}\label{eq:conjuagtion}
    \hat{h} Q_{\Pi} \hat{h}^{-1}= -k\, \mathrm{res}_{z=0}\,\mathrm{tr}(h^{-1}\p h \Pi(z)) + Q_{h\Pi h^{-1}}\,.
\end{equation}

\subsubsection{Setting up the differential equation}

We want to calculate the chiral sewing anomaly in \eqref{eq:chiral_sewing_anomaly}. As mentioned, it will be simplest to work with infinitesimal generators valued in $\mathfrak{g}$ rather than with finite symmetry transformations. To do so, we will take a log derivative with respect to the spacetime data of the line operators, which is $\{\alpha_r\}$. Specifically, a log derivative of \eqref{eq:chiral_sewing_anomaly} leads to
\begin{equation}\label{eq:log_deriv_eqn}
    \delta \hat{T}_P\hat{T}_P^{-1} + \hat{T}_P\delta\hat{T}_X \hat{T}_X^{-1}\hat{T}_P^{-1} = \delta\log c(T_P,T_X) + \delta\hat{T}_{PX} \hat{T}_{PX}^{-1}\,.
\end{equation}
We will now compute the fusion rules for each term in this equation, the central terms of which can be collectively equated with $\delta\log c(T_P,T_X)$.

First consider $\delta \hat{T}_X\hat{T}_X^{-1}$. We write $T_X = U_X U_W$ where $U_X = e^{X t^+}$ and
\begin{equation}
    U_W= \begin{pmatrix}
    (z-u)^{W/2} & 0\\ 0 & (z-u)^{-W/2}
\end{pmatrix}\,,
\end{equation}
such that $\hat{T}_X = \hat{U}_X\hat{U}_W$. Meanwhile, $\delta \hat{T}_X = \delta\hat{U}_X\hat{U}_W$ since $\hat{U}_W$ is independent of the spacetime data and therefore $\delta \hat{T}_X\hat{T}_X^{-1} = \delta\hat{U}_X \hat{U}^{-1}_X$. Since $U_X$ is generated by $J^+$ which has a trivial OPE with itself, we can equate $\delta\hat{U}_{ X} \hat{U}^{-1}_{X} = Q_{\delta U_{ X}U^{-1}_{X}} = Q_{\delta T_{X}T_{X}^{-1}}$. Next, we can conjugate this to deduce
\begin{equation}
\begin{aligned}
        \hat{T}_P\delta\hat{T}_{X} \hat{T}_{X}^{-1}\hat{T}_P^{-1} &=\hat{T}_PQ_{\delta T_{X}T_{X}^{-1}}\hat{T}_P^{-1} \\
        &= -k\, \mathrm{res}_{z=u}\, \mathrm{tr}(T_P^{-1}\p T_P\, \delta T_{X} T_{X}^{-1}) + Q_{T_P\delta T_{X}T_{X}^{-1}T_P^{-1}}\,,
\end{aligned}
\end{equation}
where we use \eqref{eq:conjuagtion}.

Now consider $\delta\hat{T}_P\hat{T}_P^{-1} = Q_{\delta T_P T_P^{-1}} + c$, where $c$ is a possible central extension. We know that $T_P$ is regular at $z=\infty$ by \eqref{eq:T_P_infinity} and therefore the operator $\hat{T}_P$ as well as its derivative $\delta\hat{T}_P$ acts trivially on the left vacuum. This is also true of $Q_{\delta T_P T_P^{-1}}$ for the same reason and therefore $\langle 0 | \delta\hat{T}_P\hat{T}_P^{-1} =\langle 0| Q_{\delta T_P T_P^{-1}} = 0$. For consistency, we require that there is no central extension, $c=0$. An analogous argument can be used to show $\delta\hat{T}_{PX}\hat{T}_{PX}^{-1} = Q_{\delta T_{PX} T_{PX}^{-1}}$ by considering the trivial action on the vacuum at $z=u$.

We deduce that the only central terms appearing in \eqref{eq:log_deriv_eqn} are
\begin{equation}\label{eq:anomaly_de}
    \delta\log c(T_P,T_X) = -k\, \mathrm{res}_{z=u}\,\mathrm{tr}(T_P^{-1}\p T_P\, \delta T_{X} T_{X}^{-1}) = -k \, \mathrm{res}_{z=u}\, \left( \frac{C\p A- A\p C}{(z-u)^W}\delta X \right) \,.
\end{equation}
In the final equality, we have substituted \eqref{eq:T_X} and \eqref{eq:T_P}. By integrating this differential equation, we can solve for $c(T_P,T_X)$.

\subsubsection{Solving the differential equation}

The first step is to simplify the expression for the residue. We will make use of the formulae \eqref{eq:Pade_expansions} and \eqref{eq:Pade_solution} for the Pad\'{e} approximants $A(z)$ and $C(z)$, which are given in terms of the matrix $\tau = (\alpha_{W/2 +r-s})_{r,s=0}^{W/2-1}$ for the Taylor coefficients of $\gamma(z)$ from \eqref{eq:X(z)_defn}. To simplify the notation, it will help to define $\rho_{rs} = \tau^{-1}_{rs}$. Observe that $\tau$ has the symmetries $\tau_{r,s} = \tau_{r+1,s+1}$ and $\tau_{r,s}=\tau_{W/2-1-s,W/2-1-r}$ (which imply $\tau$ is a Toeplitz matrix). The inverse matrix, $\rho$, inherits the reflection symmetry about the anti-diagonal $\rho_{rs}=\rho_{W/2-1-s,W/2-1-r}$.

From \eqref{eq:Pade_expansions} and \eqref{eq:Pade_solution}, one finds
\begin{equation}
    \begin{aligned}
        &C\p A - A\p C \\
        &= \sum_{t}\left( \frac{W}{2}-t\right) \rho_{t0}(z-u)^{\frac{W}{2}+t-1} + \sum_{r,s,t}(t-r)\rho_{rs}\rho_{t0}\alpha_s(z-u)^{r+t-1}\\
        &= \sum_{t}\left( \frac{W}{2}-t\right) \rho_{t0}(z-u)^{\frac{W}{2}+t-1} + \frac{1}{2} \sum_{r,s,t}(t-r)(\rho_{rs}\rho_{t0} - \rho_{ts}\rho_{r0})\alpha_s(z-u)^{r+t-1}\,,
    \end{aligned}
\end{equation}
where in the second line we used the anti-symmetry in $r$ and $t$. Next, from $\tau_{r,s+1}-\tau_{r-1,s}=0$ for $1\leq r \leq \frac{W}{2}-1$ and $0\leq s \leq \frac{W}{2}-2$, we deduce
\begin{equation}
    \tau_{r,s+1}-\tau_{r-1,s} = \delta_{r0}\alpha_{\frac{W}{2}-1-s} - \delta_{s,\frac{W}{2}-1}\alpha_r\,,
\end{equation}
where we define $\tau_{r,W/2}=\tau_{-1,s}=0$. Acting with $\rho=\tau^{-1}$ on the left and right, one finds
\begin{equation}
    \begin{aligned}
        \rho_{r-1,s} - \rho_{r,s+1} &= \sum_{t} (\rho_{r0}\rho_{ts}\alpha_{\frac{W}{2}-1-t} - \rho_{rt}\rho_{\frac{W}{2}-1,s}\alpha_{t})\\
        &= \sum_{t} (\rho_{r0}\rho_{\frac{W}{2}-1-t,s}\alpha_{t} - \rho_{rt}\rho_{\frac{W}{2}-1-s,0}\alpha_{t}) \,.
    \end{aligned}
\end{equation}
Relabelling, we deduce
\begin{equation}
    \begin{aligned}
        \rho_{t-1,\frac{W}{2}-1-r} - \rho_{t,\frac{W}{2}-r} &= \sum_{s} (\rho_{t0}\rho_{s,\frac{W}{2}-1-r}\alpha_{\frac{W}{2}-1-s} - \rho_{ts}\rho_{r0}\alpha_{s})\\
        &= \sum_{s} (\rho_{t0}\rho_{rs} - \rho_{ts}\rho_{r0})\alpha_{s}\,.
    \end{aligned}
\end{equation}
We therefore deduce that
\begin{equation}
    \begin{aligned}
        &C\p A - A\p C \\
        &= \sum_{t}\left( \frac{W}{2}-t\right) \rho_{t0}(z-u)^{\frac{W}{2}+t-1}  + \frac{1}{2}\sum_{r,t}(t-r)(\rho_{t-1,\frac{W}{2}-1-r} - \rho_{t,\frac{W}{2}-r})(z-u)^{r+t-1}\\
        &= \sum_{t}\left( \frac{W}{2}-t\right) \rho_{t0}(z-u)^{\frac{W}{2}+t-1} + \sum_{r=0}^{\frac{W}{2}-1}\sum_{t=1}^{\frac{W}{2}-1}(t-r)\rho_{r,\frac{W}{2}-t}(z-u)^{r+t-1}\\
        &= \sum_{r,t=0}^{\frac{W}{2}-1}\left(\frac{W}{2}-r-t\right)\rho_{rt}(z-u)^{\frac{W}{2}+r-t-1}\,.
    \end{aligned}
\end{equation}
Now using the symmetry $\rho_{rt} = \rho_{\frac{W}{2}-1-t, \frac{W}{2}-1-r}$, this simplifies to
\begin{equation}
    C\p A - A\p C = \sum_{r,s}\rho_{rs}(z-u)^{\frac{W}{2}+r-s-1}\,.
\end{equation}

The differential equation \eqref{eq:anomaly_de} now takes the form
\begin{equation}
    \begin{aligned}
        \delta\log c(T_P,T_X)
        &= -k \, \mathrm{res}_{z=u}\, \left( \sum_{r,s=0}^{\frac{W}{2}-1}\sum_{t=0}^{W-1} \rho_{rs}\delta\alpha_t(z-u)^{t+r-s-1-\frac{W}{2}} \right)\\
        &= -k\sum_{r,s}\rho_{rs}\delta\alpha_{\frac{W}{2}+s-r} = -k\sum_{r,s}\rho_{rs}\delta \tau_{sr}\\
        &= -k\mathrm{tr}\left(\tau^{-1}\delta\tau\right)\,.
    \end{aligned}
\end{equation}
This is solved by $c(T_P,T_X) = \kappa(\det\tau)^{-k}$ for some constant $\kappa$. This constant is independent of the data of the insertions in the correlation function, except for possibly $W=\sum w_i$ and $k$. In fact, it is even independent of the number $n$ of insertions, since this does not affect the sewing. We can therefore fix this constant by comparing to the known formula for the two-point function. This is done explicitly in the next subsection and the result is $\kappa=1$ such that
\begin{equation}
    c(T_P,T_X) = (\det\tau)^{-k}\,.
\end{equation}
A manifestly $u$-independent formula for the determinant is derived in Appendix \ref{appendix: manifest u independence}:
\begin{equation}\label{eq: det tau formula}
    |\det \tau| = |\det M|\,, \quad \quad M_{rs}:= \sum_{i=1}^n x_i \,\text{res}_{z=z_i}\left( \frac{z^{\frac{W}{2}-1-r+s}}{\prod_{j=1}^n (z-z_j)^{w_j}} \right)\,,
\end{equation}
for $r,s=0, \ldots ,\frac{W}{2}-1$.

Let us make some comments about this formula for $c(T_P,T_X)$. Firstly, the presence of the determinant is suggestive that the chiral sewing anomaly is associated to a zero mode contribution in the path integral. This is very natural from the perspective that \eqref{eq:n_point_x_basis_formula} is an unflowed correlator in an instanton background \cite{McStay:2026hlr,Nakatsu:1993np}, since one may regard the embedding fields as being twisted by a certain bundle. Moreover, that the chiral sewing anomaly does not depend directly on $n$ is seen most clearly as follows. We are computing the fusion rule for $\hat{T}_X$ and $\hat{T}_P$. The definitions \eqref{eq:T_X} and \eqref{eq:T_P} clearly do not depend on the quantum numbers $j_i$ of the vertex operators. Therefore, we can take the limit of $j_i\to 0$ in \eqref{eq:n_point_x_basis_formula} and replace all $V_{j_i}(\gamma(z_i);z_i)$ by identity operators. Hence, the chiral sewing anomaly is nothing more than the (appropriately normalised) one-point function $\langle \Omega_W(\gamma(z);u)\rangle$. This should be thought of as the ratio of partition functions
\begin{equation}
    |c(T_P,T_X)|^2 = \langle \Omega_W(\gamma(z);u)\rangle = \frac{Z'}{Z}\,,
\end{equation}
where the quantum field $g$ in $Z'$ is a section of the $G$-bundle with its boundary condition at $z=u$ fixed by $T_X$. On the other hand, the quantum field $g$ in $Z$ is simply a group-valued function on the worldsheet. To make the connection with the instanton background explicit, the non-trivial boundary condition in $Z'$ is the consequence of twisting by a bundle.

\subsection[Even $W\geq 2\max_i w_i$]{\boldmath Even $W\geq 2\max_i w_i$}\label{sec:even_W_calc}

We are now in a position to write down our final formula for correlation functions with even $W\geq 2\max_i w_i$. Starting from \eqref{eq:n_point_x_basis_formula}, we follow the method of \S\ref{sec:even_W} and trivialise $\Omega_W(X(z);u)$ by inserting a line operator $\hat{T}_P$ around infinity generating the transition function \eqref{eq:T_P}. Deforming this around the rest of the worldsheet, $\hat{T}_P$ acts on each vertex operator and we collect a chiral sewing anomaly from the fusion with $\hat{T}_X$. One finds
\begin{equation}
    \begin{aligned}
        &\left\langle \prod_{i=1}^n V^{w_i}_{j_i}(y_i;x_i;z_i) \right\rangle =\\
        &\left|\frac{\kappa}{(\det\tau)^{k}}\right|^{2}\prod_{i=1}^n\left| \frac{(z_i-u)^{2j_iW}}{(A\gamma-B)(z_i)^{2j_i}} \right|^2 \prod_{i<j}|z_i-z_j|^{-2j_iw_j-2j_jw_i-kw_iw_j} \left\langle \prod_{i=1}^n  V_{j_i}(\sx_i;z_i)  \right\rangle
    \end{aligned}
\end{equation}
for a constant $\kappa$. Let us now fix this constant by comparison with the two-point function.

Consider the two-point function with $w_1=w_2=w$, $x_1=0$ and $x_2=1$. The factors of $(A\gamma-B)(z_i)$ were already computed in \cite{McStay:2026hlr} to be $(A\gamma-B)(z_1) = y_1(z_1-u)^{2w}$ and $(A\gamma-B)(z_2) = \frac{(z_2-u)^{2w}}{(z_2-z_1)^w}$. Hence,
\begin{equation}
    \begin{aligned}
        &\left\langle V^{w}_{j_1}(y_1;0;z_1)V^{w}_{j_2}(y_2;1;z_2) \right\rangle =\\
        &\left|\frac{\kappa}{(\det\tau)^{k}}\right|^{2} |y_1|^{-4j_1}|z_1-z_2|^{2w(j_2-j_1)-kw^2} \left\langle \prod_{i=1}^2  V_{j_i}(\sx_i;z_i)  \right\rangle\,.
    \end{aligned}
\end{equation}
Let's now compute $\det\tau$. Rather than using the formula \eqref{eq: det tau formula}, for this simple two-point function it will be easiest to pick a convenient value of $u$ and find the coefficients $\alpha_r$ of \eqref{eq:X(z)_defn} explicitly. In particular, we consider the limit $u\to z_1$. In this case, the Taylor expansion of the map $\gamma(z)$ near $z=u=z_1$ up to order $2w-1$ is given by
\begin{equation}
    -p_2(z) = -\text{PP}_{z=z_2}\left( \frac{(z-z_1)^w}{(z-z_2)^w} \right) = 1-\frac{(z-z_1)^w}{(z-z_2)^w}\,.
\end{equation}
We deduce that $\alpha_0=1$, $\alpha_r=0$ for all $1\leq r \leq w-1$ and $\alpha_{w}=-\frac{1}{(z_1-z_2)^w}$. We do not need to determine $\alpha_r$ for $r> w$ in order to determine $\det\tau$ because $\tau_{rs} = \alpha_{w+r-s}$ is lower triangular: $\alpha_{w+r-s}=0$ for all $r<s\leq w-1$. Hence, $\det\tau = \alpha_{w}^{w}=\frac{(-1)^w}{(z_1-z_2)^{w^2}}$. We deduce
\begin{equation}
    \begin{aligned}
        \left\langle V^{w}_{j_1}(y_1;0;z_1)V^{w}_{j_2}(y_2;1;z_2) \right\rangle = |\kappa|^2 |y_1|^{-4j_1}|z_1-z_2|^{2w(j_2-j_1)+kw^2} \left\langle \prod_{i=1}^2  V_{j_i}(\sx_i;z_i)  \right\rangle\,.
    \end{aligned}
\end{equation}
By comparing to the known form of the two-point function in the $y$-basis \cite{Dei:2021xgh}, we deduce that $\kappa=1$. We conclude that
\begin{equation}\label{eq:even_W_final_result}
    \boxed{\begin{aligned}
        &\left\langle \prod_{i=1}^n V^{w_i}_{j_i}(y_i;x_i;z_i) \right\rangle =\\
        &|\det\tau|^{-2k}\prod_{i=1}^n \left| \frac{(z_i-u)^{2j_iW}}{(A\gamma-B)(z_i)^{2j_i}} \right|^2 \prod_{i<j}|z_i-z_j|^{-2j_iw_j-2j_jw_i-kw_iw_j} \left\langle \prod_{i=1}^n  V_{j_i}(\sx_i;z_i)  \right\rangle
    \end{aligned}}
\end{equation}
This equation holds for any even $W \geq 2\max_i w_i$ since in this case $\det\tau\neq 0$ for generic data $\{x_i,z_i,w_i\}$ as is proven in Appendix \ref{appendix:existence}. We emphasise that, by construction, this formula is independent of $u$. Moreover, in Appendix \ref{appendix: manifest u independence}, we prove that each of $\det \tau$, $\frac{(z-u)^W}{(A\gamma-B)(z)}$ and $\sx_i$ are individually independent of $u$.

Let us recall the various definitions for the constituents in \eqref{eq:even_W_final_result}:
\begin{itemize}
    \item $\gamma(z_i)$ is defined in \eqref{eq:gamma_at_zi}.
    \item $A(z)$, $B(z)$, $C(z)$ and $D(z)$ as well as the matrix $\tau$ are defined in \eqref{eq:Pade_approximant}-\eqref{eq:Pade_solution} with respect to $X(z)$ from \eqref{eq:X(z)_defn}.
    \item A formula for $|\det\tau|$ is given in \eqref{eq: det tau formula}.
    \item $\sx_i = \frac{C(z_i)\gamma(z_i)-D(z_i)}{A(z_i)\gamma(z_i)-B(z_i)}$.
    \item If any $w_i=0$, then one must set the associated $y_i=0$. This is more generally the case for every correlation function considered in this work.
\end{itemize}

\subsection[Even $W$ and $2\max_i w_i + 2-n \leq W < 2\max_i w_i$]{\boldmath Even $W$ and $2\max_i w_i + 2-n \leq W < 2\max_i w_i$}\label{sec:even_W_edge_cases}

Even $W$ such that $2\max_i w_i + 2-n \leq W < 2\max_i w_i$ describes one of the edge cases for non-vanishing correlation functions of the $SL(2,\R)$ WZW model. In this case, the Pad\'{e} approximants for $X(z)$ do not exist and $\det\tau = 0$ (see Appendix \ref{appendix:existence}). However, one can still trivialise the instanton background and express the spectrally-flowed $n$-point function as a certain limit of an unflowed $n$-point function.

Without loss of generality, we set $w_n = \max_i w_i$. We first modify the target space data $X(z) \mapsto X_{\epsilon}(z):= X(z) + \epsilon(z-u)^{w_n-\frac{W}{2}}$ to write
\begin{equation}\label{eq: deforming canonical form with epsilon}
    \begin{aligned}
        \left\langle \prod_{i=1}^n V^{w_i}_{j_i}(y_i;x_i;z_i) \right\rangle &= \prod_{i=1}^n|z_i-u|^{2j_iW}\prod_{i<j}|z_i-z_j|^{-2j_iw_j-2j_jw_i-kw_iw_j}\\
        &\times \lim_{\epsilon\to0} \left\langle \Omega_{W}({X_{\epsilon}}(z);u)\prod_{i=1}^n  V_{j_i}({\gamma}(z_i);z_i)  \right\rangle\,.
    \end{aligned}
\end{equation}
As shown in Appendix \ref{appendix:existence}, the Pad\'{e} approximants for $X_{\epsilon}(z)$ are guaranteed to exist and we denote them by $A_{\epsilon}$, $B_{\epsilon}$, $C_{\epsilon}$ and $D_{\epsilon}$. We denote by $\tau^{\epsilon}$ the matrix associated to the Pad\'{e} approximants for $X_{\epsilon}$. We can now simplify the $(n+1)$-point function in exactly the same way as we did for $W\geq 2\max_i w_i$ in \eqref{eq:even_W_final_result}. One finds
\begin{equation}\label{eq:even_W_edge_final_result}
    \boxed{\begin{aligned}
        \left\langle \prod_{i=1}^n V^{w_i}_{j_i}(y_i;x_i;z_i) \right\rangle
        &= |\det\tau^{(w_n)}|^{-2k}\prod_{i<j}|z_i-z_j|^{-2j_iw_j-2j_jw_i-kw_iw_j}\\
        &\times  \lim_{\epsilon\to0} |\epsilon|^{k(W-2w_n)}\prod_{i=1}^n \left|\frac{(z_i-u)^{2j_iW}}{(A_{\epsilon}\gamma-B_{\epsilon})(z_i)^{2j_i}} \right|^{2} \left\langle \prod_{i=1}^n  V_{j_i}(\sx_i^{\epsilon};z_i)  \right\rangle
    \end{aligned}}
\end{equation}
where $\tau^{(w_n)}_{rs} = \alpha_{w_n+r-s}$ for $0\leq r, s\leq W-w_n-1$ and $\sx_i^{\epsilon} = \frac{C_{\epsilon}(z_i)\gamma(z_i) - D_{\epsilon}(z_i)}{A_{\epsilon}(z_i)\gamma(z_i) - B_{\epsilon}(z_i)}$. We use here the result from \eqref{eq: reduced pade bottom left}, that $\det\tau^{\epsilon} = (-1)^{(W-w_n)\left(w_n-\frac{W}{2}\right)}\epsilon^{w_n-\frac{W}{2}}\det\tau^{(w_n)}$. In these edge cases, we can directly evaluate $\det\tau^{(w_n)}$ (see Appendix \ref{appendix: reduced tau matrix computation}) to obtain the following simple expression,
\begin{equation}
    \det \tau^\epsilon = (-1)^{(W-w_n)(\frac{W}{2}+1)}\epsilon^{w_n-W/2} \prod_{i=1}^{n-1}\left(\frac{x_i-x_n}{(z_i-z_n)^{w_n}}\right)^{w_i}\,.
\end{equation}

\section{\boldmath Correlation functions with odd $W=\sum_{i=1}^n w_i$}\label{sec:odd_W_section}

\subsection[Odd $W\geq 2\max_i w_i - 1$]{\boldmath Odd $W\geq 2\max_i w_i -1$}

As explained in \S\ref{sec:odd_W}, correlation functions with odd total spectral flow can be related to those with even total spectral flow by applying a series identification \eqref{eq:series_identification} to the identity operator,
\begin{equation}
    1 = \mathcal{N}(0)\lim_{y_0 \rightarrow \infty} |y_0|^{2k} V^{1}_{\frac{k}{2}}(y_0;x_0;z_0)\,.
\end{equation}
Hence,
\begin{equation}\label{eq:odd_W_n_to_n+1}
    \left \langle \prod_{i=1}^n V^{w_i}_{j_i}(y_i;x_i;z_i)\right \rangle = \mathcal{N}(0)\lim_{y_0 \rightarrow \infty} |y_0|^{2k} \left \langle \prod_{i=0}^n V^{w_i}_{j_i}(y_i;x_i;z_i)\right \rangle
\end{equation}
where $j_0 = k/2$ and $w_0 =1$. If we apply \eqref{eq:n_point_x_basis_formula} to the correlation function on the left hand side, we would obtain an $(n+1)$-point function that is determined by a function $\gamma(z)$ which depends on the physical data $\{y_i,x_i,z_i,w_i\}$ for $i=1,\ldots n$. By contrast, applying \eqref{eq:n_point_x_basis_formula} to the correlation function on the right hand side, we obtain an $(n+2)$-point function that is determined by a new function $\tilde{\gamma}(z;z_0)$ for the total data $\{y_i,x_i,z_i,w_i\}$ for $i=0,\dots, n$ and we shall keep the dependence on the auxiliary variable $z_0$ explicit.

Recall that the Taylor expansion of $\gamma(z)$ around $z=u$ up to order $W-1$ is equivalent to the Taylor expansion of $-\sum_{i=1}^n x_ip_i(z)$ up to the same order, where
\begin{equation}
    p_i(z) =  \oint_{z'=z_i} \frac{\rd z'}{2 \pi i}\,\frac{(z'-u)^{W}}{\prod_{j=1}^n(z'-z_j)^{w_j}} \frac{1}{z-z'}\,.
\end{equation}
When we modify the data $\{x_i,z_i,w_i\}$ by including $x_0$, $z_0$ and $w_0=1$, we must instead use
\begin{equation}
\begin{aligned}
    \tilde{p}_i(z;z_0)&=\oint_{z'=z_i} \frac{\rd z'}{2 \pi i} \, \frac{(z'-u)^{W}}{\prod_{j=1}^n(z'-z_j)^{w_j}} \frac{z'-u}{z'-z_0}\frac{1}{z-z'}
    \\
    &=\frac{z_0-u}{z_0-z} p_i(z_0) +\frac{z-u}{z-z_0} p_i(z) 
    \\ &= p_i(z)+\frac{z_0-u}{z_0-z}(p_i(z_0)-p_i(z))
\end{aligned}
\end{equation}
for $i=1, \dots, n$ and
\begin{align}
    \tilde{p}_0(z;z_0) = \frac{(z_0-u)^{W+1}}{(z-z_0)\prod_{i=1}^n (z_0-z_i)^{w_i}}\,.
\end{align}
Then, in analogy with \S\ref{sec:instanton_background}, the argument of $\Omega_{W+1}$ in canonical form is
\begin{equation}\label{eq:gamma_tilde_taylor_exp}
    \begin{aligned}
        \tilde{\gamma}(z;z_0) &\equiv -\sum_{i=0}^n x_i\tilde{p}_i(z;z_0) & \text{mod }(z-u)^{W+1}\,, \\
        &\equiv -x_0\tilde{p}_0(z;z_0) - \sum_{i=1}^n x_i \left[p_i(z)+\frac{z_0-u}{z_0-z}(p_i(z_0)-p_i(z))\right] & \text{mod }(z-u)^{W+1}\,.
    \end{aligned}
\end{equation}
Similarly, we find that the arguments of the vertex operators are
\begin{equation}\label{eq:gamma_tilde_at_zi}
    \begin{aligned}
        \tilde{\gamma}(z_i;z_0) &= x_i+\sum_{j =1, j \neq i}^n(x_i-x_j)\left(p_j(z_i)+\frac{z_0-u}{z_0-z_i}(p_j(z_0)-p_j(z_i))\right)\\
    &\quad +(x_i-x_0)\tilde{p}_0(z_i;z_0) + y_i\frac{(z_i-u)^{W+1}}{\prod_{j=0,j\neq i}^n(z_i-z_j)^{w_j}}\,,
    \end{aligned}
\end{equation}
for $i=1, \dots, n$ and
\begin{equation}\label{eq:gamma_tilde_z0}
    \tilde{\gamma}(z_0;z_0) = x_0 +\sum_{i=1}^n (x_0-x_i)(p_i(z_0) + (z_0-u)\partial p_i(z_0))+y_0\frac{(z_0-u)^{W+1}}{\prod_{i=1}^n(z_0-z_i)^{w_i}}\,.
\end{equation}
For the avoidance of confusion, we list the data and dependencies
\begin{equation}
    \begin{aligned}
   &\text{Data defining } \gamma(z): &&\{u,(y_1,x_1,z_1,w_1), \ldots, (y_n,x_n,z_n,w_n)\}\,,
   \\
   &\text{Modified data defining } \tilde{\gamma}(z;z_0): &&\{u, (y_0,x_0,z_0,w_0), \ldots, (y_n,x_n,z_n,w_n)\}\,,
\end{aligned}
\end{equation}
where $w_0=1$. With these definitions in mind, we may write the correlator as
\begin{equation}\label{eq:odd_W_corr_gamma_tilde}
    \begin{aligned}
        &\left\langle \prod_{i=1}^n V^{w_i}_{j_i}(y_i;x_i;z_i) \right\rangle =\\
        &\mathcal{N}(0)\lim_{y_0\to \infty}|y_0|^{2k}\prod_{i=0}^n|z_i-u|^{2j_i(W+1)}\prod_{i<j}|z_i-z_j|^{-2j_iw_j-2j_jw_i-kw_iw_j}\\
        &\times \left\langle \Omega_{W+1}(\tilde{\gamma}(z;z_0);u)\prod_{i=0}^n  V_{j_i}(\tilde{\gamma}(z_i;z_0);z_i)  \right\rangle\,.
    \end{aligned}
\end{equation}
Since $W+1$ is even and $W\geq 2\max_i w_i-1$, we can apply the result of \S\ref{sec:even_W_calc} to this correlation function with the modified data. We can map all of the $\tilde{\gamma}(z_i;z_0)$ arguments to $\sx_i$ according to the Pad\'{e} approximants for $\tilde{\gamma}(z;z_0)$, which we denote by $A(z;z_0)$, $B(z;z_0)$, $C(z;z_0)$ and $D(z;z_0)$.

From \eqref{eq:even_W_final_result}, we deduce
\begin{equation}
    {\begin{aligned}
        &\left\langle \prod_{i=1}^n V^{w_i}_{j_i}(y_i;x_i;z_i) \right\rangle = \mathcal{N}(0) \lim_{y_0\rightarrow \infty} |y_0|^{2k}\\
        &|\det\tau_{z_0}|^{-2k}\prod_{i=0}^n \left| \frac{(z_i-u)^{2j_i(W+1)}}{(A\tilde{\gamma}-B)(z_i;z_0)^{2j_i}} \right|^2 \prod_{i<j}|z_i-z_j|^{-2j_iw_j-2j_jw_i-kw_iw_j} \\&\times \left\langle V_{\frac{k}{2}}(\sx_0;z_0)\prod_{i=1}^n  V_{j_i}(\sx_i;z_i)  \right\rangle\,,
    \end{aligned}}
\end{equation}
where we keep the dependence on $z_0$ explicit. The only $y_0$ dependence is in the $i=0$ component of the prefactor through $\tilde{\gamma}(z_0;z_0)$, as well as in the $\sx_0$ argument:
\begin{equation}\label{eq: y0 dependence}
    \left| \frac{(z_0-u)^{k(W+1)}}{(A(z_0;z_0)\tilde{\gamma}(z_0;z_0)-B(z_0;z_0))^{k}} \right|^2 \quad \text{and} \quad \sx_0 = \frac{C(z_0;z_0)\tilde{\gamma}(z_0;z_0)-D(z_0;z_0)}{A(z_0;z_0)\tilde{\gamma}(z_0;z_0)-B(z_0;z_0)}\,.
\end{equation}
In the limit $y_0 \rightarrow \infty$, the first term scales as $|y_0|^{-2k}$ from \eqref{eq:gamma_tilde_z0}, while $\sx_0$ collapses to $C(z_0,z_0)/A(z_0,z_0)$. We obtain
\begin{equation}\label{eq:y_0_limit_correlator}
    {\begin{aligned}
        &\left\langle \prod_{i=1}^n V^{w_i}_{j_i}(y_i;x_i;z_i) \right\rangle = \mathcal{N}(0) \lim_{y_0\rightarrow \infty} |y_0|^{2k}\left| \frac{(z_0-u)^{k(W+1)}}{\left(A(z_0;z_0)y_0\frac{(z_0-u)^{W+1}}{\prod_{i=1}^n(z_0-z_i)^{w_i}}+\dots \right)^{k}} \right|^2\\
        &|\det\tau_{z_0}|^{-2k}\prod_{i=1}^n \left| \frac{(z_i-u)^{2j_i(W+1)}}{(A\tilde{\gamma}-B)(z_i;z_0)^{2j_i}} \right|^2 \prod_{i<j}|z_i-z_j|^{-2j_iw_j-2j_jw_i-kw_iw_j} \\&\times \left\langle V_{\frac{k}{2}}\left(\frac{C(z_0;z_0)}{A(z_0;z_0)}+\dots;z_0\right)\prod_{i=1}^n  V_{j_i}(\sx_i;z_i)  \right\rangle
        \\
        &= \mathcal{N}(0) \left| \frac{\prod_{i=1}^n(z_0-z_i)^{kw_i}}{(A(z_0;z_0))^{k}} \right|^2|\det\tau_{z_0}|^{-2k}\prod_{i=1}^n \left| \frac{(z_i-u)^{2j_i(W+1)}}{(A\tilde{\gamma}-B)(z_i;z_0)^{2j_i}} \right|^2  \\&\times \prod_{i<j}|z_i-z_j|^{-2j_iw_j-2j_jw_i-kw_iw_j} \left\langle V_{\frac{k}{2}}\left(\frac{C(z_0;z_0)}{A(z_0;z_0)};z_0\right)\prod_{i=1}^n  V_{j_i}(\sx_i;z_i)  \right\rangle\,.
    \end{aligned}}
\end{equation}
Since $x_0$ and $z_0$ are free parameters, we can set them to convenient values. We shall choose $x_0=x_1$ and then take a limit $z_0\to z_1$, which guarantees that only the physical data defining $\gamma(z)$ will appear in the final answer.\footnote{\label{footnote:w_1_maximal} Strictly speaking, sending $z_0\to z_1$ inside the right hand side of \eqref{eq:odd_W_n_to_n+1} is equivalent to replacing $w_1$ by $w_1'=w_1+1$. We know from Appendix \ref{appendix:existence} that the Pad\'{e} approximants exist only for $W\geq 2\max_i w_i - 1$. Therefore, replacing $w_1$ by $w_1'=w_1+1$ will take us outside of this range if $w_1=\max_i w_i$ and $W=2w_1-1$. In this case, one instead collides $z_0$ with any other $z_i$ for which $w_i>0$ (so that e.g. \eqref{eq:gamma_tilde_limit} is well-defined with $y_i\neq 0$) and is not maximal. Then the Pad\'{e} approximants will generically exist. If $w_1$ is maximal, $W=2w_1-1$ and all other $w_i=0$, then necessarily $w_1=1$. These correlators have a simpler formula given by \eqref{eq:C_correlator} and \eqref{eq:C_correlator_answer}.} Note that the Pad\'{e} approximants as well as $\sx_i$ for $i\geq 2$ are regular in this limit. By contrast, \eqref{eq:gamma_tilde_at_zi} implies
\begin{equation}\label{eq:gamma_tilde_limit}
    \tilde{\gamma}(z_1;z_0) \sim \frac{y_1(z_1-u)^{W+1}}{(z_1-z_0)\prod_{i=2}^n(z_1-z_i)^{w_i}}\,, \quad z_0\to z_1\,.
\end{equation}
Therefore,
\begin{equation}
    \begin{aligned}
        \sx_1-\frac{C(z_0;z_0)}{A(z_0;z_0)} &= \frac{(C\tilde{\gamma} - D)(z_1;z_0)}{(A\tilde{\gamma}-B)(z_1;z_0)} - \frac{C(z_0;z_0)}{A(z_0;z_0)}\\
        &= \frac{C(z_1;z_0)}{A(z_1;z_0)} - \frac{C(z_0;z_0)}{A(z_0;z_0)} - \frac{A(z_1;z_0)D(z_1;z_0) - B(z_1;z_0)C(z_1;z_0)}{A(z_1;z_0)(A\tilde{\gamma}-B)(z_1;z_0)}\\
        &= \frac{C(z_1;z_0)}{A(z_1;z_0)} - \frac{C(z_0;z_0)}{A(z_0;z_0)} - \frac{(z_1-u)^{W+1}}{A(z_1;z_0)(A\tilde{\gamma}-B)(z_1;z_0)}\\
        &= \eta(z_1-z_0) + \mathcal{O}((z_1-z_0)^2)
    \end{aligned}
\end{equation}
where
\begin{equation}\label{eq:eta}
    \eta = \p_z\left(\frac{C(z;z_1)}{A(z;z_1)}\right)\bigg|_{z=z_1} - \frac{\prod_{i=2}^n(z_1-z_i)^{w_i}}{y_1 A(z_1;z_1)^2}\,.
\end{equation}
Hence, inside the correlation function in the last line of \eqref{eq:y_0_limit_correlator} we have inserted
\begin{equation}
    V_{\frac{k}{2}}\left(\frac{C(z_0;z_0)}{A(z_0;z_0)};z_0\right) V_{j_1}\left( \frac{C(z_0;z_0)}{A(z_0;z_0)} + \eta (z_1-z_0) + \dots;z_1\right)\,.
\end{equation}
Collecting all powers of $(z_1-z_0)$ in the prefactor and applying the formula \cite{Dei:2021yom}
\begin{equation}
    V^1_{j}(y;x;z) = \mathcal{N}(0)\lim_{\epsilon\to 0}|\epsilon|^{2j}V_j(x+\epsilon y;z+\epsilon)V_{\frac{k}{2}}(x;z)\,,
\end{equation}
we deduce that
\begin{equation}\label{eq: odd case with 1 unit of flow}
    {\begin{aligned}
        \left\langle \prod_{i=1}^n V^{w_i}_{j_i}(y_i;x_i;z_i) \right\rangle &= \left| \frac{\prod_{i=2}^n(z_1-z_i)^{2j_1w_i-j_i}}{y_1^{2j_1}A(z_1;z_1)^{k+2j_1}} \right|^2|\det\tau_{z_1}|^{-2k}\\
        &\times \prod_{i=2}^n \left| \frac{(z_i-u)^{2j_i(W+1)}}{(A\tilde{\gamma}-B)(z_i;z_1)^{2j_i}} \right|^2 \prod_{1\leq i<j}|z_i-z_j|^{-2j_iw_j-2j_jw_i-kw_iw_j} \\&\times \left\langle V_{j_1}^1\left(\eta; \tilde{\sx}_1 ;z_1\right)\prod_{i=2}^n  V_{j_i}(\sx_i;z_i)  \right\rangle\,,
    \end{aligned}}
\end{equation}
where we define $\tilde{\sx}_1 = \frac{C(z_1;z_1)}{A(z_1;z_1)}$.

We can further simplify this formula. Let
\begin{equation}\label{eq:C_correlator}
    \mathcal{C} = \left\langle V^1_{j_1}(\eta;\tilde{\sx}_1;z_1) \prod_{i=2}^n  V_{j_i}(\sx_i;z_i) \right\rangle\,.
\end{equation}
This correlation satisfies a null constraint from
\begin{equation}
    J^-_{-1}(\tilde{\sx}_1;z_1)V^1_{j_1}(\eta;\tilde{\sx}_1;z_1) = (\eta^2\p_{\eta} + 2j_1\eta)V^1_{j_1}(\eta;\tilde{\sx}_1;z_1)\,.
\end{equation}
This imposes the (holomorphic) constraint
\begin{equation}
    \left[\eta^2\p_{\eta} + 2j_1\eta + \mathcal{D}\right]\mathcal{C} := \left[ \eta^2\p_{\eta} + 2j_1\eta + \sum_{i=2}^n \frac{(\sx_i-\tilde{\sx}_1)^2\p_{\sx_i} + 2j_i(\sx_i-\tilde{\sx}_1)}{z_i-z_1} \right] \mathcal{C} = 0\,,
\end{equation}
where the differential operator $\mathcal{D}$ is implicitly defined. If we rescale the correlator by $\mathcal{C}=|\eta^{-2j_1}|^2\mathcal{F}$, then the holomorphic constraint becomes $\eta^2\p_{\eta}\mathcal{F} = -\mathcal{D}\mathcal{F}$ which is solved by $\mathcal{F}(\eta) = e^{\frac{1}{\eta}\mathcal{D}}\mathcal{F}(\infty)$. We can determine this boundary condition as follows:
\begin{equation}
    \begin{aligned}
        \mathcal{F}(\infty) = \lim_{\eta\to \infty}\mathcal{F}(\eta) &= \lim_{\eta \to \infty} |\eta|^{4j_1} \left\langle V^1_{j_1}(\eta;\tilde{\sx}_1;z_1) \prod_{i=2}^n  V_{j_i}(\sx_i;z_i) \right\rangle\\
        &= \mathcal{N}(j_1) \left\langle V_{\frac{k}{2}-j_1}(\tilde{\sx}_1;z_1) \prod_{i=2}^n  V_{j_i}(\sx_i;z_i) \right\rangle\,.
    \end{aligned}
\end{equation}
We deduce that $\mathcal{C} = |\eta^{-2j_1}|^2 e^{\frac{1}{\eta}\mathcal{D} + \frac{1}{\bar{\eta}}\bar{\mathcal{D}}}\mathcal{F}(\infty)$. This can be explicitly evaluated to be
\begin{equation}\label{eq:C_correlator_answer}
    \begin{aligned}
        \mathcal{C} = \mathcal{N}(j_1) |\eta|^{-4j_1} \prod_{i=2}^n \left|\left( 1-\frac{\sx_i - \tilde{\sx}_1}{\eta(z_i-z_1)} \right)^{-2j_i}\right|^2  \left\langle V_{\frac{k}{2}-j_1}(\tilde{\sx}_1;z_1) \prod_{i=2}^n  V_{j_i}(\tilde{\sx}_i;z_i) \right\rangle
    \end{aligned}
\end{equation}
where
\begin{equation}\label{eq:sx_tilde}
    \tilde{\sx}_i = \tilde{\sx}_1 + \frac{\sx_i - \tilde{\sx}_1}{\eta(z_i-z_1) + \tilde{\sx}_1 - \sx_i}\eta(z_i-z_1)\,.
\end{equation}
To see this, consider a function $F(a,v) = e^{a(v^2\p_v +2jv)}f(v)$. This satisfies the differential equation $\p_a F = (v^2\p_v + 2jv)F$ and one can readily check that this is solved by $F(a,v) = (1-av)^{-2j}f\left( \frac{v}{1-av} \right)$.

We arrive at our final formula for spectrally-flowed correlation functions with odd $W\geq 2\max_i w_i - 1$:
\begin{equation}\label{eq:odd_W_final_answer}
    \boxed{\begin{aligned}
        \bigg\langle \prod_{i=1}^n V^{w_i}_{j_i}&(y_i;x_i;z_i) \bigg\rangle \\
        &= \mathcal{N}(j_1) |\eta|^{-4j_1} \left| \frac{\prod_{i=2}^n(z_1-z_i)^{2j_1w_i-j_i}}{y_1^{2j_1}A(z_1;z_1)^{k+2j_1}} \right|^2|\det\tau_{z_1}|^{-2k}\\
        &\quad\times \prod_{i=2}^n \left| \frac{(z_i-u)^{2j_i(W+1)}}{(A\tilde{\gamma}-B)(z_i;z_1)^{2j_i}} \right|^2 \prod_{1\leq i<j}|z_i-z_j|^{-2j_iw_j-2j_jw_i-kw_iw_j} \\
        &\quad\times \prod_{i=2}^n \left|\left( 1-\frac{\sx_i - \tilde{\sx}_1}{\eta(z_i-z_1)} \right)^{-2j_i}\right|^2  \left\langle V_{\frac{k}{2}-j_1}(\tilde{\sx}_1;z_1) \prod_{i=2}^n  V_{j_i}(\tilde{\sx}_i;z_i) \right\rangle
    \end{aligned}}
\end{equation}
Let us recall the various definitions appearing in this formula:
\begin{itemize}
    \item $\tilde{\gamma}(z_i;z_1)$ for $i\geq 2$ is defined by setting $x_0=x_1$ and then letting $z_0\to z_1$ in \eqref{eq:gamma_tilde_at_zi}. The divergent terms cancel to give a finite limit. Explicitly, if we define
    \begin{equation}
        \hat{p}_i(z)=\oint_{z'=z_i} \frac{\rd z'}{2 \pi i} \, \frac{(z'-u)^{W+1}}{\prod_{j=1}^n(z'-z_j)^{w_j}} \frac{1}{z'-z_1}\frac{1}{z-z'}\,,
    \end{equation}
    then for $i\geq 2$,
    \begin{equation}
        \tilde{\gamma}(z_i;z_1) = x_i+\sum_{j =1, j \neq i}^n(x_i-x_j)\hat{p}_j(z_i) + y_i\frac{(z_i-u)^{W+1}}{(z_i-z_1)\prod_{j=1,j\neq i}^n(z_i-z_j)^{w_j}}\,.
    \end{equation}
    \item Similarly, the Taylor expansion for $\tilde{\gamma}(z;z_0)$ near $z=u$ is given by \eqref{eq:gamma_tilde_taylor_exp}. In the limit $z_0\to z_1$, the divergent terms in $\tilde{p}_0(z;z_0)$ and $\tilde{p}_1(z;z_0)$ cancel again to give a smooth limit. Therefore, $A(z_i;z_1)$, $B(z_i;z_1)$, $C(z_i;z_1)$ and $D(z_i;z_1)$ are the Pad\'{e} approximants \eqref{eq:Pade_approximant} for 
    \begin{equation}
        \tilde{\gamma}(z;z_1) \equiv  -\sum_{i=1}^n x_i \hat{p}_i(z) \quad \text{mod } (z-u)^{W+1}\,,
    \end{equation}
    and $\tau_{z_1}$ is the associated matrix.
    \item The $u$-independence of \eqref{eq:odd_W_final_answer} is proven in Appendix \ref{appendix: manifest u independence} and it is proven that $|\det \tau_{z_1}| = |\det M_{z_1}|$, where
    \begin{equation}
    (M_{z_1})_{rs}= \sum_{j=1}^nx_j\text{res}_{z=z_j}\left(\frac{ z^{\frac{W+1}{2}-1-r+s}}{(z-z_1)\prod_{i=1}^n(z-z_i)^{w_i}} \right)\,.
\end{equation}
    \item $\eta$ is defined by \eqref{eq:eta}.
    \item $\tilde{\sx}_1 = \frac{C(z_1;z_1)}{A(z_1;z_1)}$ and $\tilde{\sx}_i$ for $i\geq 2$ is defined by \eqref{eq:sx_tilde} where $\sx_i = \frac{C(z_i;z_1)\tilde{\gamma}(z_i;z_1) - D(z_i;z_1)}{A(z_i;z_1)\tilde{\gamma}(z_i;z_1) - B(z_i;z_1)}$.
    \item $\mathcal{N}(j)$ is defined by \eqref{eq:N(j)}.
    \item As described in footnote \ref{footnote:w_1_maximal}, the formula \eqref{eq:odd_W_final_answer} is not well-defined if $w_1 = \max_i w_i$ and $W=2\max_i w_i - 1$, since $\det\tau_{z_1}=0$ in this case. This is remedied by exchanging the role of the vertex operator at $z_1$ with any other vertex operator for which $w_i$ is not maximal.
\end{itemize}

\subsection[Odd $W$ and $2\max_i w_i + 2 -n \leq  W< 2\max_i w_i - 1$]{\boldmath Odd $W$ and $2\max_i w_i + 2 -n \leq  W< 2\max_i w_i - 1$}\label{sec:odd_W_edge_cases}

In analogy with the edge cases for even $W$, the edge cases for odd $W$ can also be attained by modifying the spacetime data and taking a limit of the formula for odd $W\geq 2\max_i w_i -1$. We assume without loss of generality that $\max_i w_i = w_n > \frac{W+1}{2}$ and we again choose to fuse $z_0\to z_1$.\footnote{This requires the existence of $w_1 > 0$ (or by footnote \ref{footnote:w_1_maximal} any non-maximal $w_i>0$). This is not possible when $(w_1,w_2,\dots, w_n)=(0,0,\ldots, W)$ and $W \geq 3$ for odd edge cases. In this case, we must modify our strategy. Pick any unflowed vertex operator, without loss of generality, $V_{j_1}(x_1;z_1)$, and apply \eqref{eq: shifting w to w+1} to replace it with the limit of a vertex operator with 1 unit of spectral flow. We can then apply \eqref{eq:even_W_edge_final_result} and take limits to attain the final formula.
} Our starting point is \eqref{eq:odd_W_corr_gamma_tilde},
\begin{equation}
    \begin{aligned}
        &\left\langle \prod_{i=1}^n V^{w_i}_{j_i}(y_i;x_i;z_i) \right\rangle =\\
        &\mathcal{N}(0)\lim_{y_0\to \infty}|y_0|^{2k}\prod_{i=0}^n|z_i-u|^{2j_i(W+1)}\prod_{i<j}|z_i-z_j|^{-2j_iw_j-2j_jw_i-kw_iw_j}\\
        &\times \left\langle \Omega_{W+1}(\tilde{\gamma}(z;z_0);u)\prod_{i=0}^n  V_{j_i}(\tilde{\gamma}(z_i;z_0);z_i)  \right\rangle\,,
    \end{aligned}
\end{equation}
and we shall trivialise the instanton background as we did in the even $W$ edge cases. The Pad\'{e} approximants do not exist for $W<2\max_i w_i -1$, so once again we must modify the $x(z)$-basis argument of $\Omega_{W+1}(\tilde{\gamma}(z;z_0);u) = \Omega_{W+1}(X(z;z_0);u)$ as in \S\ref{sec:even_W_edge_cases}. We make the replacement $X(z;z_0)\mapsto X_{\epsilon}(z;z_0) = X(z;z_0) + \epsilon(z-u)^{w_n-\frac{(W+1)}{2}}$ such that
\begin{equation}\label{eq:Odd_w_edge_case_intermediate}
    \begin{aligned}
        &\left\langle \prod_{i=1}^n V^{w_i}_{j_i}(y_i;x_i;z_i) \right\rangle =\\
        &\mathcal{N}(0)\lim_{y_0\to \infty}|y_0|^{2k}\prod_{i=0}^n|z_i-u|^{2j_i(W+1)}\prod_{i<j}|z_i-z_j|^{-2j_iw_j-2j_jw_i-kw_iw_j}\\
        &\times \lim_{\epsilon\to 0} \left\langle \Omega_{W+1}(X_{\epsilon}(z;z_0);u)\prod_{i=0}^n  V_{j_i}(\tilde{\gamma}(z_i;z_0);z_i)  \right\rangle\,.
    \end{aligned}
\end{equation}
The Pad\'{e} approximants of $X_{\epsilon}(z;z_0)$ are guaranteed to exist and we denote them by $A_{\epsilon}(z;z_0)$, $B_{\epsilon}(z;z_0)$, $C_{\epsilon}(z;z_0)$ and $D_{\epsilon}(z;z_0)$. In this case $|\det\tau^{\epsilon}_{z_0}| = |\epsilon|^{w_n-\frac{W+1}{2}}|\det\tau^{(w_n)}_{z_0}|$ where $\left(\tau^{(w_n)}_{z_0}\right)_{rs} = \alpha_{w_n+r-s}$ for $0\leq r, s < W+1-w_n$. Hence,
\begin{equation}\label{eq:Odd_w_edge_case_intermediate2}
    {\begin{aligned}
        &\left\langle \prod_{i=1}^n V^{w_i}_{j_i}(y_i;x_i;z_i) \right\rangle = \mathcal{N}(0) \lim_{y_0\rightarrow \infty} |y_0|^{2k}\left|\det\tau_{z_0}^{(w_n)}\right|^{-2k}\\
        &\lim_{\epsilon\to 0} |\epsilon|^{k(W+1-2w_n)}\prod_{i=0}^n \left| \frac{(z_i-u)^{2j_i(W+1)}}{(A_{\epsilon}\tilde{\gamma}-B_{\epsilon})(z_i;z_0)^{2j_i}} \right|^2 \prod_{i<j}|z_i-z_j|^{-2j_iw_j-2j_jw_i-kw_iw_j} \\&\times \left\langle V_{\frac{k}{2}}(\sx_0^{\epsilon};z_0)\prod_{i=1}^n  V_{j_i}(\sx_i^{\epsilon};z_i)  \right\rangle\,,
    \end{aligned}}
\end{equation}
where $\sx_i^{\epsilon} = \frac{C_{\epsilon}(z_i;z_0)\tilde{\gamma}(z_i;z_0) - D_{\epsilon}(z_i;z_0)}{A_{\epsilon}(z_i;z_0)\tilde{\gamma}(z_i;z_0) - B_{\epsilon}(z_i;z_0)}$. Note that the two limits commute,\footnote{This is easiest to see from \eqref{eq:Odd_w_edge_case_intermediate}. First note that $\tilde{\gamma}(z_i;z_0)$ for $i\geq 1$, by construction, is independent of $\epsilon$ and therefore is not affected by the order of limits. Similarly, $\Omega_{W+1}(X_{\epsilon}(z;z_0);u)$ is independent of $y_0$ as can be seen by comparison with \eqref{eq:x_ip_i_sum} and \eqref{eq:p_i_defn}. Moreover, in whichever order the limits are taken, the insertion at $z_0$ always tends to $\left| \frac{(z_0-u)^{W+1}}{\prod_{i=1}^n(z_0-z_i)^{w_i}} \right|^{-2k} V_{\frac{k}{2}}(\infty;z_0)$. Since \eqref{eq:Odd_w_edge_case_intermediate2} is merely a rewriting of \eqref{eq:Odd_w_edge_case_intermediate}, it is evident that the limits also commute in this equation.} meaning we are free to take the $y_0\to \infty$ limit first and reproduce the steps taken for non-edge cases at fixed $\epsilon$. We are led to the final formula for spectrally-flowed correlation functions with odd $W$ and $2w_n + 2-n \leq W < 2w_n-1$, with $w_n=\max_i w_i$:
\begin{equation}\label{eq:odd_W_edge_final_result}
    \boxed{\begin{aligned}
        &\left\langle \prod_{i=1}^n V^{w_i}_{j_i}(y_i;x_i;z_i) \right\rangle \\
        &= \mathcal{N}(j_1) \lim_{\epsilon\to 0}  |\epsilon|^{k(W+1-2w_n)}|\eta_{\epsilon}|^{-4j_1} \left| \frac{\prod_{i=2}^n(z_1-z_i)^{2j_1w_i-j_i}}{y_1^{2j_1}A_{\epsilon}(z_1;z_1)^{k+2j_1}} \right|^2|\det\tau_{z_1}^{(w_n)}|^{-2k}\\
        &\times \prod_{i=2}^n \left| \frac{(z_i-u)^{2j_i(W+1)}}{(A_{\epsilon}\tilde{\gamma}-B_{\epsilon})(z_i;z_1)^{2j_i}} \right|^2 \prod_{1\leq i<j}|z_i-z_j|^{-2j_iw_j-2j_jw_i-kw_iw_j} \\
        &\times \prod_{i=2}^n \left|\left( 1-\frac{\sx_i^{\epsilon} - \tilde{\sx}^{\epsilon}_1}{\eta_{\epsilon}(z_i-z_1)} \right)^{-2j_i}\right|^2  \left\langle V_{\frac{k}{2}-j_1}(\tilde{\sx}_1^{\epsilon};z_1) \prod_{i=2}^n  V_{j_i}(\tilde{\sx}_i^{\epsilon};z_i) \right\rangle
    \end{aligned}}
\end{equation}
The constituents of this formula are defined in close analogy to those of \eqref{eq:odd_W_final_answer}. The main difference is that we now use Pad\'{e} approximants $A_{\epsilon}(z_i;z_1)$, $B_{\epsilon}(z_i;z_1)$, $C_{\epsilon}(z_i;z_1)$ and $D_{\epsilon}(z_i;z_1)$ for
\begin{equation}
    \epsilon(z-u)^{w_n-\frac{(W+1)}{2}}-\sum_{i=1}^n x_i \hat{p_i}(z) \quad \text{mod } (z-u)^{W+1}\,.
\end{equation}
An explicit formula for $\det\tau^{(w_n)}_{z_1}$ is given in \eqref{eq:det_tau_odd_W_edge}.

\section{Discussion}\label{sec:discussion}

In this paper, we have shown how any tree-level spectrally-flowed correlation function of the $SL(2,\R)$ WZW model in the $y$-basis may be rewritten in terms of an unflowed correlation function. Since tree-level correlation functions of the unflowed sector were bootstrapped in \cite{Teschner:1997ft,Teschner:1997fv,Teschner:1999ug,Teschner:2001gi}, this implies that all tree-level correlation functions of spectrally-flowed affine primary states in the $SL(2,\R)$ WZW model have now been determined. The key step was to identify spectrally-flowed insertions as unflowed insertions dressed by a line operator. By calculating the contribution from this network of line operators, we were able to deduce our formulae \eqref{eq:even_W_final_result}, \eqref{eq:even_W_edge_final_result}, \eqref{eq:odd_W_final_answer} and \eqref{eq:odd_W_edge_final_result}.\footnote{A formula for spectrally-flowed three-point functions first appeared in \cite{Dei:2021xgh} and a conjectured four-point function appeared in \cite{Dei:2021yom}. While we have not performed an exact analytic check that our formulae agree with theirs, it was checked in \texttt{Mathematica} in \cite{McStay:2026hlr} that our even $W$ formulae for the spacetime cross-ratios in \eqref{eq:even_W_final_result} agree with \cite{Dei:2021yom}. Similarly, the prefactors of the four-point function in \cite{Dei:2021yom} for even $W\geq 2\max_iw_i$ were found to have poles at the points in moduli space where a holomorphic covering map existed, of degree $\frac{W}{2}-1$ and ramified over $x_i$ with degree $w_i$ and pre-image $z_i$. As is shown in Appendix \ref{appendix:existence}, this is precisely the vanishing locus of $\det\tau$, suggesting that we have the same pole structure.}

The formulae we have given are in the $y$-basis, which means that our vertex operators have neither definite worldsheet nor boundary conformal weight (see \S\ref{sec:SL2_WZW_model}). Instead, they act as generating functions for spectrally-flowed affine primaries in the $x$-basis, $V^w_{j,h}(x;z)$, which are Virasoro highest weight states. A formal expression for $x$-basis correlation functions can be recovered by performing the integrals from \eqref{eq:Mellin_transform_y_basis} in all equations \eqref{eq:even_W_final_result}, \eqref{eq:even_W_edge_final_result}, \eqref{eq:odd_W_final_answer} and \eqref{eq:odd_W_edge_final_result}. It is these $x$-basis correlation functions that are of most relevance to the study of holography, since $x$ determines the insertion point of the dual operator in the boundary CFT.

Our method for "unflowing the spectral flow" used two different definitions for how a spectrally-flowed vertex operator can be written in terms of a line operator dressing an unflowed operator. The first method was \eqref{eq: x(z) basis nucleation}, which leads to an auxiliary insertion of a generalised spectral flow operator, $\Omega_{w_i}(x(z);u_i)$. This method was introduced in \cite{McStay:2026hlr}, where the line operators for all insertions were combined and contracted around $z=\infty$ to give a simple reduction to an unflowed correlator in an instanton background \eqref{eq:n_point_x_basis_formula}. This is an $(n+1)$-point function of $n$ unflowed operators and one insertion of $\Omega_W(\gamma(z);u)$ for $W=\sum_{i=1}^n w_i$. The final step introduced in this work was to trivialise this insertion at $z=u$. For this, we used the fact that any vertex operator can be defined via the boundary conditions that it imposes in the path integral \cite{Hori:1994uf,Gawedzki:1999bq}. Specifically, $\Omega_W(\gamma(z);u)$ is described by gluing a vacuum disc at $z=u$ with a transition function \eqref{eq:T_X}. We were able to trivialise the insertion at $z=u$ by performing a singular gauge transformation \eqref{eq:T_P} of the path integral that classically trivialises the boundary condition and we computed its quantum correction in \S\ref{sec:computing_the_anomaly}.

In principle, we could have performed the entire calculation for the spectrally-flowed correlator using the second method, without ever introducing the auxiliary variables $u_i$. One could iteratively apply singular gauge transformations to trivialise the $w_i$ units of spectral flow at each $z_i$. Yet, we have found it practically easier to first package all non-trivial spectral flow data into $\Omega_W(\gamma(z);u)$ as in \eqref{eq:n_point_x_basis_formula} and then perform only one singular gauge transformation.

We shall conclude by discussing the implications of our results for future work.

\paragraph{\boldmath Solving the $SL(2,\R)$ WZW model:} We have determined formulae for the tree-level $n$-point functions of the $SL(2,\R)$ WZW model in terms of the correlators of the $H^+_3$ model. Since the $H^+_3$ model is known to be crossing symmetric \cite{Teschner:2001gi}, it may now be possible to prove crossing symmetry for the $SL(2,\R)$ WZW model. This property is crucial for a bona fide definition of string theory on AdS$_3$ using the $SL(2,\R)$ WZW model.\footnote{For fixed worldsheet topology and external string states, a string amplitude should be independent of the choice of sewing decomposition used to compute it.}

Our method here and in \cite{McStay:2026hlr} for unflowing spectral flow should also generalise to higher genus correlation functions. One need only determine the contribution from the network of line defects. We therefore expect that all correlation functions of the WZW model, at any genus, can be written in terms of correlation functions of the $H^+_3$ model. Moreover, our methods should not be limited to $SL(2,\R)$, but likely have an application to more general theories that contain a spectral flow automorphism.

\paragraph{\boldmath AdS$_3$ string theory and holography:} Our results go some way towards characterising the tree level amplitudes of AdS$_3$ string theory. To fully determine the amplitudes for bosonic string theory, one must couple the WZW model to the compact sector and the $bc$ ghost system. Then, the $y$ integrals \eqref{eq:Mellin_transform_y_basis} as well as an integral over the moduli space of (punctured) Riemann surfaces must be performed. For superstring theory, the worldsheet CFT is also described by a bosonic $\mathfrak{sl}(2,\R)_{k+2}$ WZW model plus three free fermions, coupled to a compact sector and the ghosts. Hence, the most significant difference for the application of our results to superstring amplitudes (at least in the NS sector) is that we must additionally insert picture changing operators. In either case, one should be able to construct formal integral expressions for the string amplitudes using our results here. We do not expect a simple formula for these $y$ and moduli space integrals to exist yet, in simple cases, we do expect that they can be evaluated, at the very least using numerical methods.

The lack of exact formulae for spectrally-flowed correlators has restricted the study of pure NS-NS AdS$_3$ string amplitudes to simplified settings, such as supersymmetry protected sectors \cite{Gaberdiel:2007vu,Dabholkar:2007ey,Giribet:2007wp,Iguri:2023khc}, low-point functions \cite{Maldacena:2001km,Dei:2019osr,Iguri:2022pbp,Yu:2024kxr,Barone:2025vww}, tensionless limits \cite{Eberhardt:2018ouy,Eberhardt:2019ywk,Eberhardt:2020akk,Dei:2020zui,Gaberdiel:2020ycd,Knighton:2020kuh,Naderi:2022bus,Gaberdiel:2022oeu,McStay:2023thk,Dei:2023ivl,Gaberdiel:2024dva}, the small curvature expansion \cite{Alday:2024rjs} and the computation of residues from worldsheet instantons \cite{Dei:2022pkr,Knighton:2023mhq,Knighton:2024qxd,Sriprachyakul:2024gyl,Yu:2025qnw,Knighton:2026wva,Iguri:2026lxp}. We hope that the results presented here therefore provide an exciting opportunity to broaden our understanding of AdS$_3$ string amplitudes. 

Furthermore, it would be fascinating to see if our results can be used to clarify the nature of the CFT dual to pure NS-NS AdS$_3$ string theory. Since the early days of the AdS/CFT correspondence \cite{Maldacena:1997re,Witten:1998qj,Aharony:1999ti}, it has been expected that the CFT dual to AdS$_3$ string theory is related to symmetric product orbifolds \cite{Witten:1997yu,Maldacena:1998bw,Seiberg:1999xz} but determining the particular CFT dual for a fixed choice of background charges and moduli in the string theory has proven to be challenging. Yet, in recent years, there has been significant progress in pure NS-NS backgrounds. In the tensionless limit, exact dualities with a grand canonical ensemble of symmetric product orbifolds have been discovered \cite{Giribet:2018ada,Gaberdiel:2018rqv,Eberhardt:2018ouy,Aharony:2024fid,Gaberdiel:2024dva}. Meanwhile, it is conjectured that pure NS-NS string theory is more generally related to a grand canonical ensemble of symmetric product orbifold CFTs deformed by a twist-2 deformation \cite{Balthazar:2021xeh,Eberhardt:2021vsx,Chakraborty:2025nlb}. Yet, there is still much to be understood about these deformed symmetric products.

One significant stumbling block to deriving the duality with the deformed symmetric product is that we do not have a method for computing arbitrary correlation functions in this CFT. The deformation is non-normalisable such that conformal perturbation theory is not valid. As in Liouville theory, conformal perturbation theory is only sufficient for determining certain residues of the exact correlator. It is plausible that our results could help with this issue; one may be able to bootstrap the form of the CFT correlators (at least in simple cases) from the string amplitudes. This is an ambitious goal, but a natural starting point would be to develop our understanding of how the spacetime OPE emerges from the worldsheet \cite{Naderi:2024wqx,Sriprachyakul:2025ubx} using the results presented here, and we will return to this elsewhere.

It is intriguing to note that our formulae for reducing tree-level worldsheet correlators to unflowed correlators are very reminiscent of a symmetric product orbifold type construction. Indeed, one could schematically write our formula as
\begin{equation}
        \text{AdS$_3$ string amplitude} \leftrightarrow  \int (\text{geometric kernel})\,
        (\text{unflowed correlator})\,,
\end{equation}
which resembles the covering space method for computing symmetric orbifold correlators \cite{Lunin:2000yv,Lunin:2001pw},
\begin{equation}
            \text{Symmetric orbifold correlator} \leftrightarrow  \sum_{\text{covers}} (\text{geometric factor})\,
            (\text{seed theory correlator})\,.
\end{equation}
The geometry of the string amplitude appears, in some sense, to define a generalisation of a symmetric product orbifold. 

Finally, let us remark that for $R_{AdS}>\ell_s$, it is expected that a deformed symmetric product orbifold only captures a subset of the bulk physics and does not describe the high energy black hole states of the theory \cite{Balthazar:2021xeh,Eberhardt:2021vsx,Chakraborty:2025nlb,Giveon:2005mi}. We are therefore currently lacking a non-perturbative definition of the dual CFT. Since our methods strictly apply to string perturbation theory, we do not expect that our results will shed any new light on this issue.

\paragraph{\boldmath Pole structure of AdS$_3$ amplitudes:} While we do not know how to compute exact correlators in the deformed symmetric product orbifold, it is known that they contain many poles as the linear dilaton momenta of the vertex operators are varied. In the dual string theory, we similarly have poles as the AdS$_3$ spins are varied. In particular, we have LSZ-type poles describing discrete representations and a two-parameter family describing worldsheet instantons \cite{Maldacena:2001km,Seiberg:1999xz,Aharony:2004xn,Dei:2022pkr}. A highly non-trivial check of the duality is to show that the analytic data for these poles match in both theories.

On the string side, the residues for a one-parameter subset of the worldsheet instanton poles have been computed in both bosonic and superstring theory. In the dual CFT, the corresponding residues are computed in conformal perturbation theory. An exact matching has been established in the bosonic case and a subset have been matched for superstring theory \cite{Dei:2022pkr,Knighton:2024qxd,Knighton:2026wva,Iguri:2026lxp}. Our results provide a possible route for computing a larger set of these residues in the string theory. Our formula relates arbitrary spectrally-flowed correlation functions to the unflowed sector described by the $H^+_3$ model. By the $H^+_3$/Liouville correspondence \cite{Teschner:2001gi,Ribault:2005wp,Hikida:2007tq}, we can further relate the worldsheet correlators to Liouville theory, and there is already precedent for computing these residues in Liouville theory \cite{Dorn:1994xn,Zamolodchikov:1995aa,Teschner:2001rv}.

However, to understand the analytic structure of the full string amplitude, it is not sufficient to determine the pole structure from the unflowed worldsheet correlator. In addition, one must determine the contributions from the various prefactors in \eqref{eq:even_W_final_result}, \eqref{eq:even_W_edge_final_result}, \eqref{eq:odd_W_final_answer} and \eqref{eq:odd_W_edge_final_result}, as well as from the $y$ and moduli space integrals. For three- and four-point functions, these analytic properties were studied in \cite{Dei:2022pkr} and we hope that we now have the tools to further develop this analysis. As a starting point, in Appendix \ref{appendix:existence} we identify some of the zeroes of $\det\tau$ that generate poles in \eqref{eq:even_W_final_result} when $W\geq 2\max_i w_i$ and is even. We prove that $\det\tau\neq 0$ for $n\leq 3$, but that for $n= 4$ all of its zeroes correspond to points $\{x_i,z_i\}$ where a holomorphic covering map, $\Gamma$, of degree $\frac{W}{2}-1$ exists such that $\Gamma(z) = x_i + \mathcal{O}((z-z_i)^{w_i})$. These covering maps are ramified only over the points $x_i$ with degree $w_i$ and pre-image $z_i$. For $n\geq 5$, there is a larger set of zeroes of $\det\tau$. One family of zeroes corresponds to points $\{x_i,z_i\}$ where $\Gamma$ of degree $\frac{W}{2}-1$ exists as before, but these maps now contain $n-4$ units of ramification in addition to those provided by $\{w_i\}$. The permissibility of additional ramification points in these covering maps is reminiscent of a deformed symmetric orbifold.
\\

\paragraph{Acknowledgements} It is a pleasure to thank Lorenz Eberhardt, Bob Knighton and Vit Sriprachyakul for useful conversations and Rajesh Gopakumar and Ron Reid-Edwards for comments on a draft of the paper. The work of NM was supported by the Department of Atomic Energy, Government of India, under project no. RTI4001. The work of SS was supported by the Simons Collaboration on Celestial Holography CH-00001550-1 and the Maxwell Institute for Mathematical Sciences. Part of this work took place at the International Centre for Theoretical Sciences (ICTS) during the program "Worldsheet String Theory and String Field Theory 2026" (code: ICTS/WSTSFT2026/11).

\paragraph{Generative AI declaration} GPT 5.6 Terra, GPT 6 Astra and GPT 6.2 Astra were used to assist with calculations, generating figures and searching the literature. We have verified all calculations that were assisted by AI. The arguments presented are the sole work of the authors and we take full responsibility for the results presented.

\appendix

\section{Pad\'{e} approximants}\label{appendix:Pade}

Our method for reducing spectrally-flowed correlators to unflowed correlators depends on the existence of the Pad\'{e} approximants for $X(z) = \sum_{r=0}^{W-1}\alpha_r(z-u)^r$, where $W=\sum_{i=1}^n w_i$. These were polynomials defined in \eqref{eq:Pade_approximant} to satisfy the following constraints:
\begin{equation}\label{eq:pade appendix 1}
\begin{aligned}
 AX-B &=\mathcal{O}\left((z-u)^{W}\right)\,, &\deg A &=W/2\,, &\deg B &<W/2\,,\\
 CX-D &=\mathcal{O}\left((z-u)^{W}\right)\,, &\deg D &=W/2\,,  &\deg C &<W/2\,,
\end{aligned}
\end{equation}
where $A(z)$ and $D(z)$ are monic and $AD(z) - BC(z) = (z-u)^W$. When they exist, the solution is unique.

More generally, a Pad\'{e} approximant for a function $f(z)$ of order $[m/n]$ about $z=u$ is a rational function $g(z) = \frac{g_1(z)}{g_2(z)}$ that is a ratio of two polynomials of degrees $\deg g_1 = m$ and $\deg g_2 = n$ such that $g_2(z)f(z) - g_1(z) = \mathcal{O}((z-u)^{m+n+1})$. In our case, $(B,A)$ are Pad\'{e} approximants of order $m<W/2$ and $n=W/2$, while $(D,C)$ are Pad\'{e} approximants of order $m=W/2$ and $n<W/2$.

In this Appendix, we would like to clarify why these Pad\'{e} approximants of $X(z)$ are the right objects to consider when trying to trivialise the insertion $\Omega_W(\gamma(z);u)$ in \eqref{eq:n_point_x_basis_formula} and replace it with an identity operator. We will also discuss conditions for their existence. We will exclusively work with even $W = \sum_{i=1}^n w_i$, since spectrally-flowed correlators with odd total spectral flow can be related to the even case via series identifications as in \S\ref{sec:odd_W}.

\subsection{The singular gauge transformation}\label{appendix:singular_gauge_trans}

We shall argue that the Pad\'{e} approximant system of \eqref{eq:T_P} arises from the following consideration. We want to perform a symmetry transformation in the path integral that is holomorphic away from $z=u$, but that trivialises $\Omega_W(\gamma(z);u)$ into an identity insertion. We can think of this as a field redefinition of the embedding field $g$, chosen in such a way that the boundary condition on $g$ imposed by $\Omega_W(\gamma(z);u)$ becomes trivially satisfied. We refer to this field redefinition as a singular gauge transformation of the path integral.\footnote{We formally define a singular gauge transformation as follows. In \cite{McStay:2026hlr}, we explained how spectrally-flowed correlators are associated with "locally single-valued flat $G$-bundles". The embedding field transforms in a particular $G$-bundle over $\Sigma$ and there is an associated connection, $A$. The connection is flat away from punctures, but has curvature sourced at the insertion points by spectral flow. Regular $G_L\times G_R$ gauge transformations of the correlator are sections of the $G$-bundle that are locally holomorphic and leave the curvature fixed up to conjugacy at the punctures. Singular gauge transformations, by contrast, are not regular at the punctures and change the curvature. This is precisely the sort of transformation we need to replace a flowed vertex operator $\Omega_W(\gamma(z);u)$ by an identity operator.}

Our key diagnostic here is that, after performing the field redefinition, the gauge-transformed WZW currents will be regular at $z=u$. In \S\ref{sec:spec_flow_from_line_defects}, we described the boundary condition at $z=u$ using the transition function $T_2$ from \eqref{eq:transition_function} and then justified the trivialisation of $\Omega_W(\gamma(z);u)$ by multiplying transition functions in \eqref{eq:T_PX}. For completeness, we will provide a different justification here. We will instead define the boundary condition imposed by $\Omega_W(\gamma(z);u)$ from the behaviour of the currents $J^a(z)$; this is the more conventional definition in the AdS$_3$ literature. We will therefore justify our choice of $T_P(z)$ in \eqref{eq:T_P} by showing that the transformed currents perceive an identity insertion at $z=u$.\footnote{In the main text, it was preferable to use the language of line operators and transition functions as in \cite{Hori:1994uf}. This is because it gave a clearer origin for the chiral sewing anomaly than would follow from working with the currents.}
\\

By definition, $\Omega_W(\gamma(z);u)$ only depends on the first $W$ Taylor coefficients of $\gamma(z)$ near $z=u$, which we denote by $X(z) = \sum_{r=0}^{W-1}\alpha_r (z-u)^r$. Therefore,
\begin{equation}
    \Omega_W(\gamma(z);u) = \Omega_W(X(z);u) = e^{\sum_{r=0}^{W-1}\alpha_r J^+_r} V^{W-1}_{\frac{k}{2},\frac{kW}{2}}(0;u) e^{-\sum_{r=0}^{W-1}\alpha_r J^+_r}\,.
\end{equation}
If we conjugate the currents $J^a(z)$ by $e^{\sum_{r=0}^{W-1}\alpha_r J^+_r}$, we get
\begin{equation}\label{eq:conjugated_currents}
    \begin{aligned}
        J^+(X(z);z) &:= J^+(z)\,,\\
        J^3(X(z);z) &:= J^3(z) - X(z) J^+(z)\,,\\
        J^-(X(z);z) &:= J^-(z) -2X(z) J^3(z) + X(z)^2J^+(z) + k\p X(z)\,.
    \end{aligned}
\end{equation}
Then the boundary condition imposed by $\Omega_W(X(z);u)$ is that
\begin{equation}\label{eq:current_boundary_conditions}
    \begin{aligned}
        J^+(X(z);z) &\sim \mathcal{O}\left((z-u)^{-W}\right)\,,\\
        J^3(X(z);z) &\sim \frac{kW}{2(z-u)} + \mathcal{O}\left(1\right)\,,\\
        J^-(X(z);z) &\sim \mathcal{O}\left((z-u)^{W}\right)\,,
    \end{aligned}
\end{equation}
on the punctured surface. These follow from the OPE with $\Omega_W(X(z);u)$. In the final line, one might expect that we only have a zero of order $W-1$, since $V^{W-1}_{\frac{k}{2},\frac{kW}{2}}(0;u)$ has $W-1$ units of spectral flow. However, $J^-_{-1}|\frac{k}{2},\frac{k}{2}\rangle$ defines a null state in the WZW model \cite{Maldacena:2001km}, which gives a zero of one higher degree. Let us now search for a singular gauge transformation that trivialises these conditions such that all currents are order $1$ at $z=u$.
\\

Our ansatz is that the singular gauge transformation maps $g(z,\zbar) \mapsto T_P(z)g(z,\zbar)\bar{T}_P(\zbar)$ for $T_P(z) \in SL(2,\C)$. By assumption, $T_P(z)$ is regular everywhere except at $z=u$ and therefore takes the form
\begin{equation}\label{eq:T_P_appendix}
    T_P = \frac{1}{(z-u)^N}\begin{pmatrix}
        C & -D \\ A & -B
    \end{pmatrix}\,
\end{equation}
for some non-negative integer $N$ and polynomials $A$, $B$, $C$ and $D$ which must satisfy $AD-BC = (z-u)^{2N}$. We also assume that $(z-u)$ is not a common factor of all of $A$, $B$, $C$ and $D$. Regularity as $z\to\infty$ implies that $T_P(z)$ tends to a constant. We shall use the global spacetime conformal invariance to set, without loss of generality,
\begin{equation}
    T_P(\infty) = \begin{pmatrix}
    0 & -1\\ 1 & 0
\end{pmatrix}\,,
\end{equation}
as in \eqref{eq:T_P_infinity}. Therefore, we require
\begin{equation}
    \begin{aligned}
        A(z) &= (z-u)^{N} + \sum_{s=0}^{N-1} a_s(z-u)^s\,, & B(z) &= \sum_{s=0}^{N-1} b_s(z-u)^s\,,\\
        C(z) &= \sum_{s=0}^{N-1} c_s(z-u)^s\,, & D(z) &= (z-u)^{N} + \sum_{s=0}^{N-1} d_s(z-u)^s\,.
    \end{aligned}
\end{equation}
Now we must choose these polynomials to trivialise the boundary conditions \eqref{eq:current_boundary_conditions}.

Under $g(z,\zbar) \mapsto T_P(z)g(z,\zbar)\bar{T}_P(\zbar)$, the holomorphic WZW currents $J(z) = -k\p g g^{-1}$ are transformed into
\begin{equation}
    J'(z)=T_P JT_P^{-1}(z)-k\partial T_P T_P^{-1}(z)\,.
\end{equation}
We can split this into components via $J^a(z) = -\text{tr}(t^aJ(z))$, where
\begin{equation}
    t^3 = \frac{1}{2}\begin{pmatrix}
        1 & 0 \\ 0 & -1
    \end{pmatrix}\,, \quad t^+ = \begin{pmatrix}
        0 & 1 \\ 0 & 0
    \end{pmatrix}\,, \quad t^- = \begin{pmatrix}
        0 & 0 \\ -1 & 0
    \end{pmatrix}\,.
\end{equation}
Then,
\begin{equation}
\begin{aligned}\label{eq:transformed_currents}
    J'^+(z) &= \frac{1}{(z-u)^{2N}}(-2AB J^3+B^2J^+ +A^2 J^-) + \frac{k(A\p B - B\p A)}{(z-u)^{2N}}\,,
    \\
     J'^3(z) &=\frac{1}{(z-u)^{2N}}(-(AD+BC) J^3+BDJ^++AC J^-) \\
     &\quad + \frac{k(A\p D - D\p A + C\p B - B\p C)}{2(z-u)^{2N}}\,,
     \\
     J'^-(z) &=\frac{1}{(z-u)^{2N}}(-2CD J^3+D^2J^++C^2 J^-) + \frac{k(C\p D - D\p C)}{(z-u)^{2N}}\,.
\end{aligned}
\end{equation}
We would like to solve for $A$, $B$, $C$ and $D$ such that this basis of currents is regular at $z= u$, so that in this frame there is only a trivial insertion of the identity at $u$. Naively, this seems implausible due to the explicit pole of order $2N$. What saves us is that the current $\frac{1}{(z-u)^{W}}J^-(X(z);z)$ is regular as $z\to u$.

To see how this works, rewrite the expression for $J'^+$ in the $J^a(X(z);z)$ basis to obtain
\begin{equation}
\begin{aligned}
    J'^+(z) &= \frac{A^2}{(z-u)^{2N}}\left(\left(-2\frac{B}{A} J^3+\frac{B^2}{A^2}J^+ +J^-\right)+k\left(\frac{\p B}{A} - \frac{B\p A}{A^2}\right)\right)
    \\
    &=\frac{A^2}{(z-u)^{2N}}\left(\left(-2 X(z) J^3+X(z)^2J^+ +J^-\right)+k\p X(z)\right) + \frac{(B-AX)^2}{(z-u)^{2N}}J^+
    \\
    &\quad -\frac{2A(B-AX)}{(z-u)^{2N}}(J^3-X(z)J^+)+\frac{kA^2}{(z-u)^{2N}}\partial\left(\frac{B-AX}{A}\right) 
    \\
    &=\frac{A^2}{(z-u)^{2N}} J^-(X(z),z) -\frac{2A(B-AX)}{(z-u)^{2N}}J^3(X(z);z)\\
    &\quad +\frac{(B-AX)^2}{(z-u)^{2N}}J^+(X(z);z)+\frac{kA^2}{(z-u)^{2N}}\partial\left(\frac{B-AX}{A}\right)\,.
\end{aligned}
\end{equation}
By inspecting the coefficient of $J^-(X(z);z)$, we require that $N\leq \frac{W}{2}$ to achieve regularity of $J'^+(z)$ at $z=u$.\footnote{Larger values of $N$ are possible if $A(z)$ has a zero at $z=u$. However, if this is the case, one can deduce that all of $A$, $B$, $C$ and $D$ should have a zero at $z=u$. Then $N$ was not a minimal choice in \eqref{eq:T_P_appendix}.} By inspecting the coefficient of $J^+(X(z);z)$, we find that it is necessary that $B-AX$ has a zero of order $N+\frac{W}{2}$ at $u$. This is $N+\frac{W}{2}$ constraints on the $2N$ unfixed coefficients of $A,B$, and generically is only solvable when $N \geq \frac{W}{2}$. Together, this means that for $J'^+(z)$ to be regular at $z=u$, we require
\begin{equation}\label{eq: pade ab conditions}
    N=\frac{W}{2}\,, \quad \quad A(z)X(z) - B(z)  \equiv 0 \quad \text{mod } (z-u)^W\,.
\end{equation}
These conditions imply that $B-AX = (z-u)^W r(z)$ for some meromorphic function $r$ that is regular at $z=u$. Then we see that the only terms in $J'^+(z)$ that can give poles at $u$ are from the simple pole when $J^3(X(z);z)$ approaches $\Omega_W(\gamma(z);u)$ and the function in the final line when the derivative hits the $B-AX$ term. These contributions are equal and opposite,
\begin{multline}
    \oint_{z=u} \frac{\rd z}{2 \pi i} J'^+(z) = \oint_{z=u} \frac{\rd z}{2 \pi i} \left( -{2Ar}\frac{kW}{2(z-u)}+\frac{kA^2}{(z-u)^W}\p\left(\frac{r(z)(z-u)^W}{A(z)}\right)\right)
    \\=-2 A(u) r(u) \frac{kW}{2} + k A(u) W r(u)=0\,,
\end{multline}
so that the conditions \eqref{eq: pade ab conditions} are in fact sufficient for $J'^+$ to be regular at $z=u$. 

Carrying out an identical analysis of $J'^-$ and $ J'^3$, we find that $N=\frac{W}{2}$, combined with the two conditions
\begin{equation}
     C(z)X(z) - D(z) \equiv 0 \quad \text{mod } (z-u)^W\,, \quad \quad A(z)X(z) - B(z) \equiv 0 \quad \text{mod } (z-u)^W\,,
\end{equation}
on the monic polynomials $A$ and $D$ of order $W/2$ and the polynomials $B$ and $C$ of order at most $W/2-1$, are sufficient for $J'^a$ to be regular at $z=u$. These are exactly the stated conditions in \eqref{eq:Pade_approximant} or \eqref{eq:pade appendix 1}.

\subsection{Existence of the Pad\'{e} approximants}\label{appendix:existence}

It is not always possible to construct polynomials $A$, $B$, $C$ and $D$ of the right degree that obey \eqref{eq:pade appendix 1}. When they exist, the solution was stated in \eqref{eq:Pade_solution} in terms of a $\frac{W}{2}\times \frac{W}{2}$ matrix $\tau$ with entries $\tau_{rs} = \alpha_{W/2 + r-s}$ for $0\leq r, s < W/2$ and existence follows from $\det\tau\neq 0$. Recall that the $\alpha_r$ were defined in \eqref{eq:X(z)_defn} as the first $W$ terms in the Taylor expansion of $\gamma(z)$ about $z=u$, or equivalently
\begin{equation}\label{eq:X_to_sum_xp_appendix}
    X(z) = \sum_{r=0}^{W-1} \alpha_r(z-u)^r \equiv -\sum_{i=1}^n x_ip_i(z) \quad \text{mod } (z-u)^W \,,
\end{equation}
where $p_i(z) = \mathrm{PP}_{z=z_i}\left( \frac{(z-u)^W}{\prod_{j=1}^n(z-z_j)^{w_j}} \right)$ was defined in \eqref{eq:p_i_defn}. Let us now discuss conditions under which $\det\tau\neq 0$ for generic data $\{x_i,z_i\}$. In what follows, it will be helpful to define
\begin{equation}\label{eq:P_defn}
     \frac{P(z)}{\prod_{i=1}^n(z-z_i)^{w_i}}:= \sum_{i=1}^n x_ip_i(z)\,,
\end{equation}
where $P(z)$ is a polynomial of degree at most $W-1$.
\\

\paragraph{Claim 1:} $\det\tau = 0 \iff \exists $ polynomials $Q \neq 0$ and $S$ of degree at most $\frac{W}{2}-1$ such that $(z-z_i)^{w_i}|S(z)-x_iQ(z)$ for all $i=1, \dots, n$.

\paragraph{Proof:} If $\det\tau = 0$, then this implies that there exists a vector $Q_s$ not identically zero such that $\sum_{s=0}^{\frac{W}{2}-1}\tau_{rs}Q_s = 0$ for all $r=0, \dots, \frac{W}{2}-1$. Define the polynomial $Q(z) = \sum_{s=0}^{\frac{W}{2}-1}Q_s(z-u)^s$ and then consider the combination $QX(z)$. The coefficients of $(z-u)^{r+W/2}$ for $0\leq r \leq \frac{W}{2}-1$ vanish:
\begin{equation}\label{eq:Q_kernel}
    \left[(z-u)^{r+W/2} \right]QX(z) = \sum_{s=0}^{\frac{W}{2}-1}Q_s\alpha_{W/2+r-s} = \sum_{s=0}^{\frac{W}{2}-1}\tau_{rs}Q_s = 0\,.
\end{equation}
Hence, there exists a polynomial $T(z)$ of degree at most $\frac{W}{2}-1$ such that $QX(z)-T(z) = \mathcal{O}((z-u)^W)$. Multiplying by $\prod_{i=1}^n(z-z_i)^{w_i}$ and using \eqref{eq:X_to_sum_xp_appendix}, we find
\begin{equation}\label{eq:PQST_polys}
    PQ + T\prod_{i=1}^n(z-z_i)^{w_i} = (z-u)^W S(z)\,,
\end{equation}
where $S(z)$ is polynomial of degree at most $\frac{W}{2}-1$.

Next, by \eqref{eq:P_defn},
\begin{equation}
    P(z) - x_i(z-u)^W = \prod_{j=1}^{n}(z-z_j)^{w_j}\left\{ x_i\left(p_i(z) - \frac{(z-u)^W}{\prod_{j=1}^n(z-z_j)^{w_j}}\right) + \sum_{j\neq i} x_jp_j(z)  \right\}\,.
\end{equation}
By definition of the principal part \eqref{eq:p_i_defn}, the term in braces on the right hand side is regular as $z\to z_i$. Therefore, $P(z)-x_i(z-u)^W = \mathcal{O}((z-z_i)^{w_i})$. Using \eqref{eq:PQST_polys}, this implies that $(z-z_i)^{w_i}|S(z)-x_iQ(z)$ for all $i=1, \dots, n$ since $(z-z_i)^{w_i}$ divides the left hand side of
\begin{equation}
    \left(P-x_i(z-u)^W\right)Q + T\prod_{i=1}^n(z-z_i)^{w_i} = (z-u)^W (S(z)-x_iQ)\,.
\end{equation}

For the converse, suppose $Q$ and $S$ exist. Then define $T(z) = \frac{S(z)(z-u)^W-PQ(z)}{\prod_{i=1}^n(z-z_i)^{w_i}}$ which, by assumption, is regular at $z=z_i$ and therefore is a polynomial of degree at most $\frac{W}{2}-1$. Then, reversing the argument above, $QX(z)-T(z) = \mathcal{O}((z-u)^W)$ such that $Q(z)$ is in the kernel of $\tau$ and $\det\tau=0$.\\

\paragraph{Claim 2:} Suppose $W$ is even and $W\geq 2\max_i w_i$. For $n\leq 3$, $\det\tau \neq 0$. For $n= 4$, the zeroes of $\det\tau$ are at points $\{x_i,z_i\}$ where a holomorphic covering map $\Gamma(z):\C\P^1\to\C\P^1$ exists that is ramified over $x_i$ with degree $w_i$ and pre-image $z_i$, and it has no additional branch points. For $n\geq 5$, there is a larger family of zeroes. They include points $\{x_i,z_i\}$ where a holomorphic covering map $\Gamma(z):\C\P^1\to\C\P^1$ exists that is ramified over $x_i$ with degree at least $w_i$ and pre-image $z_i$. The total ramification of these maps is $(n-4)$ units greater than the contribution that comes purely from $\{w_i\}$.

\paragraph{Proof:} From Claim 1, $\det\tau = 0$ if and only if the stated polynomials $Q\neq 0$ and $S$ of degree at most $\frac{W}{2}-1$ exist. The Wronskian is a polynomial given by
\begin{equation}\label{eq:wronskian}
    \mathcal{W}(z) = S'(z)Q(z) - S(z)Q'(z) = (S-x_iQ)'(z)Q(z) - (S-x_iQ)(z)Q'(z)\,.
\end{equation}
Using the divisibility $(z-z_i)^{w_i}|S(z)-x_iQ(z)$, we deduce (for $w_i>0$)
\begin{equation}\label{eq:wronskian_factors}
    \mathcal{W}(z) = \mathcal{W}_0(z)\prod_{i=1}^n (z-z_i)^{w_i-1}\,.
\end{equation}
If $\mathcal{W}(z) = 0$, then $S(z)=cQ(z)$ for some constant $c$. Whenever $x_i\neq c$, this implies $(z-z_i)^{w_i}|Q(z)$. Hence, for distinct $x_i$, $\deg Q \geq W-\max_i w_i$. However, for $W\geq 2\max_i w_i$, this implies $\deg Q \geq \frac{W}{2}$, in contradiction with Claim 1. Hence, $\mathcal{W}(z)\neq 0$ and $\mathcal{W}_0(z)\neq 0$. From \eqref{eq:wronskian}, we learn that $\deg \mathcal{W} \leq W-4$ and therefore $\deg\mathcal{W}_0 \leq n-4$. No such non-zero polynomial exists for $n\leq 3$, proving that $\det\tau \neq 0$ in that case.

More generally, for $n\geq 4$, if $S(z)$ and $Q(z)$ share any factors, they must divide $\mathcal{W}_0(z)$. Hence, for $n=4$ where $\mathcal{W}_0$ is a non-zero constant, $S(z)$ and $Q(z)$ share no common factors. By \eqref{eq:wronskian_factors}, $S(z)$ and $Q(z)$ both generically have degree exactly $\frac{W}{2}-1$ and $\Gamma(z) = \frac{S(z)}{Q(z)}$ therefore defines a holomorphic covering map of degree $\frac{W}{2}-1$, for which $\Gamma(z) = x_i + \mathcal{O}((z-z_i)^{w_i})$ as $z\to z_i$. The Riemann-Hurwitz formula implies
\begin{equation}\label{eq:RH}
    \deg \Gamma = \frac{W}{2} + 1-\frac{n}{2} + \frac{r}{2}\,,
\end{equation}
where the integer $r\geq 0$ is the contribution from any ramification in addition to the $(w_i-1)$ units at $z_i$. Since $\deg\Gamma = \frac{W}{2}-1$, it is clear that $r=0$ at $n=4$, implying that $\Gamma$ contains no additional branch points. These zeroes of $\det\tau$ at points where a covering map exists correspond to poles in the correlation function \eqref{eq:even_W_final_result}, and this agrees with the pole structure of spectrally-flowed 4-point functions that was conjectured in \cite{Dei:2021yom,Dei:2022pkr}.

For $n\geq 5$, $S(z)$ and $Q(z)$ may have common factors, giving additional configurations at which a zero of $\det\tau$ is attained. Nevertheless, when the polynomials are coprime and at least one is of degree $\frac{W}{2}-1$, $\Gamma(z) = \frac{S(z)}{Q(z)}$ defines a holomorphic covering map of degree $\frac{W}{2}-1$, for which $\Gamma(z) = x_i + \mathcal{O}((z-z_i)^{w_i})$ as $z\to z_i$. From \eqref{eq:RH}, there must be $r= n-4$ additional units of ramification. This describes a subset of the possible zeroes of $\det\tau$.\\

\paragraph{Claim 3:} If $W\in 2\N$ and there exists $w_i > \frac{W}{2}$, then $\det\tau=0$. Moreover, in this case the nullity of $\tau$ is $\dim \ker \tau = w_i-\frac{W}{2}$ and $\mathrm{rank}\,\tau = W-w_i = \sum_{j\neq i}w_j$ provided that $x_j\neq x_i$ for all $j\neq i$.

\paragraph{Proof:} Without loss of generality, assume $w_n>\frac{W}{2}$. Set $Q(z)=\prod_{i=1}^{n-1}(z-z_i)^{w_i}$ and $S(z)=x_nQ(z)$. Then both $S$ and $Q$ are of degree $W-w_n\leq\frac{W}{2}-1$ and $(z-z_i)^{w_i}|S(z)-x_iQ(z)$ for all $i=1, \dots, n$. By Claim 1, $\det\tau=0$.

More generally, for any element of the kernel, as in Claim 1 we may construct $Q(z)\neq 0$ and $S(z)$ of degree at most $\frac{W}{2}-1$ such that $(z-z_i)^{w_i}|S(z)-x_iQ(z)$ for all $i=1,\dots, n$. But since $(z-z_n)^{w_n}|S(z)-x_nQ(z)$ and $w_n>\frac{W}{2}-1$, it must be that $S(z)=x_nQ(z)$. This implies that $(z-z_i)^{w_i}|Q(z)$ for all $i=1, \dots, n-1$ provided that $x_i\neq x_n$. Therefore, $Q(z) = \tilde{Q}(z)\prod_{i=1}^{n-1} (z-z_i)^{w_i}$ where $\tilde{Q}(z)$ is any polynomial of degree at most $w_n-\frac{W}{2}-1$. We deduce that $\dim\ker\tau = w_n-\frac{W}{2}$ and $\mathrm{rank}\,\tau = W-w_n$.\\

\paragraph{Claim 4:} If $W\in 2\N$ and $w_i\leq \frac{W}{2}$ for all $i=1, \dots, n$, then for any fixed choice of distinct $x_i$, $\det\tau\neq 0$ for generic choices of $z_i$. As the $z_i$ are varied, the zeroes of $\det\tau$ form a subset of non-zero codimension in the space of $z_i$.

\paragraph{Proof:} We consider only the case where all $w_i>0$, since any insertions with $w_i=0$ do not affect the value of $\det\tau$.\footnote{To see this, note that $p_i(z)$ in \eqref{eq:x_ip_i_sum} and \eqref{eq:p_i_defn} are only non-zero when $w_i>0$.} Hence, the case $W=2$ is only relevant to the two-point function, but we already know from Claim 2 that $\det\tau\neq 0$ for $n=2$. We therefore consider $W\geq 4$ here.

We define $\Gamma(z):\C\P^1\to \C\P^1$ to be a holomorphic map of degree $N$ with $n$ ramification points of order $w_i$ over $x_i$ and $n-2$ additional ramification points of order two. By the Riemann-Hurwitz formula, $\deg \Gamma = N = \frac{W}{2}$. The additional ramification points are required to ensure that all $w_i\leq N$. It is known that such a $\Gamma(z)$ always exists (see e.g. Theorem 0.1 of \cite{ciliberto2026hurwitzexistenceproblembranched}). For $w_i\geq 2$, we define $z_i$ to be the ramified pre-image of $x_i$ under $\Gamma$ and for $w_i=1$, we define $z_i$ to be any pre-image of $x_i$ under $\Gamma$. Since we are working at genus zero, we can express $\Gamma = \frac{A}{B}$ to be the ratio of polynomials of degree $\frac{W}{2}$ (without loss of generality we may assume that there is no ramification at $z=\infty$ or over $x=\infty$).

Now let us assume that $\det\tau = 0$. Then by Claim 1 there exist polynomials $Q\neq0$ and $S$ of degree at most $\frac{W}{2}-1$ such that $(z-z_i)^{w_i}|S(z)-x_iQ(z)$ for all $i=1, \dots, n$. Observe that $A$ and $B$ also satisfy this divisibility constraint, $(z-z_i)^{w_i}|A(z)-x_iB(z)$ since, by construction, $\Gamma(z) = x_i + \mathcal{O}((z-z_i)^{w_i})$. Therefore,
\begin{equation}
    AQ-BS = (A-x_iB)Q - B(S-x_iQ)
\end{equation}
is a polynomial of degree at most $W-1$ with $W=\sum_{i=1}^nw_i$ zeroes, counted with multiplicity at the $z_i$. Hence, $AQ-BS=0$ and $\Gamma = \frac{A}{B}=\frac{S}{Q}$. But this is a contradiction because $\Gamma$ has degree $\frac{W}{2}$ and $\frac{S}{Q}$ has degree at most $\frac{W}{2}-1$. We deduce that for this specific choice of $\{x_i\}$, we have found a set $\{z_i\}$ such that $\det\tau\neq 0$. However, we know that, more generally, $\det\tau$ is a rational function of the $\{x_i,z_i\}$. Since, for any distinct set $\{x_i\}$, we have shown that $\det\tau$ is non-zero at a point, it is generically a non-zero rational function i.e. the locus of zeroes of $\{z_i\}$ has non-zero codimension.\\

\paragraph{Claim 5:} If $W\in 2\N$ and $w_n>\frac{W}{2}$, then the Pad\'{e} approximants do not exist for $X(z)$ but they do exist for $X_{\epsilon}(z):=X(z) + \epsilon(z-u)^{w_n-\frac{W}{2}}$ for any $\epsilon\neq 0$ when $z_i$ are distinct and $x_i \neq x_n$.

\paragraph{Proof:} By Claim 3, $\det\tau=0$ and the Pad\'{e} approximant system $(A,B,C,D)$ for $X(z)$ does not exist.\footnote{Strictly speaking, $\det\tau = 0$ could imply that the Pad\'{e} approximants are non-unique rather than non-existent. However, by Claim 1, we know that $Q\neq 0$ and $T$ exist such that $QX-T\equiv 0$ mod $(z-u)^W$. If the Pad\'{e} approximants \eqref{eq:pade appendix 1} exist, then $(AT-BQ) = (CT-DQ) = 0$ from which one can deduce that $AD-BC=0\neq (z-u)^W$. Hence, $\det\tau=0$ implies non-existence.} The matrix $\tau$ with entries $\tau_{rs}=\alpha_{\frac{W}{2}+r-s}$ has nullity $w_n-\frac{W}{2}$. We seek to complete it to a full-rank matrix, and the most convenient choice that turns out to work and gives a clean, explicit form for the determinant is to add to it a constant matrix with every entry 0 except for a $(w_n-\frac{W}{2}) \times (w_n-\frac{W}{2})$ block that is proportional to the identity:
\begin{multline}
    \tau_{rs}^{\epsilon}:=\tau_{rs} + \epsilon \delta_{W-w_n+r,s}\,,
    \\\tau^\epsilon=\begin{pmatrix}
        \alpha_{W/2} & \alpha_{W/2-1} & \ldots & \alpha_{1}
        \\
        \alpha_{W/2+1} & \alpha_{W/2} & \ldots & \alpha_{2}
        \\
        \ldots 
        \\
        \alpha_{W-1} & \alpha_{W-2} & \ldots & \alpha_{W/2}
    \end{pmatrix} + \epsilon \begin{pmatrix}
        0_{(w_n-W/2)\times (W-w_n)} & \mathbb{I}_{(w_n-W/2)} \\ 0_{(W-w_n)} & 0_{(W-w_n) \times (w_n-W/2)}
    \end{pmatrix}\,.
\end{multline}
Subscripts on $0$ indicate the dimensions of rectangular or square zero matrices and $\mathbb{I}_{(w_n-W/2)}$ is the identity. This is equivalent to considering the modified data $X_{\epsilon}(z):=X(z)+\epsilon(z-u)^{w_n-W/2}$, with Taylor series coefficients $\alpha^\epsilon_j$, where
\begin{equation}
    X_{\epsilon}(z) = \sum_{j=0}^{W-1} \alpha^\epsilon_j (z-u)^j = \sum_{j=0}^{W-1} (\alpha_j+\epsilon \delta_{j,w_n-\frac{W}{2}}) (z-u)^j\,, \quad \quad \tau^\epsilon_{rs} = \alpha^\epsilon_{\frac{W}{2}+r-s}\,.
\end{equation}

Since the matrices $\tau_{rs}$ and $\epsilon\delta_{W-w_n+r,s}$ have complementary ranks, the determinant of $\tau^\epsilon$ is of order $\epsilon^{w_n-W/2}$. By inspection, this means that the determinant of $\tau^{\epsilon}$ is (up to signs) $\epsilon^{w_n-W/2}$ times the determinant of the bottom left $(W-w_n) \times (W-w_n)$ block of $\tau_{rs}$, which we will call $\tau_{rs}^{(w_n)}=\alpha_{w_n+r-s}$ with $0\leq r,s\leq W-w_n-1$. One finds that
\begin{equation}\label{eq: reduced pade bottom left}
    \det \tau^\epsilon = (-1)^{(W-w_n)(w_n-\frac{W}{2})}\epsilon^{w_n-\frac{W}{2}}\det \tau^{(w_n)}\,,
\end{equation}
where
\begin{equation}
\begin{aligned}
        \tau_{rs}^{(w_n)} &:=\begin{pmatrix}
        \alpha_{w_n} & \alpha_{w_n-1} & \ldots & \alpha_{2w_n-W+1}
        \\
        \alpha_{w_n+1} & \alpha_{w_n} & \ldots & \alpha_{2 w_n-W+2}
        \\
        \ldots 
        \\
        \alpha_{W-1} & \alpha_{W-2} & \ldots & \alpha_{w_n}
    \end{pmatrix}\,.
\end{aligned}
\end{equation}
To verify that the determinant of $\tau^\epsilon$ is non-vanishing, we can adapt the proofs of Claims 1 and 4 to show that $\det \tau^{(w_n)}$ is non-vanishing.

We proceed by contradiction. Suppose that $\det \tau^{(w_n)}=0$, and the column vector $(q_0,q_1,\ldots q_{W-w_n-1})^T\neq 0$ is in the kernel of $\tau^{(w_n)}$. By comparing coefficients of powers of $z$, this implies that there exists a polynomial $T_{w_n-1}$ of degree at most $w_n-1$ such that
\begin{equation}
    X(z)Q_{W-w_n-1}(z)-T_{w_n-1}(z)=0 \quad \text{mod }(z-u)^W\,,
\end{equation}
where $Q_{W-w_n-1}(z):=\sum_{j=0}^{W-w_n-1} q_j (z-u)^j$. From the definitions \eqref{eq:x_ip_i_sum}-\eqref{eq:X(z)_defn}, one can show that $\sum_{i=1}^np_i(z) = \frac{(z-u)^W}{\prod_{i=1}^n (z-z_i)^{w_i}}-1$ and therefore,
\begin{equation}\label{eq:X(z)_edge_case_appendix}
    \begin{aligned}
        0 &\equiv X(z) +\sum_{i=1}^n x_ip_i(z) &\text{mod } (z-u)^W\,,\\
        &\equiv X(z) -\left(x_n-\sum_{i=1}^{n-1}(x_i-x_n)p_i(z)\right) &\text{mod } (z-u)^W\,,\\
        &\equiv X(z) - \frac{P_{W-w_n}(z)}{\prod_{i=1}^{n-1} (z-z_i)^{w_i}}  &\text{mod }(z-u)^W\,,
    \end{aligned}
\end{equation}
where $P_{W-w_n}$ is a polynomial of degree at most $W-w_n$ that is defined by rationalising the term in brackets on the middle line.

Substituting in for $X$, we have
\begin{equation}
    P_{W-w_n}(z) Q_{W-w_n-1}(z)-T_{w_n-1}(z)\prod_{i=1}^{n-1} (z-z_i)^{w_i} \equiv 0 \quad \text{mod } (z-u)^W\,.
\end{equation}
However, the left hand side is a polynomial of maximum degree $W-1$ and must therefore vanish identically. This implies that
\begin{equation}
    \frac{P_{W-w_n}(z)}{\prod_{i=1}^{n-1} (z-z_i)^{w_i}} = \frac{T_{w_n-1}(z)}{Q_{W-w_n-1}(z)}
\end{equation}
Since the left hand side is irreducible, this means that $Q$ must have $W-w_n$ zeros. This is impossible because it has degree $W-w_n-1$.

Therefore, there are no column vectors in the kernel of $\tau^{(w_n)}_{rs}$, and it is full rank with non-vanishing determinant. This implies that $\det \tau^\epsilon$ is also non-vanishing, and hence the Pad\'{e} approximants for $X_{\epsilon}(z)$ exist. We explicitly compute $\det\tau^{(w_n)}$ in Appendix \ref{appendix: reduced tau matrix computation}.

\section{\boldmath Manifest $u$ independence}\label{appendix: manifest u independence}

The final results we obtain for the spectrally-flowed correlators are independent of $u$ by construction. For completeness, here we record direct proofs that \eqref{eq:even_W_final_result} (reproduced below) is independent of $u$:
\begin{equation}
    \boxed{\begin{aligned}
        &\left\langle \prod_{i=1}^n V^{w_i}_{j_i}(y_i;x_i;z_i) \right\rangle =\\
        &|\det\tau|^{-2k}\prod_{i=1}^n \left| \frac{(z_i-u)^{2j_iW}}{(A\gamma-B)(z_i)^{2j_i}} \right|^2 \prod_{i<j}|z_i-z_j|^{-2j_iw_j-2j_jw_i-kw_iw_j} \left\langle \prod_{i=1}^n  V_{j_i}(\sx_i;z_i)  \right\rangle
    \end{aligned}}
\end{equation}
where we recall that $\sx_i = \frac{C(z_i)\gamma(z_i)-D(z_i)}{A(z_i)\gamma(z_i)-B(z_i)}$. This equation applies to the case where $W=\sum_{i=1}^n w_i$ is even and $W \geq 2 \max_iw_i$. Correlation functions where $W$ is odd and the edge cases with $2\max_i w_i +2-n \leq W < 2\max_i w_i - 1$ are obtained as certain limits of the even $W\geq 2\max_i w_i$ result, so that $u$-independence of \eqref{eq:even_W_final_result} implies $u$-independence in all of the other cases we discuss.

In the following subsections, we show that $|\det \tau|$, $\frac{A(z)\gamma(z)-B(z)}{(z-u)^W}$, and $\frac{C(z)\gamma(z)-D(z)}{(z-u)^W}$ are each individually independent of $u$.

\subsection[$u$-independence of $\det \tau$]{\boldmath $u$-independence of $\det \tau$}\label{appendix: subsec u independence of det tau}
Recall that $\tau_{rs}=\alpha_{W/2+r-s}$. Using standard identities, and on an appropriate contour\footnote{To do this rigorously we would demand reality of $f_i,g_j$ and $\tau_{rs}$ and then recover generic results by analytic continuation. The result obtained is the same.} for $f_i,g_j$, 
\begin{equation}\label{eq: appendix det identity}
\begin{aligned}
    \frac{(2\pi)^{\frac{W}{2}}}{|\det \tau|}&=\int \bigwedge_{i=0}^{\frac{W}{2}-1} \left(\rd f_i\wedge \rd g_i\right) \exp\left( i \sum_{r,s=0}^{W/2-1} \tau_{rs}f_rg_s\right) 
    \\
    &= \int \bigwedge_{i=0}^{\frac{W}{2}-1} \left(\rd f_i\wedge \rd g_i\right) \exp\left( \frac{1}{2\pi} \oint_{z=u} \frac{\rd z}{(z-u)^W} \gamma(z) f(z)g(z)\right)
\end{aligned}
\end{equation}
where we define the polynomials

\begin{equation}
    f(z) := \sum_{j=0}^{\frac{W}{2}-1} f_{\frac{W}{2}-1-j} (z-u)^j\,,\quad \quad g(z) := \sum_{j=0}^{\frac{W}{2}-1} g_j (z-u)^j\,,
\end{equation}
and we use the expansion $\gamma(z) = \sum_{r=0}^{W-1}\alpha_r(z-u)^r + \mathcal{O}\left( (z-u)^W \right)$. Equivalently, we can expand these polynomials in powers of $z$ via
\begin{equation}
    f(z) = \sum_{j=0}^{\frac{W}{2}-1} \tilde{f}_{\frac{W}{2}-1-j} z^j\,,\quad \quad g(z) = \sum_{j=0}^{\frac{W}{2}-1} \tilde{g}_j z^j\,.
\end{equation}
The measure $\bigwedge \rd f_i \wedge \rd g_i = \bigwedge \rd \tilde{f}_i \wedge \rd \tilde{g}_i$ is invariant under this change of variables because the Jacobian is triangular.

Let us now recall how the function $\gamma(z)$ was defined in \S\ref{sec:instanton_background} (see also \cite{McStay:2026hlr}). Suppose that $x(z)$ is a meromorphic function satisfying
\begin{equation}\label{eq:x(z)_appendix}
    x(z) \equiv x_i + y_i(z-z_i)^{w_i} \quad \text{mod } (z-z_i)^{w_i+1}\,.
\end{equation}
We may write this function as $x(z)= x_{\infty} + \sum_{a=1}^m\frac{c_a}{z-\lambda_a}$ for some positive integer $m$ and some constants $x_{\infty}$, $c_a$ and $\lambda_a$ (we assume without loss of generality that $\lambda_a\neq u,z_i$). Then,
\begin{equation}\label{eq:gamma(z)_appendix}
     \gamma(z) = x_{\infty} + \sum_{a=1}^m\frac{c_a}{z-\lambda_a} \frac{(\lambda_a-u)^W}{\prod_{i=1}^n(\lambda_a-z_i)^{w_i}}\,,
\end{equation}
where we use the definition from \eqref{eq:n_point_x_basis_formula}. We can substitute this formula in to find that the integral can be rewritten as
\begin{equation}
    \begin{aligned}
    &\oint_{z=u} \frac{\rd z}{(z-u)^W} \gamma(z) f(z)g(z) = -\sum_{a=1}^m\oint_{z=\lambda_a} \frac{\rd z}{(z-u)^W} \gamma(z) f(z)g(z) \\
    &=-2 \pi i\sum_{a=1}^m \frac{c_af(\lambda_a)g(\lambda_a)}{\prod_{i=1}^n(\lambda_a-z_i)^{w_i}} =-\sum_{a=1}^m\oint_{z=\lambda_a}\frac{\rd z}{\prod_{i=1}^n(z-z_i)^{w_i}} x(z)f(z)g(z)
    \\
    &=\sum_{j=1}^n\oint_{z=z_j}\frac{\rd z}{\prod_{i=1}^n(z-z_i)^{w_i}} x(z)f(z)g(z)
    \\
    &= \sum_{j=1}^n \oint_{z=z_j} \frac{\rd z}{\prod_{i=1}^n(z-z_i)^{w_i}} (x_j+y_j(z-z_j)^{w_j} + \dots )f(z)g(z)
    \\
    &= \sum_{j=1}^n \oint_{z=z_j} \frac{\rd z}{\prod_{i=1}^n(z-z_i)^{w_i}} x_jf(z)g(z)\\
    &=2\pi i\sum_{r,s=0}^{\frac{W}{2}-1}\left(\tilde{f}_{r}\tilde{g}_s\sum_{j=1}^nx_j\text{res}_{z=z_j}\left(\frac{ z^{\frac{W}{2}-1-r+s}}{\prod_{i=1}^n(z-z_i)^{w_i}} \right)\right)\,,
    \end{aligned}
\end{equation}
which is independent of $u$. Hence, $\det \tau$ is independent of $u$ and also of $y_i$. It can moreover be written as the determinant of $M$, the following $\frac{W}{2} \times \frac{W}{2}$ matrix,
\begin{equation}\label{eq:det_rho_formula_appendix}
    |\det \tau| = |\det M|\,, \quad M_{rs}:=\sum_{j=1}^n x_j\text{res}_{z=z_j}\left(\frac{ z^{\frac{W}{2}-1-r+s}}{\prod_{i=1}^n(z-z_i)^{w_i}} \right)\,,
\end{equation}
where $r,s=0,\ldots \frac{W}{2}-1$.\\

\subsection[$u$-independence of $\frac{A(z)\gamma(z)-B(z)}{(z-u)^W}$ and $\frac{C(z)\gamma(z)-D(z)}{(z-u)^W}$]{\boldmath $u$-independence of $\frac{A(z)\gamma(z)-B(z)}{(z-u)^W}$ and $\frac{C(z)\gamma(z)-D(z)}{(z-u)^W}$}\label{appendix:u_indep_of_Pade_parts}
Suppose we have solved for the Pad\'{e} approximants $A$ and $B$ which are, respectively, a monic polynomial of degree $W/2$ and a polynomial of degree not more than $W/2-1$.

By construction, $A(z)\gamma(z)-B(z)$ is a rational function that is regular at each $z_i$ and has a zero of order $W$ at $z = u$. If $x(z)$ is a meromorphic function satisfying \eqref{eq:x(z)_appendix}, then $\gamma(z)$ from \eqref{eq:gamma(z)_appendix} can be expressed as
\begin{equation}
    \gamma(z) = \frac{x(z)(z-u)^W}{\prod_{i=1}^n(z-z_i)^{w_i}} - \sum_{i=1}^n x_ip_i(z)\,,
\end{equation}
where $p_i(z)$ is defined in \eqref{eq:p_i_defn}. Hence,
\begin{multline}
    A(z)\gamma(z)-B(z) = \frac{A(z) x(z)(z-u)^W-\prod_{i=1}^n(z-z_i)^{w_i}(A(z)\sum_{j=1}^n x_jp_j(z)+B(z))}{\prod_{i=1}^n (z-z_i)^{w_i}}
    \\
    =\frac{(z-u)^W}{\prod_{i=1}(z-z_i)^{w_i}}\left(A(z) x(z) - \frac{\prod_{i=1}^n (z-z_i)^{w_i}(A(z)\sum_{j=1}^n x_jp_j(z)+B(z))}{(z-u)^W}\right)\,.
\end{multline}
In the last line we have pulled out the explicit zero in $(z-u)^W$ of $A(z)\gamma(z)-B(z)$. Since $A(z)x(z)$ is regular at $z=u$, we learn that the combination
\begin{equation}
    H_A(z) :=\frac{\prod_{i=1}^n (z-z_i)^{w_i}(A(z)\sum_{j=1}^n x_jp_j(z)+B(z))}{(z-u)^W}
\end{equation}
must also be regular at $z=u$. Since the product $\prod_{i=1}^n(z-z_i)^{w_i}$ removes all of the singularities of $\sum_{j=1}^nx_jp_j(z)$ in the numerator, the whole fraction is non-singular in the complex plane. By degree-counting, it is a polynomial of degree at most $W/2-1$,
\begin{equation}
    H_A(z) = \sum_{r=0}^{W/2-1} h_{Ar} z^r\,.
\end{equation}

Next, the condition that $A(z)\gamma(z)-B(z)$ is regular at each $z_i$ imposes that $A(z)x(z)-H_A(z)$ has a zero of order $w_i$ at each $z_i$, or equivalently that the near-$z_i$ behaviour is
\begin{equation}\label{eq: A H equation}
    A(z)x_i- H_A(z) \equiv 0 \quad \text{mod }(z-z_i)^{w_i}\,.
\end{equation}
These are $W$ constraints on the $W$ unfixed coefficients of the polynomials $A$ and $H_A$ ($A$ has degree $W/2$ but is monic so only has $W/2$ free parameters, while $H_A$ has degree $W/2-1$ so also has $W/2$ free parameters) which suffice to fix all coefficients.\footnote{We additionally know that the solution is unique because we have shown in Appendix \ref{appendix:existence} that $\tau$ is invertible for generic data $\{w_i,x_i,z_i\}$ when $ W\geq 2\max_i w_i$, and this uniquely determines $A$ and $B$ and hence also $H_A$.} The constraints are completely independent of the parameter $u$ and therefore, $A$ and $H_A$ as solutions of \eqref{eq: A H equation} are independent of $u$. 

This means that the polynomials $A$ and $B$ are in fact fully characterised by their order and the fact that they solve the following equations, where $H_A$ is a polynomial of degree $W/2-1$,
\begin{equation}\label{eq:A,H_A}
\begin{aligned}
    &A(z)x_i- H_A(z) \equiv 0 \quad \text{mod }(z-z_i)^{w_i}\,,\\
    &B(z) = -A(z)\sum_{j=1}^n x_jp_j(z)+\frac{(z-u)^W}{\prod_{i=1}^n (z-z_i)^{w_i}}H_A(z)\,.
\end{aligned}
\end{equation}
We learn, therefore, that the only $u$-dependence in $A\gamma-B$ is the explicit factor of $(z-u)^W$,
\begin{equation}\label{eq: padeappendix AB to AH}
    A(z)\gamma(z)-B(z) = \frac{(z-u)^W}{\prod_{i=1}^n{(z-z_i)^{w_i}}}(A(z)x(z)-H_A(z))\,.
\end{equation}

A similar analysis shows that $C$ and $D$ are characterised by their order and being solutions to the following equations, where $H_C$ is a monic polynomial of degree $W/2$,
\begin{equation}\label{eq:C,H_C}
\begin{aligned}
    &C(z)x_i-H_C(z) \equiv 0 \quad \text{mod }(z-z_i)^{w_i}\,, \\
    &D(z) = -C(z)\sum_{j=1}^n x_jp_j(z)+\frac{(z-u)^W}{\prod_{i=1}^n (z-z_i)^{w_i}}H_C(z)\,.
\end{aligned}
\end{equation}
We learn that the only $u$-dependence in $C\gamma-D$ is the explicit factor of $(z-u)^W$,
\begin{equation}\label{eq: padeappendix CD to CH}
    C(z)\gamma(z)-D(z) = \frac{(z-u)^W}{\prod_{i=1}^n{(z-z_i)^{w_i}}}(C(z)x(z)-H_C(z))\,.
\end{equation}

In summary, we have shown that the expressions $\frac{A(z)\gamma(z)-B(z)}{(z-u)^W}$ and $\frac{C(z)\gamma(z)-D(z)}{(z-u)^W}$ are independent of $u$. Furthermore, the only $y_i$-dependence is through $x(z)$ on the right hand side of \eqref{eq: padeappendix AB to AH} and \eqref{eq: padeappendix CD to CH}. This confirms that the terms
\begin{equation}
    \frac{(z_i-u)^{2j_iW}}{(A\gamma-B)(z_i)^{2j_i}}
\end{equation}
as well as
\begin{equation}\label{eq:sx_i_appendix}
    \sx_i = \frac{C(z_i)\gamma(z_i)-D(z_i)}{A(z_i)\gamma(z_i)-B(z_i)}
\end{equation}
in \eqref{eq:even_W_final_result} are independent of $u$.\\

To conclude, let us briefly comment on the connection between our results and the independent work performed in \cite{Iguri:2026aer,Iguri:2026xxx} on the same topic, that we became aware of whilst this paper was under preparation. Both $H_A/A$ and $H_C/C$ are covering maps from $\C\P^1\to\C\P^1$ of degree $\left(\frac{W}{2}-1,\frac{W}{2}\right)$ and $\left(\frac{W}{2},\frac{W}{2}-1\right)$, respectively, that depend only on the data $\{x_i,z_i,w_i\}_{i=1}^n$. They can be combined into a one-parameter family
\begin{equation}
    \Gamma_s=\frac{H_C-sH_A}{C-sA}\,,
\end{equation}
of covering maps of degree $(W/2,W/2)$. This is a specific parameterisation of the pencil of maps as used by \cite{Iguri:2026aer,Iguri:2026xxx}. For any $s\neq \frac{C(z_i)}{A(z_i)}$, this pencil of covering maps satisfies
\begin{equation}
    \Gamma_s(z) = x_i + a_i(s) (z-z_i)^{w_i} + \dots
\end{equation}
where $a_i(s) = \frac{1}{w_i!}\p^{w_i}\Gamma_s(z_i)$. Their claim was that the spacetime coordinates for the unflowed correlator, which we denote by $\sx_i$, solve the constraint $a_i(\sx_i) = y_i$. We can verify that this definition agrees with our method as follows.

We need only find the value of $s$ for which $\Gamma_s(z)$ agrees with $x(z)$ from \eqref{eq:x(z)_appendix} up to order $(z-z_i)^{w_i+1}$.
\begin{equation}
    \begin{aligned}
        x(z) - \Gamma_s(z) &= \frac{(Cx-H_C)(z) - s(Ax-H_A)(z)}{C(z)-sA(z)}\\
        &= \frac{\prod_{i=1}^n(z-z_i)^{w_i}}{(z-u)^W}\frac{(C\gamma-D)(z) - s(A\gamma-B)(z)}{C(z)-sA(z)}\,,
    \end{aligned}
\end{equation}
where in the second line we use \eqref{eq:A,H_A} and \eqref{eq:C,H_C}. Hence, in an expansion around $z=z_i$, the coefficient of $(z-z_i)^{w_i}$ is
\begin{equation}
    y_i - a_i(s) = \frac{\prod_{j\neq i}^n(z_i-z_j)^{w_j}}{(z_i-u)^W}\frac{(C\gamma-D)(z_i) - s(A\gamma-B)(z_i)}{C(z_i)-sA(z_i)}\,.
\end{equation}
The solution to $y_i-a_i(s)=0$ is evidently $s=\sx_i$ as defined in \eqref{eq:sx_i_appendix}. This explains how the pencil geometry that underlies the method of \cite{Iguri:2026aer,Iguri:2026xxx} is encoded in our description.

\subsection[Comments on odd $W$]{\boldmath Comments on odd $W$}
In \S\ref{sec:odd_W_section} we explain how the correlator evaluation with odd $W$ total units of spectral flow can be related to a correlator evaluation with $W+1$ (i.e. even) units of spectral flow by introducing an identity insertion $1=\mathcal{N}(0)\lim_{y_0 \rightarrow \infty} |y_0|^{2k}V^1_{\frac{k}{2}}
(y_0;x_0;z_0)$. We further simplify the expression by fixing the free data $(x_0,z_0)$ by first setting $x_0=x_1$ and then taking the limit where $z_0 \rightarrow z_1$. In this subsection, we verify that these manipulations do not spoil the $u$-independence of the correlator \eqref{eq: odd case with 1 unit of flow}, reproduced below, and we find the analogous formula to \eqref{eq:det_rho_formula_appendix}.
\begin{equation}
    {\begin{aligned}
        \left\langle \prod_{i=1}^n V^{w_i}_{j_i}(y_i;x_i;z_i) \right\rangle &= \left| \frac{\prod_{i=2}^n(z_1-z_i)^{2j_1w_i-j_i}}{y_1^{2j_1}A(z_1;z_1)^{k+2j_1}} \right|^2|\det\tau_{z_1}|^{-2k}\\
        &\times \prod_{i=2}^n \left| \frac{(z_i-u)^{2j_i(W+1)}}{(A\tilde{\gamma}-B)(z_i;z_1)^{2j_i}} \right|^2 \prod_{1\leq i<j}|z_i-z_j|^{-2j_iw_j-2j_jw_i-kw_iw_j} \\&\times \left\langle V_{j_1}^1\left(\eta; \tilde{\sx}_1 ;z_1\right)\prod_{i=2}^n  V_{j_i}(\sx_i;z_i)  \right\rangle\,.
    \end{aligned}}
\end{equation}
The factors of $\frac{(z_i-u)^{(W+1)}}{(A\tilde{\gamma}-B)(z_i;z_1)}$, $\sx_i$ in the second and third lines are $u$-independent following the arguments of the even $W+1$ case with modified correlator data $\{(w_i + \delta_{1,i}), x_i,y_i, z_i\}$, and $\tilde{\sx}_1 = \frac{C(z_1;z_1)}{A(z_1;z_1)}$ is $u$-independent because $A(z;z_1),C(z;z_1)$ are $u$-independent.

The only remaining inexplicit quantity is $\det \tau_{z_1} = \lim_{z_0 \rightarrow z_1} \det \tau_{z_0}$, which also must be $u$-independent, as $\det \tau_{z_0}$ is $u$-independent. It remains to verify that $\det \tau_{z_1}$ defined in this way agrees with the formula \eqref{eq:det_rho_formula_appendix} given in Appendix \ref{appendix: subsec u independence of det tau} i.e. that the limit $z_0\rightarrow z_1$ does not spoil any of the arguments of Appendix \ref{appendix: subsec u independence of det tau}. The possible failure mode of the argument would be when $z_0$ crosses a contour, or equivalently when contours which obey certain properties (e.g. enclosing only $z_1$ and no other $z_i$) fail to exist. Nevertheless, it can be checked that in the limit $z_0 \rightarrow z_1$, $\det \tau_{z_0}$ smoothly limits onto the formula given for $\det \tau$ given in \eqref{eq:det_rho_formula_appendix} for the modified correlator data $\{w_i + \delta_{1,i}, x_i, z_i\}$.

To see this, we know from \eqref{eq:det_rho_formula_appendix} that $\det \tau_{z_0}$ can be written in terms of the determinant of a matrix $M_{z_0}$, where
\begin{equation}
    |\det \tau_{z_0}| = |\det M_{z_0}|\,, \quad  (M_{z_0})_{rs}:=\sum_{j=0}^nx_j\text{res}_{z=z_j}\left(\frac{ z^{\frac{W+1}{2}-1-r+s}}{(z-z_0)\prod_{i=1}^n(z-z_i)^{w_i}} \right)\,,
\end{equation}
for $r,s=0,\ldots \frac{W+1}{2}-1$. On the support of $x_0=x_1$ we have
\begin{equation}
    \begin{aligned}
        (M_{z_0})_{rs} &=
      x_1\oint_{\{z_0,z_1\}} \frac{\rd z}{2\pi i}\left(\frac{ z^{\frac{W+1}{2}-1-r+s}}{(z-z_0)\prod_{i=1}^n(z-z_i)^{w_i}} \right)\\
      &\quad +\sum_{j=2}^nx_j\text{res}_{z=z_j}\left(\frac{ z^{\frac{W+1}{2}-1-r+s}}{(z-z_0)\prod_{i=1}^n(z-z_i)^{w_i}} \right)
    \end{aligned}
\end{equation}
where we have combined the $j=0,1$ terms in the sum over residues into one integral. The notation $\oint_{\{z_0,z_1\}}$ indicates a contour that surrounds $z_0$ and $z_1$ and does not enclose any other $z_j$ for $j \neq 0,1$. The limit $z_0 \rightarrow z_1$ can be taken smoothly without contour deformation or the crossing of contours. We find $|\det\tau_{z_1}| = |\det M_{z_1}|$, where
\begin{equation}
    (M_{z_1})_{rs}= \lim_{z_0\rightarrow z_1}(M_{z_0})_{rs} = \sum_{j=1}^nx_j\text{res}_{z=z_j}\left(\frac{ z^{\frac{W+1}{2}-1-r+s}}{(z-z_1)\prod_{i=1}^n(z-z_i)^{w_i}} \right)\,,
\end{equation}
which is the formula \eqref{eq:det_rho_formula_appendix} for the even (i.e. $W+1$) total spectral flow correlator data $\{(w_i + \delta_{1,i}), x_i, z_i\}$. The final simplified answer for the odd $W$ correlator in \eqref{eq:odd_W_final_answer} inherits the $u$-independence of \eqref{eq: odd case with 1 unit of flow}.

\subsection{Comments on edge cases}
In the edge cases studied in \S\ref{sec:even_W_edge_cases} and \S\ref{sec:odd_W_edge_cases}, the explicit $u$-independent formula for $\det \tau^\epsilon$ is most easily recovered by applying the techniques of Appendix \ref{appendix: subsec u independence of det tau} to \eqref{eq: reduced pade bottom left}, so that in the case of $W$ even we obtain
\begin{multline}
    \frac{(2\pi)^{W-w_n}}{|\det \tau^{\epsilon}|} =|\epsilon|^{W/2-w_n} 
    \int \bigwedge_{i=0}^{W-w_n-1} \left(\rd f_i \rd g_i\right) \exp\left( \frac{1}{2 \pi}\oint_u \frac{\rd z}{(z-u)^{W}}\gamma(z)f(z)g(z)\right)
\end{multline}
where
\begin{equation}
    f(z) = \sum_{r=0}^{W-w_n-1} f_{W-w_n-1-r} (z-u)^{r}, \quad \quad g(z) = \sum_{s=0}^{W-w_n-1} g_s (z-u)^s
\end{equation}
The arguments of Appendix \ref{appendix: subsec u independence of det tau} can be used in precisely the same way to show that the $\det \tau^\epsilon$ is $u$-independent. In the edge cases it is actually possible to use special matrix identities to evaluate the determinant directly (see Appendix \ref{appendix: reduced tau matrix computation}), so that the explicit form of $\det \tau^\epsilon$ is found to be
\begin{equation}\label{eq: appendix edge case tau}
    \det \tau^\epsilon = (-1)^{(W-w_n)(\frac{W}{2}+1)}\epsilon^{w_n-W/2} \prod_{i=1}^{n-1}\left(\frac{x_i-x_n}{(z_i-z_n)^{w_n}}\right)^{w_i}\,.
\end{equation}

In the case of odd $W$, in the main text we explain how to modify the correlator data to even $W+1$. The formula \eqref{eq: appendix edge case tau} can be used to compute the $\det \tau^\epsilon$ for the modified correlator data straightforwardly. In the notation of \S\ref{sec:odd_W_edge_cases}, and on the support of $x_0=x_1$ and $w_0=1$, we have
\begin{equation}
    \det\tau_{z_0}^{(w_n)} = (-1)^{(W+1-w_n)(w_n+1)} \prod_{i=1}^{n-1}\left(\frac{x_i-x_n}{(z_i-z_n)^{w_n}}\right)^{w_i}\frac{x_1-x_n}{(z_0-z_n)^{w_n}}\,.
\end{equation}
and
\begin{equation}\label{eq:det_tau_odd_W_edge}
    \det\tau_{z_1}^{(w_n)} = (-1)^{(W+1-w_n)(w_n+1)} \prod_{i=1}^{n-1}\left(\frac{x_i-x_n}{(z_i-z_n)^{w_n}}\right)^{w_i}\frac{x_1-x_n}{(z_1-z_n)^{w_n}}\,.
\end{equation}

\section{\boldmath Evaluating $\det \tau^{(w_n)}$}\label{appendix: reduced tau matrix computation}

In this appendix, we explain a method for explicitly computing $\det\tau^{(w_n)}$ which appears in \eqref{eq:even_W_edge_final_result}.\\

Any irreducible ratio of polynomials that is regular at $z=u$ and finite at large $z$ has the following expansion around $u$,
\begin{equation}
    \frac{P(z)}{Q(z)}=\sum_{r\geq0} \alpha_r (z-u)^r\,.
\end{equation}
Without loss of generality, we take $Q(z)=\prod_{a=1}^{m}(z-\zeta_a)$ to be monic. Supposing the roots $\zeta_a$ of $Q$ are all distinct, regularity at infinity means that we can write the ratio as
\begin{equation}
    \frac{P(z)}{Q(z)}=x_\infty + \sum_{a=1}^m \frac{P(\zeta_a)/\prod_{b\neq a}^m(\zeta_a-\zeta_b)}{z-\zeta_a}\,.
\end{equation}
Using the following series expansion around $u$,
\begin{equation}
    \frac{1}{z-\zeta_a}=-\frac{1}{(\zeta_a-u)}\left(1+\frac{z-u}{\zeta_a-u}+\left(\frac{z-u}{\zeta_a-u}\right)^2 +\ldots\right)\,,
\end{equation}
we see that we have the following expression for $\alpha_r$ with $r>0$,
\begin{equation}
    \alpha_r = -\sum_{a=1}^m \left(\frac{P(\zeta_a)
}{\prod_{b\neq a}(\zeta_a-\zeta_b)}\right)\frac{1}{(\zeta_a-u)^{r+1}}\,.
\end{equation}
We can therefore think of this as a factorisation of a matrix $\tau_{rs}^{(l)}$ defined for $l \geq m$ and $0\leq r,s < m$ by
\begin{equation}\label{eq:tau_l}
    \tau_{rs}^{(l)} := \alpha_{l-r+s}=-\sum_{a=1}^m \left(\frac{P(\zeta_a)
}{\prod_{b\neq a}(\zeta_a-\zeta_b)}\right)\frac{1}{(\zeta_a-u)^{l-r+s+1}}=\sum_{a,c=1}^m U_{ra}D_{ac}^{(l)}V_{cs}\,,
\end{equation}
where the matrix elements of the $m\times m$ square matrices $U$, $D^{(l)}$ and $V$ are
\begin{equation}
    U_{ra}=(\zeta_a-u)^r\,, \quad D_{ac}^{(l)} = -\delta_{ac}\left(\frac{P(\zeta_a)
}{\prod_{b\neq a}(\zeta_a-\zeta_b)}\right)\frac{1}{(\zeta_a-u)^{l+1}}\,, \quad V_{cs}=\frac{1}{(\zeta_c-u)^{s}}\,.
\end{equation}
We have $\det \tau^{(l)} = \det U \det D^{(l)} \det V$. The $U$ and $V$ determinants are Vandermonde, 
\begin{equation}
    \det U = \prod_{a<b}(\zeta_b-\zeta_a), \quad \det V = (-1)^{m(m-1)/2} \frac{\prod_{a<b}(\zeta_b-\zeta_a)}{(Q(u))^{m-1}}
\end{equation}
and the $D^{(l)}$ determinant is the product of entries since $D^{(l)}$ is diagonal\,,
\begin{equation}
    \det D^{(l)}=(-1)^m\prod_{a=1}^m\left(\frac{\left(\frac{P(\zeta_a)
}{\prod_{b\neq a}(\zeta_a-\zeta_b)}\right)}{(\zeta_a-u)^{l+1}}\right)=(-1)^{ml} \frac{\prod_{a=1}^m\left(\frac{P(\zeta_a)
}{\prod_{b\neq a}(\zeta_a-\zeta_b)}\right)}{(Q(u))^{l+1}}\,.
\end{equation}
Multiplying them all together, we get
\begin{equation}
    \det \tau^{(l)} = (-1)^{ml}\frac{\prod_{a=1}^m P(\zeta_a)}{(Q(u))^{l+m}}\,.
\end{equation}
Then the case where $Q$ has repeated roots can be obtained by colliding roots in the final expression. If $Q$ has $n-1$ roots $z_i$ with multiplicity $w_i$, we have
\begin{equation}\label{eq:det_tau_l}
    \det \tau^{(l)} = (-1)^{ml}\frac{\prod_{i=1}^{n-1} P(z_i)^{w_i}}{(Q(u))^{l+m}}\,.
\end{equation}

Let us now apply this formula to compute $\det\tau^{(w_n)}$ in the case where $w_n>W/2$ and $W$ is even. As in \eqref{eq:X(z)_edge_case_appendix},
\begin{equation}
    X(z) \equiv x_n - \sum_{i=1}^{n-1}(x_i-x_n)p_i(z) \quad \text{mod } (z-u)^W\,.
\end{equation}
Therefore, the $\alpha_r$ are defined using the Taylor expansion of
\begin{equation}
    x_n - \sum_{i=1}^{n-1}(x_i-x_n)p_i(z) = \frac{P_{W-w_n}(z)}{\prod_{i=1}^{n-1}(z-z_i)^{w_i}}
\end{equation}
up to order $(z-u)^W$, where $P_{W-w_n}(z)$ is a polynomial of degree at most $W-w_n$. By comparing the coefficients of the poles on each side using \eqref{eq:p_i_defn}, one deduces that
\begin{equation}
    P_{W-w_n}(z_i) = -(x_i-x_n)\frac{(z_i-u)^W}{(z_i-z_n)^{w_n}}\,.
\end{equation}
Hence, we set $l=w_n$ in \eqref{eq:tau_l} and $m=W-w_n$, the number of zeroes in $Q(z) = \prod_{i=1}^{n-1}(z-z_i)^{w_i}$. Then the set $\{\zeta_a\}$ are the $\{z_i\}$ for $i=1, \ldots, n-1$ each with multiplicity $w_i$ and \eqref{eq:det_tau_l} implies
\begin{equation}\label{eq: reduced tau determinant}
    \det \tau^{(w_n)} = (-1)^{(W-w_n)(w_n+1)}\prod_{i=1}^{n-1}\left(\frac{x_i-x_n}{(z_i-z_n)^{w_n}}\right)^{w_i}\,.
\end{equation}

\bibliographystyle{JHEP}
\bibliography{AdS3}

\end{document}